\documentclass[%
 reprint,
 superscriptaddress,
 amsmath,amssymb,
 aps,
 pra,
]{revtex4-1}

\usepackage{lipsum} 
\usepackage{graphicx}
\usepackage{dcolumn}
\usepackage{bm}
\usepackage{ulem}
\usepackage[cmyk]{xcolor}
\usepackage[colorlinks=true,
linkcolor=blue,
anchorcolor=blue,
citecolor=blue,
urlcolor=blue]{hyperref}
\usepackage{mathtools}

\usepackage{color}

\begin{document}

\title{Multi-photon absorption and emission between continuum states}
\author{Yijie Liao}
\author{Eva Lindroth}

\affiliation{\small  Department of Physics, Stockholm University, 10691 Stockholm, Sweden}

\begin{abstract}
We study multi-photon interactions in the context of laser-assisted extreme ultraviolet (XUV) photoionization and show that in second- and higher-order perturbation theory the photoelectron wave function is a superposition of several oscillation frequencies, which at a sufficiently large  distance from the remaining ion can be nicely separated.  This facilitates the calculation of the amplitudes for different ionization paths and paves the way for ab initio calculations in connection with a variety of attosecond techniques.  For high enough photoelectron energies approximate analytical expressions are found. Propensity rules are also discussed.  The calculations are here done for the pure Coulomb problem, but we use a numerical approach that is straightforward to apply also in connection with many-body methods. The numerical method is validated  against a Green's function formalism  based on analytical solutions to the Coulomb problem.  The dipole interaction between matter and  light is further investigated in both length and velocity gauges.  
\end{abstract}
  
\maketitle

\section{Introduction}
Attosecond interferometric techniques, such as RABBIT (reconstruction of attosecond beating by interference of
two-photon transition), measure the relative phase 
acquired through different  quantum paths to ionization. 
In RABBIT these paths consist of ionization by two subsequent harmonics of the driving IR-laser field, accompanied by absorption (for the lower harmonic) and  emission (for the higher harmonic) of one laser photon. The interference of these paths gives rise to oscillating sidebands in the photoelectron spectrum, from which the relative phase can be obtained.
The  derivative of it, with respect to energy, can be interpreted  as a delay, usually called the {\it atomic delay}. It is also customary to divide this delay into a Wigner part and a continuum-continuum part. The  former is closely related to the delay discussed  in the framework of scattering theory by Wigner~\cite{wigner:timedelay}, Eisenbud~\cite{eisenbud:thesis} and Smith~\cite{smith:timedelay} in the middle of the last century, and is here  associated with the phase acquired from the interaction with the ionizing photon. The 
continuum-continuum delay arises when the electron in addition interacts with the long-wavelength light field.
Dahlström {\it et al.}~\cite{marcus:tutorial:2012,Dahlstrom201353}  showed that if the dominating contributions to this process are given  by the asymptotic wave functions in a pure Coulomb field,
the  continuum-continuum contribution can be obtained from   an analytical expression that depends solely on the charge of the ion left behind and the energies of the released electron after interaction with one and two photons, respectively. 
Later numerical many-body calculations~\cite{dahlstrom:12,DahlstromLindroth2014,vinbladh2019,VinbladhAtoms2022,PhysRevResearch.6.043271}
have shown that this analytical formula 
holds surprisingly well for general atoms, except for very low-energy photoelectrons and in the neighborhood of resonances. 
There is also a
 slight dependence on the angular momentum which is missing in the analytical formula, and which gives
 rise  to an angular dependence of the atomic delay even though the Wigner delay is angle independent, as demonstrated experimentally for helium~\cite{HeuserPRA2016}. It is worth noting, however, that even for low-energy photoelectrons 
 the continuum-continuum delay  is to a large extent {\it universal}, i.e. with hardly any influence of the particular species studied~\cite{VinbladhAtoms2022}.

 \begin{figure*}[htb]
\includegraphics[width=\textwidth]{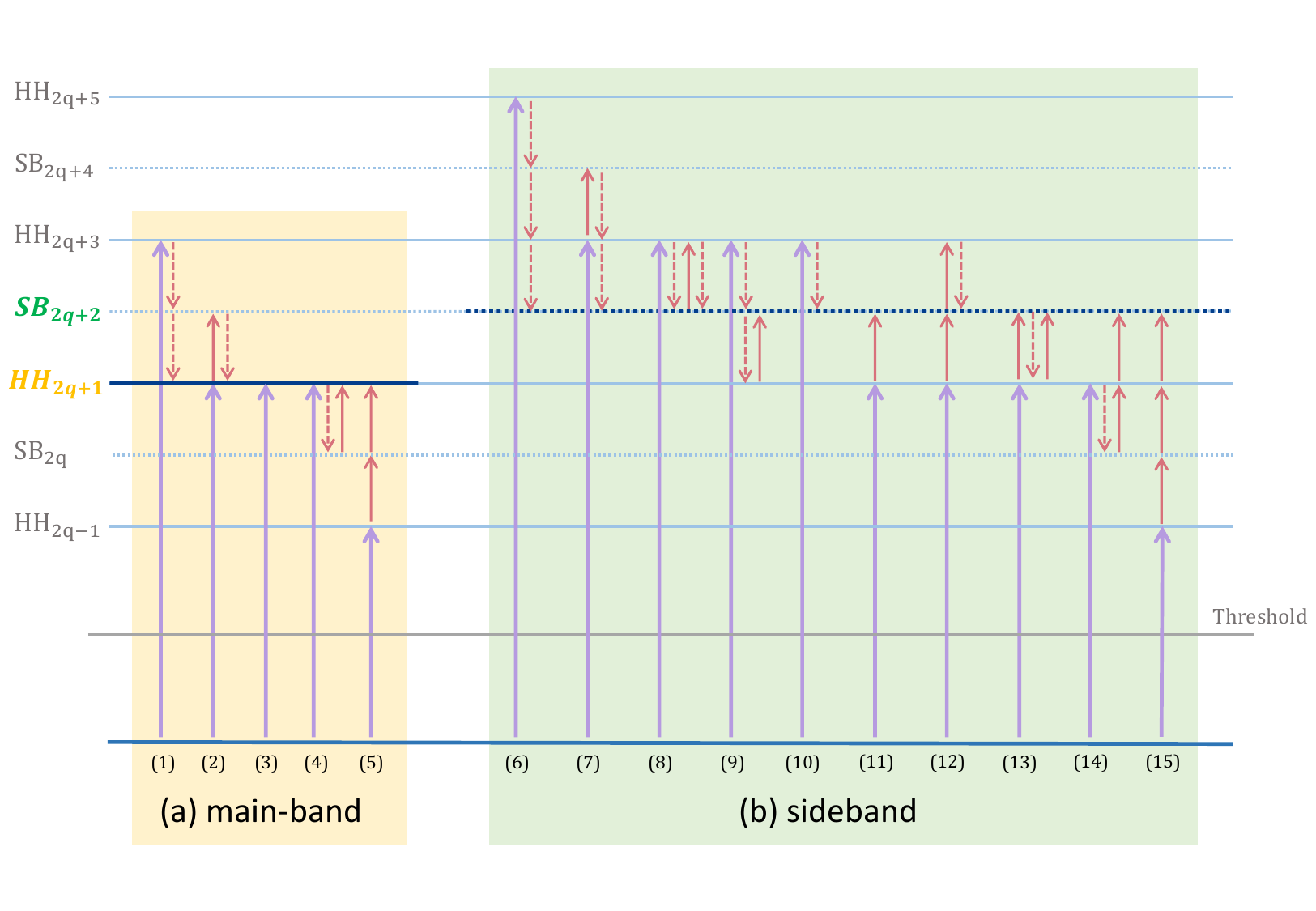}
\caption{ a) The ionization pathways 1 to 5 from the ground state to the (2q+1)-th order main-band ($\rm HH_{\rm 2q+1}$) and (b) the pathways 6 to 15 to the (2q+2)-th order sideband ($\rm SB_{\rm 2q+2}$). The violet arrows denote the absorption of the XUV photon. The red arrows denote the emission (dashed) and absorption (solid) of the IR photon, respectively. Here we only selectively show the pathways in the time order where the XUV photon is absorbed first.}
\label{channel}
\end{figure*}

More recently other experimental set-ups~\cite{NaturePraveen,PhysRevA.107.022801} that require a minimum of three or four photons have been used: one ionizing high-energy photon, and several low-energy photons.  
In addition, at  higher laser intensities, the RABBIT signal can be contaminated  by the exchange of more than one IR photon, and 
the onset of such effects was indeed recently investigated experimentally in helium \cite{Jiang2025}. Both these situations can of course be modeled with the
time-dependent Schr{\"o}dinger equation, but it typically requires heavy calculations and  the  many-body effects that can be included are limited. 
It is thus interesting to use perturbation theory to 
investigate how additional photons contribute to  phase and amplitude, and  to what extent it is possible to re-use the analytical formula in higher orders. 

The possibility to re-use the analytical formula 
 from Refs.~\cite{marcus:tutorial:2012,Dahlstrom201353}
in higher orders has indeed been  discussed in the literature in recent times. 
Bharti {\it et al.}~\cite{PhysRevA.103.022834}  
tried to extend it to multi-sideband RABBIT schemes,  in particular to  a three-sideband scheme involving three- and four-photon transitions. 
The multi-photon transitions were then assumed to be separable into a one-photon bound-continuum transition followed by several subsequent steps of continuum-continuum transitions, all being  on-shell, i.e. between continuum states differing in energy by the amount provided by the photon. 
The approximation was checked by comparison with  the phases of the outgoing wave packet  as obtained for atomic hydrogen through
 solutions of the time-dependent Schrödinger equation. An orbital angular momentum dependence for the phases of low-energy sidebands was evident,  but the authors concluded that for the phase  the approximation, which  improves with increasing  electron kinetic energies, is  appropriate. 

 Benda {\it et al.}~\cite{PhysRevA.111.013110} later
 reexamined the universal continuum-continuum formula and applied the IR correction separately for each photoelectron partial wave.  With this approach they studied  the photoelectron angular dependence regarding both phase and amplitude and validated the result by comparison with  R-matrix calculations.  They extended this method also to multi-photon transitions and argued that when the analytical formula 
 is used in higher orders, the amplitudes should be scaled by a factor $1/n!$, where $n$ is the number of above-threshold photons being exchanged. This conclusion is based on the mathematics of the calculations of the transition matrix element using  Coulomb-Green's functions~\cite{PhysRevA.35.3758}. Finally,  a recent experiment~\cite{rajendran2026breakdownisotropicasymptoticapproximation} has 
 used a self-referencing approach  to demonstrate the limitations  of the analytical formula in higher orders. 

Here we set out to  calculate the three- and four-photon matrix elements that are needed  to  model above-threshold ionization in higher orders. For this we are  using a numerical method based on a primitive  B-spline basis set and  exterior complex scaling. This method is applicable to many-electron atoms, but is here restricted to hydrogen where  comparison can be made with a Green's function formalism  based on analytical solutions to the Coulomb problem. The fact that for the lowest-order continuum-continuum result the difference between a pure Coulomb field and that of a singly charged  atomic ion is small, as discussed above, indicates further that more general conclusions can be drawn from such a calculation. The calculations are done in both length and velocity gauges.  We present ab initio results for up to three IR photons in addition to the ionizing XUV photon and discuss
the general behaviour. For large-enough photoelectron energies it is possible to construct a modified analytical formula. This formula explains the scaling advocated in Ref.~\cite{PhysRevA.111.013110} for the cases of pure IR absorption or emission. For photon-interaction paths where IR photons are both absorbed and emitted, other scaling laws apply.

The physical situations  studied here are illustrated in 
Fig.\,\ref{channel}, where   possible ionization pathways,
caused by
a comb of odd harmonics, $(2q+1) \omega$, in the presence of a laser field of frequency $\omega$, are shown. In addition to the lowest-order pathways in traditional RABBIT, 
Fig.\,\ref{channel}b) pathway 10-11, 
emission and absorption of additional 
 IR photons may contribute.
 
 Fig.\,\ref{channel}(a) shows  pathways to reach the   $\rm HH_{\rm 2q+1}$ - main-band through the exchange of up to two IR photons in addition to the XUV photon. 
 Pathways 2 and 4 emanate from the same harmonic as  the direct path (3), while pathways 1 and 5 involve adjacent harmonics.
Fig.\,\ref{channel}(b) displays pathways reaching the  $\rm SB_{\rm 2q+2}$-sideband through the  exchange of up to three IR photons. 
Here some (pathways 7-9) involve the same harmonics as  the traditional RABBIT emission path (10), while others (pathways 12-14) involve the same pathways as the RABBIT absorption path (11). To access pathways 6 and 15, adjacent harmonics are needed. 
Note that Fig.\,\ref{channel} only selectively displays the pathways in which the XUV photon is absorbed first. Within each pathway all  permutations,
regarding photon-interaction order, are allowed,  although the dominating contributions are generally coming from the order shown.
In the calculations below we will study both the three- and four- photon pathways without \textit{re-emission} of IR photons (e.g., pathways 1, 5, 6, 15 in Fig.\,\ref{channel}), as well as those with absorption and re-emission of a pair of IR photons (e.g., pathways 2, 4, 7, 8, 9, 12, 13, 14).

\section{Theory}

In the non-relativistic regime, 
the interaction of an atom with a laser field is described by
the time-dependent Schr\"odinger equation:
\begin{equation}
    i \hbar \frac{\partial\Psi(\textbf{r},t)}{\partial t}=\left[\hat{H}_0+\hat{H}_{\rm int}(t)\right]\Psi(\textbf{r},t), 
    \label{TDSE}
\end{equation}
and  time-dependent perturbation theory can be used to expand the wave function, $\Psi(\textbf{r},t)$, to arbitrary order of the photon interaction. A photoelectron will in this framework  be described  as  a sum of so-called perturbed wave functions of definite order of the interaction with the light field~\cite{M_Aymar_1981}. While this is a common approach in the lowest order,  its application to higher-order interactions taking place in the continuum requires special attention. Below the lowest-order formalism will be briefly  outlined in order to prepare for the higher-order treatment. 

We will  restrict the description to a hydrogen-like system where
$\hat{H}_0=\textbf{p}^2/2m+V(\textbf{r})$, and $V(\textbf{r})$ is the nuclear Coulomb potential, proportional to $eZ/r$.  
The position and canonical momentum operators of the electron are $\textbf{r}$ and $\textbf{p}=-i\hbar\nabla$, respectively. 

Semiclassically,  and within the electric-dipole approximation, the light-matter interaction term $\hat{H}_{\rm int}(t)$ can be  written in either length, $\hat{H}_{\rm int}^{\rm L} = e\textbf{E}(t)\cdot\textbf{r}$, or velocity, $\hat{H}_{\rm int}^{\rm V} = \left(e/m\right)\textbf{A}(t)\cdot\textbf{p}$, form. Here we will assume light 
 linearly polarized along the $\hat{z}$-direction, and write 
the vector potential as
$\textbf{A}(t)=A_0\hat{z} e^{\mp i\Omega t}$, for photon absorption and emission respectively.
The external electric field is thus
$\textbf{E}(t)=-d\textbf{A}(t)/dt = \pm i\Omega \textbf{A}(t) $.   In the following we will mostly use  a form of 
 the dipole transition operator,  $\hat{\mathcal{D}}_{\rm z}^{\Omega}$,  which is to be multiplied by the electric field in both gauges:
\begin{equation}
\begin{cases}
\hat{H}_{\rm int}^{\rm L}(t)=\hat{\mathcal{D}}_{\rm z,L}^{\Omega} E_{\Omega}=e\hat{z}\cdot\textbf{r} E_{\Omega}&\\
\hat{H}_{\rm int}^{\rm V}(t)=
\hat{\mathcal{D}}_{\rm z,V}^{\Omega} E_{\Omega}=
\left(-ie/m\right)\hat{z}\cdot\textbf{p} E_{\Omega}/\left(\pm \Omega\right)&\\
\end{cases}
\label{hint}
\end{equation}
and most of the formalism below can thus be given in gauge-independent form. Only when necessary will the operator be labeled with L and V. 

We will further separate radial and angular parts, and only treat the radial one numerically. 
Since the nuclear potential is spherically symmetric, the eigenstates of $\hat{H}_0$ can be separated as
\begin{align*}
    \frac{P_{\ell}\left(r\right)}{r} Y_{\ell,m_{\ell}}\left(\theta,\phi\right)
\end{align*}
where the $P_{\ell}\left(r\right)$:s are eigenstates  of the radial Hamiltonin
\begin{align}
 h_{\ell} \left(r\right) = - \frac{\hbar^2}{2m} \frac{\partial^2}{\partial r^2} + 
   \frac{\hbar^2}{2m} \frac{\ell \left(\ell +1\right)}{r^2} - \frac{e^2}{4 \pi \epsilon_0} \frac{Z}{r}.
   \label{hradial}
\end{align}
Regarding the interaction part of the Hamiltonian,
 the Wigner-Eckart theorem can be used to write the  matrix elements of the dipole-interaction term $\hat{\mathcal{D}}_{\rm z}^{\Omega}$ as:
\begin{align}
   \langle s\vert \hat{\mathcal{D}}_{\rm z}^{\Omega}\vert r\rangle
   = (-1)^{\ell_s  - m_s}\left(\begin{array}{ccc}
   \ell_s & 1 & \ell_r\\
   - m_s & 0 & m_r 
   \end{array}
    \right)
     \langle s\vert \vert {\mathbf{D}}^{\Omega}\vert \vert r\rangle
     \label{reduced}
\end{align}
where the {\it reduced matrix element} on the right-hand side is independent of magnetic quantum numbers, while  the phase and the $3j$-symbol are independent of the choice of gauge. From Eq.~(\ref{reduced}) it is evident that linearly polarized light  does not alter the magnetic quantum number.  In the following we will discuss
matrix elements of  ${\mathbf{D}}^{\Omega}$, and include the phase and $3j$-symbol from Eq.~(\ref{reduced}) only when physical quantities are calculated and  when several channels are summed over.

\subsection{The asymptotic form of the photoelectron wave packet}
The radial part of the photoelectron wave packet created in the angular momentum channel $\ell_1$, created  when an initially bound electron in a state $a$ absorbs 
  a photon, $\Omega$, with enough energy to ionize the system, is
  asymptotically proportional to an outgoing Coulomb function $H^+_{k_1,\ell_1}\left( r\right)$:
\begin{align}
    \rho_{\Omega, a, \ell_1}^{\left(1, k_1\right)}  \left(r\right) \rightarrow  - \pi \textrm{M}_{q_1, a}^{\left(1\right)} (\Omega)
    H^+_{k_1,\ell_1}\left( r\right), 
    \label{rho1}
    \end{align}
    where the long-range behavior of the energy-normalized Coulomb function is 
\begin{align}
    H^+_{k_1,\ell_1}\left( r\right) \rightarrow 
   \sqrt{\frac{2m}{\pi k_1\hbar^2}} 
    e^{i\left(k_1r + \frac{Z}{k_1a_0}\ln 2k_1r -\ell \frac{\pi}{2} +\sigma_{Z,k_1,\ell_1} +\delta \right)},  \nonumber \\
    {\rm when} \,\,
r\rightarrow \infty.
\label{H+}
\end{align}
A more detailed discussion can be found in Ref.~\cite{Dahlstrom201353}.
The amplitude of the outgoing wave, and thus the probability of the ionization process,  is governed by 
the electric dipole transition matrix element. Here we will define the {\it perturbed wave function}, $\rho$, to be proportional to the reduced matrix element, 
\begin{align}
\textrm{M}_{q_1, a}^{\left(1\right)}(\Omega)=\langle q_1 \mid \mid {\mathbf{D}}^{\Omega} \mid \mid a \rangle.
\end{align}
 The final continuum state is denoted with $q_1$ and has momenta $k_1$ and $\ell_1$, where  $\hbar^2 k_1^2/2m = \epsilon_a +\Omega$.
The phase of the outgoing wave is affected by the Coulomb phase: 
\begin{align}
    \sigma_{Z,k_1,\ell_1}=\arg \left[\Gamma \left( \ell_1+1 -i\frac{Z}{k_1a_0}\right) \right].
\end{align}
and by a possible contribution from a non-Coulomb local potential $\delta$. For a hydrogen-like  system $\delta=0$, and it will be left out in the following. 

In analogy with Eq.~(\ref{rho1}) we can write  the asymptotic form of the perturbed wave functions describing the photoelectron after absorption of one   ionizing photon with energy $\hbar \Omega$, plus absorption or emission of one, two, three, $\ldots$  photons:
\begin{align}
    \rho_{\Omega ,\omega_1 , \ldots,  \omega_{j-1}, a, \ell_j}^{\left(j, k_j\right)}  \left( r\right) 
     \rightarrow
     - \pi \textrm{M}_{q_j, a}^{\left(j\right)}\left(\Omega, \omega_1,\ldots,  \omega_{j-1} \right) \nonumber \\
     \times
     H^+_{k_j,\ell_j}\left( r\right),
    \label{rhoj}
\end{align}
where
\begin{align*}
\frac{\hbar^2 k_j^2}{2m}
    = \epsilon_a + \hbar\Omega + \sum_{n<j} c_n \hbar \omega_n.
\end{align*}
with $c_n=1$ for absorption and $c_n=-1$ for emission. 
For $j=2$ the needed second-order matrix element is,  for each angular momentum channel $\ell_a \rightarrow \ell_1 \rightarrow \ell_2$, calculated as
\begin{align}
\textrm{M}_{q_2,a}^{(2)}(\Omega, \omega_1)=
\lim_{ \varepsilon \to 0^{+}}
\sum_{p}\kern-1.35em\int\frac{\langle q_2\vert \vert{\mathbf{D}}^{\omega_1}\vert \vert p\rangle\langle p\vert\vert {\mathbf{D}}^{\Omega}\vert \vert a\rangle}{\epsilon_a +\hbar \Omega -\epsilon_{p}+i\varepsilon},
\label{A2}
\end{align}
where the combined sum and integral sign denotes summation over discrete eigenstates of $h_{\ell_1}$, and integration over continuum states. The final state $q_2$ in Eq.~(\ref{A2}) is the 
energy-normalized {\it regular} Coulomb function, $F_{k_2,\ell_2}\left(r\right)$,  i.e. identical to the imaginary part of an  outgoing wave,  cf.~Eq.~(\ref{H+}), and it approaches a $\sin$-function when $r\rightarrow \infty$.

The second-order matrix element in Eq.~(\ref{A2}), as well as higher-order matrix elements, is inherently complex  due to the poles in the energy denominators, and contributes thus with extra energy-dependent phases to the photoelectron wave function.

\subsection{Perturbed wave-function equations}

\begin{figure}[t]
\includegraphics[width=0.5\textwidth]{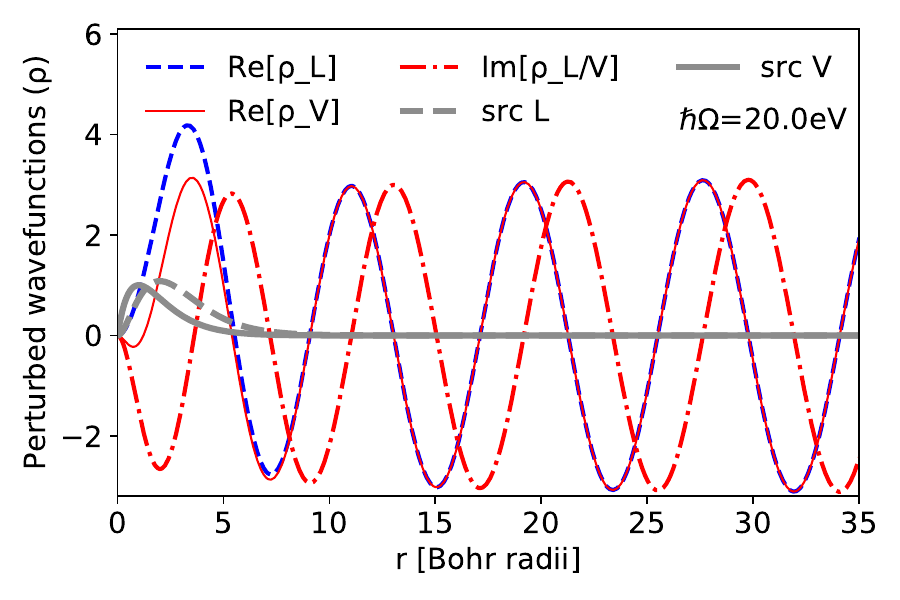}
\caption{The real and imaginary parts of the first-order perturbed wave function $\rho_{\Omega, a}^{\left(1, k_1,\ell_1 \right)}\left(r\right)$, describing $1s + \Omega \rightarrow \epsilon_p$ ionization in hydrogen, as obtained with  photon energy $\hbar\Omega=20$~eV. The blue dashed  (red solid) lines correspond to the real part of the perturbed wave function in the length (velocity) gauge. The red dashed-dotted line shows the imaginary part which is identical in the two gauges. The gray lines show the source terms in each gauge. These terms are real and thus affect only the real part of the corresponding perturbed wave functions.}
\label{rho1_VL}
\end{figure}

Starting from Eq.~(\ref{TDSE}) one can derive the equation 
for the first-order perturbed wave function, $\rho_{\Omega,a,\ell_1}^{\left(1, k_1\right)}$, which is:
\begin{align}
    \left(\epsilon_a +\hbar \Omega   -  h_{\ell_1}\right)
     \rho_{\Omega,a,\ell_1}^{\left(1, k_1\right)} \left( r\right)  
    = \mathbf{D}^{\Omega}\vert \vert a\rangle.
    \label{rho1eq}
\end{align}
Details of the derivation  can be found  e.g. in Ref.~\cite{vinbladh2019}.
The eigenstates of $h_{\ell_1}$ can now  be used to construct  the solution:
\begin{align}
\rho_{\Omega,a,\ell_1}^{\left(1, k_1\right)} \left( r\right) 
=\lim_{ \varepsilon \to 0^{+}}
\sum_{p}\kern-1.35em\int 
\frac{\mid  p \rangle \langle p  \mid  \mid{\mathbf{D}}^{\Omega} \mid \mid a \rangle }{\epsilon_a +\hbar \Omega -\epsilon_{p}  + i\varepsilon}, 
\label{rho1diff}
\end{align}
 since
$\rho_{\Omega,a,\ell_1}^{\left(1, k_1\right)}$
behaves as indicated in Eq.~(\ref{rho1}-\ref{H+})
 it can easily be inspected at sufficiently large distances from the origin to extract its phase and amplitude. 
 Examples of first-order perturbed wave functions 
are given in Fig.~\ref{rho1_VL}, in both length and velocity gauge.
The source terms on the right-hand side of Eq.~(\ref{rho1eq}) are different in the two gauges  (shown in gray in Fig.~\ref{rho1_VL}). This affects the perturbed wave functions  close to the origin, but at large distances both phase and amplitude of $\rho_{\Omega,a,\ell_1}^{\left(1, k_1\right)}$ in the two gauges agree.

 Comparison with Eq.~(\ref{A2}) shows further that  equipped with 
 $\rho_{\Omega,a,\ell_1}^{\left(1, k_1\right)}$, 
 $\textrm{M}_{q_2,a}^{(2)}$
 can be  calculated directly as
 \begin{equation}
\textrm{M}_{q_2,a}^{(2)}(\Omega, \omega_1)= 
\langle q_2\vert \vert {\mathbf{D}}^{\omega_1} \vert \vert\rho_{\Omega,a,\ell_1}^{\left(1, k_1\right)}\rangle.
\label{A2_v2}
\end{equation}

\begin{figure}[t]
\includegraphics[width=0.50\textwidth]{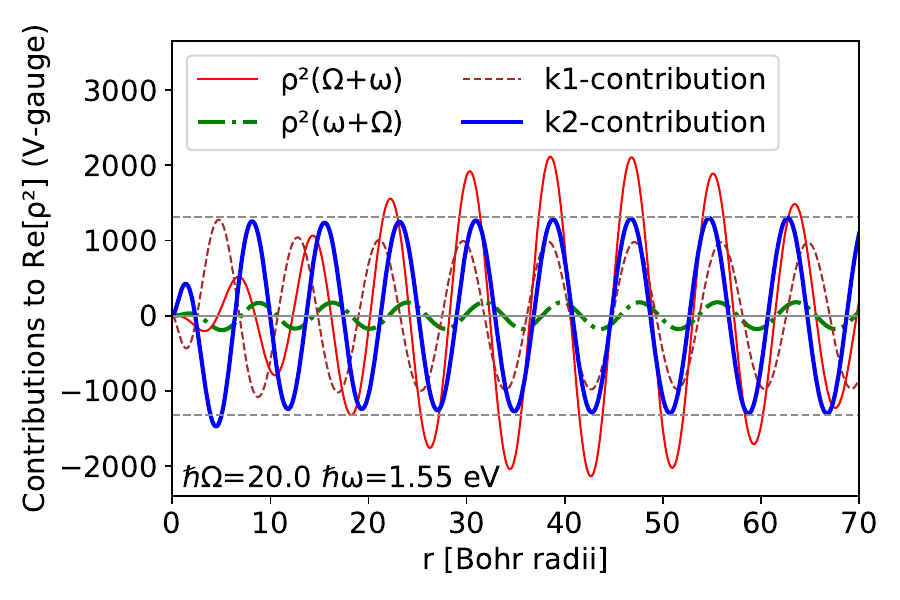}
\caption{The  velocity gauge second-order perturbed wave functions $\rho_{\Omega,\omega,a}^{\left(2\right)}$ (thin red line) and the reversed photon-order $\rho_{\omega,\Omega,a}^{\left(2\right)}$ (green thick dashed-dotted  line). Only the real parts are shown for better visibility. 
While $\rho_{\omega,\Omega,a}^{\left(2\right)}$ oscillates with a unique frequency, $k_2$, $\rho_{\Omega,\omega,a}^{\left(2\right)}$ includes both a
$k_1$-component, shown as a thin dashed brown  line, and a 
$k_2$-component. The $k_2$-components from both time-orders are 
shown as the thick solid blue line. 
 The photon energies are $\hbar\Omega=20$~eV, $\hbar\omega_1=1.55$~eV and the ionization path $1s\rightarrow \varepsilon_1p\rightarrow \varepsilon_2d$. The dashed horizontal lines indicate the expected amplitude of the  \textit {on-shell} $k_2$-component  according to Eq.~(\ref{rhoj}).}
\label{rho2_V}
\end{figure}

Following the pattern from Eq.~(\ref{rho1diff}) we  can write down 
an equation for the interaction with, first, the $\Omega$-photon field, and then with 
the $\omega_1$-photon field. The bound initial state on the right-hand side of Eq.~(\ref{rho1eq}) is now replaced 
with the first-order perturbed wave function. Assuming absorption of both photons, we get: 
\begin{align}
    \left(\epsilon_a +\hbar \Omega + \hbar \omega_1  - h_{\ell_2}\right)
     \rho_{\Omega, \omega_1 ,a,\ell_2}^{\left(2\right)} \left( r\right)  
    = {\mathbf{D}}^{\omega_1}\vert \vert   \rho_{\Omega,a,\ell_1}^{\left(1\right)}\rangle .
    \label{rho2eq}
\end{align}
The opposite time-order, 
\begin{align}
    \left(\epsilon_a +\hbar \Omega + \hbar \omega_1  - h_{\ell_2}\right)
     \rho_{\omega_1, \Omega ,a,\ell_2}^{\left(2\right)} \left( r\right)  
    = {\mathbf{D}}^{\Omega}\vert \vert   \rho_{\omega_1,a,\ell_1}^{\left(1\right)}\rangle,
    \label{rho2eq_opp}
\end{align}
i.e. absorption of $\omega_1$ first and 
$\Omega$ second is also a possibility. This weaker  path to two-photon absorption is often neglected, but will be kept here  for completeness and since it is needed when length and velocity gauges are compared. Curly brackets, $\{\Omega, \omega\}$, will be used to indicate summation over all time-orders.
Velocity gauge results for both time orders are shown in Fig~\ref{rho2_V}. Here it is evident that $\rho_{\Omega, \omega_1 ,a,\ell_2}^{\left(2\right)}$ (thin red line) is a superposition  of more than one   oscillating wave. Closer inspection will reveal that  it is a superposition of  two frequencies,  one  corresponding to $k_1$ (thin dashed brown line), and one 
 corresponding to $k_2$. The  thick blue line shows the full $k_2$-component, i.e. from both time-orders. 
The two components will be called $\rho_{\Omega, \omega_1 ,a,\ell_2}^{\left(2,k_1\right)}$ and $\rho_{\Omega, \omega_1 ,a,\ell_2}^{\left(2,k_2\right)}$, respectively, and the separation procedure will be discussed further below.
The long-range amplitude of 
$\rho_{\{\Omega, \omega_1\} ,a,\ell_2}^{\left(2,k_2\right)}$
 agrees well with the prediction from Eq.~(\ref{rhoj}), as indicated by horizontal lines in Fig.~\ref{rho2_V}, where the second-order matrix elements are calculated from Eq.~(\ref{A2}),  and the corresponding matrix element with the opposite time-order of the photon fields.

It might be tempting to assume that only the \textit{on-shell} component in Fig~\ref{rho2_V} has  physical meaning, but also the $k_1$-component is allowed at an intermediate stage 
and is thus  needed to calculate higher-order photon interactions. The third order matrix element,  $\textrm{M}_{q_3,a}^{(3)}$, is consequently obtained as
 \begin{align}
\textrm{M}_{q_3,a}^{(3)}(\Omega, \omega_1, \omega_2)= 
\langle q_3\vert \vert {\mathbf{D}}^{\omega_2} \vert \vert\rho_{\{\Omega,\omega_1\},a,\ell_2}^{\left(2\right)}\rangle = \nonumber\\
\langle q_3\vert \vert {\mathbf{D}}^{\omega_2} \vert \vert\rho_{\Omega,\omega_1,a,\ell_2}^{\left(2,k_1\right)} +
\rho_{\{\Omega,\omega_1\},a,\ell_2}^{\left(2,k_2\right)}
\rangle.
\label{M3}
\end{align}
An example of how different terms contribute is given in Table~\ref{M3Table} below.  In the following we will call the path $a \rightarrow k_1 \rightarrow k_2 \rightarrow k_3$ the on-shell path to $k_3$.

The pattern seen for the second-order perturbed wave function prevails in higher orders. The 
 third-order perturbed wave function will be a superposition of $k_1$,  $k_2$, and  $k_3$, the fourth $k_1$,  $k_2$, $k_3$, and  $k_4$, of and so on.

\subsection{Separation of frequencies}
\label{subsection:separation}
We will here just discuss the separation of frequencies in velocity gauge. The more involved procedure in length gauge is treated in Appendix~\ref{green_func}.

The right-hand side of  the equation for the first-order perturbed wave function, Eq.~(\ref{rho1eq}), is localized and thus its long-range solution will be proportional to  the homogeneous solution,  i.e. to  the $k_1$-Coulomb solution.  
The homogeneous solution to  the  equation for the second-order perturbed wave function,  Eq.~(\ref{rho2eq}), is  indeed the $k_2$-Coulomb solution, but here 
 the right-hand side is not localized, and thus this is not the only long-range behavior allowed. 
 $\rho_{\Omega,a,\ell_1}^{(1,k_1)}$, and consequently also  the velocity gauge right-hand side, will for large $r$ be proportional to the $k_1$-Coulomb solution. A reasonable ansatz is thus that the  solution 
 to Eq.~(\ref{rho2eq})
 is a superposition of  one term which when $r\rightarrow \infty$ is proportional to  the $k_1$-Coulomb solution, and one term  which in the same region is proportional to  the $k_2$-Coulomb solution. We label them with $k_1$ and $k_2$ respectively and write
 \begin{align}
    \rho_{\Omega, \omega_1 ,a,\ell_2}^{\left(2\right)} \left( r\right) 
   = \rho_{\Omega, \omega_1 ,a,\ell_2}^{\left(2,k_1\right)} \left( r\right) +
    \rho_{\Omega, \omega_1 ,a,\ell_2}^{\left(2,k_2\right)}\left( r\right).
\end{align}
 Equation~(\ref{rho2eq}) now gives :
\begin{align}
    \left(\epsilon_a +\hbar \Omega + \hbar \omega_1  - h_{\ell_2}\right)
    \left(\rho_{\Omega, \omega_1 ,a,\ell_2}^{\left(2,k_1\right)}\left( r\right) +
    \rho_{\Omega, \omega_1 ,a,\ell_2}^{\left(2,k_2\right)}\left( r\right)\right) \nonumber \\ 
    = {\mathbf{D}}^{V,\omega_1}\vert \vert   \rho_{\Omega,a,\ell_1}^{\left(1\right)}\rangle
    \label{rho2eq_longrange}
\end{align}
For large enough $r$, $\rho_{\Omega, \omega_1 ,a,\ell_2}^{\left(2,k_1\right)}$ 
is the homogeneous solution to Eq.~(\ref{rho1eq}) i.e.
\begin{align}
     \left(\epsilon_a +\hbar \Omega  - h_{\ell_2}\right)\rho_{\Omega, \omega_1 ,a,\ell_2}^{\left(2,k_1\right)}\left( r\right)\rightarrow 0 \, \, 
     {\rm when \, \, } r\rightarrow \infty,
\end{align}
here the angular momentum part of $h_{\ell}$ has no significance  since it  scales as $r^{-2}$. 
The equation for the $k_2$-component can in this region thus be written as:
\begin{align}
    \left(\epsilon_a +\hbar \Omega + \hbar \omega_1  - h_{\ell_2}\right)
    \rho_{\Omega, \omega_1 ,a,\ell_2}^{\left(2,k_2\right)}\left( r\right) 
    \rightarrow \nonumber \\ 
      {\mathbf{D}}^{V,\omega_1}\vert \vert   \rho_{\Omega,a,\ell_1}^{\left(1\right)}\rangle -\hbar \omega_1   \rho_{\Omega, \omega_1 ,a,\ell_2}^{\left(2,k_1\right)} \left( r\right), \,  {\rm when \, \, } r\rightarrow \infty.
    \label{rho2eq_longrange2}
\end{align}
If now
\begin{align}
    \rho_{\Omega, \omega_1 ,a,\ell_2}^{\left(2,k_1\right)} \left( r\right) \rightarrow 
    \frac{1}{\hbar \omega_1}\ {\mathbf{D}}^{V,\omega_1}\vert \vert   \rho_{\Omega,a,\ell_1}^{\left(1\right)}\rangle
   \,\,{\rm when \, \, r \rightarrow \infty}
   \label{rho2k1}
\end{align}
the right-hand side of Eq.~(\ref{rho2eq_longrange2}) approaches zero for large $r$, and  in this region 
 $\rho_{\Omega, \omega_1 ,a,\ell_2}^{\left(2,k_2\right)}$ must be 
 the solution to the homogeneous equation and thus proportional to a  $k_2$-Coulomb function.  
 
 Calculation of $\rho_{\Omega, \omega_1 ,a,\ell_2}^{\left(2,k_2\right)}$
 as 
 \begin{align}
     \rho_{\Omega, \omega_1 ,a,\ell_2}^{\left(2,k_2\right)}\left( r\right)  =
     \rho_{\Omega, \omega_1 ,a,\ell_2}^{\left(2\right)}\left( r\right) -
       \frac{1}{\hbar \omega_1}\ {\mathbf{D}}^{V,\omega_1}\vert \vert   \rho_{\Omega,a,\ell_1}^{\left(1\right)}\rangle
     \label{separation}
 \end{align}
 shows that this is indeed the case. 
 This is  thus the separation procedure used to split up $ \rho_{\Omega, \omega_1 ,a,\ell_2}^{\left(2\right)} \left( r\right)$ in Fig.~\ref{rho2_V}. At large distances 
  $\rho_{\Omega, \omega_1 ,a,\ell_2}^{\left(2,k_2\right)}$ can thus be interpreted as the outgoing wave packet after absorption of two photons, with an amplitude proportional to $\textrm{M}^{\left(2\right)}_{q_2,a}$ according to Eq.~(\ref{rhoj}). 
 Note that it is only at large distances from the nucleus that this separation has a clear physical meaning. At small distances 
  $\rho_{\Omega, \omega_1 ,a,\ell_2}^{\left(2,k_1\right)}$ and $\rho_{\Omega, \omega_1 ,a,\ell_2}^{\left(2,k_2\right)}$ 
 often partly cancel (cf.~Fig.~\ref{rho2_V}), and both
 are, as discussed above,  needed to calculate  $\textrm{M}^{\left(3\right)}_{q_3,a}$.

The equation for the third-order perturbed wave function is
 \begin{align}
  \left(\epsilon_a +\hbar \Omega + \hbar \omega_1 + \hbar \omega_2 - h_{\ell_3}\right)
   \rho_{\Omega, \omega_1 , \omega_2,a,\ell_3}^{\left(3\right)}\left( r\right)
 =  \nonumber \\
 {\mathbf{D}}^{V,\omega_2}\rho_{\Omega, \omega_1 ,a,\ell_2}^{(2)} 
 = {\mathbf{D}}^{V,\omega_2}\left(\rho_{\Omega, \omega_1 ,a,\ell_2}^{(2,k_2)}
    + \rho_{\Omega, \omega_1 ,a,\ell_2}^{(2,k_1)}
    \label{usualEqforrho3}
 \right)
\end{align}
and following the same reasoning as above, the $k_3$-component is obtained as
\begin{align}
    \rho_{\Omega, \omega_1 , \omega_2,a,\ell_3}^{\left(3,k_3\right)}\left( r\right) =
    \rho_{\Omega, \omega_1 , \omega_2,a,\ell_3}^{\left(3\right)}\left( r\right)-
    \rho_{\Omega, \omega_1 , \omega_2,a,\ell_3}^{\left(3,k_2\right)}\left( r\right)  \nonumber \\ -
    \rho_{\Omega, \omega_1 , \omega_2,a,\ell_3}^{\left(3,k_1\right)}\left( r\right)
\end{align}
with 
\begin{align}
    \rho_{\Omega, \omega_1 , \omega_2,a,\ell_3}^{\left(3,k_2\right)}\left( r\right) =
    \frac{1}{\hbar \omega_2} {\mathbf{D}}^{V,\omega_2}\rho_{\Omega, \omega_1 ,a,\ell_2}^{(2,k_2)}
    \,\, {\rm and}
    \nonumber \\
     \rho_{\Omega, \omega_1 , \omega_2,a,\ell_3}^{\left(3,k_1\right)}\left( r\right) =
    \frac{1}{\hbar \omega_1 + \hbar \omega_2} {\mathbf{D}}^{V,\omega_2}\rho_{\Omega, \omega_1 ,a,\ell_2}^{(2,k_1)}
    =  
    \nonumber \\
    \frac{1}{\hbar \omega_1 + \hbar \omega_2}{\mathbf{D}}^{V,\omega_2}\frac{1}{\hbar \omega_1} {\mathbf{D}}^{V,\omega_1}\rho_{\Omega, a,\ell_1}^{(1,k_1)}.
\end{align}
If $\omega_1 \neq \omega_2$, there are two time-orders which should be summed over. 
 A particularly interesting case  here is when $\omega_1 = -\omega_2$. Adding the paths $\Omega \pm \omega \mp\omega$,  we get the resulting equation for $\rho^{(3)}$ as:
 \begin{align}
  \left(\epsilon_a +\hbar \Omega  - h_{\ell_3}\right)
   \rho_{\Omega,\left\{ \omega , -\omega\right\},a,\ell_3}^{\left(3\right)}\left( r\right)
 =  \nonumber \\
 ={\mathbf{D}}^{V,-\omega}\left(\rho_{\Omega, \omega ,a,\ell_2}^{(2,k_2)}
    + \rho_{\Omega, \omega ,a,\ell_2}^{(2,k_1)} \right) + \nonumber \\
    {\mathbf{D}}^{V,\omega}\left(\rho_{\Omega, -\omega ,a,\ell_2}^{(2,k'_2)}
    + \rho_{\Omega, -\omega ,a,\ell_2}^{(2,k_1)} \right) = \nonumber \\
    {\mathbf{D}}^{V,-\omega}\rho_{\Omega, \omega ,a,\ell_2}^{(2,k_2)} +
     {\mathbf{D}}^{V,\omega}\rho_{\Omega, -\omega ,a,\ell_2}^{(2,k'_2)},
    \label{equalEqforrho3}
\end{align}
where the curly brackets on the left-hand side denote summation over the two time-orders. As indicated in the last equality in Eq.~(\ref{equalEqforrho3}), the two $k_1$-terms on the right-hand side cancel each other. This can be seen from Eq.~(\ref{rho2k1}), which shows that
$\rho_{\Omega, \pm \omega ,a,\ell_2}^{(1,k_1)}$ are identical, and from Eq.~(\ref{hint}) which gives opposite signs of the operator for $+\omega$ and $-\omega$. The third-order perturbed wave-function will thus just include the $k_1$-component generated by the left-hand side. The energy after three photons is the same as after one photon  and the  $k_3=k_1 $ - component  is
\begin{align}
   \rho_{\Omega,\left\{ \omega , -\omega\right\},a,\ell_3}^{\left(3,k_3=k_1\right)}\left( r\right)  =
    \rho_{\Omega,\left\{ \omega , -\omega\right\},a,\ell_3}^{\left(3\right)}\left( r\right) - \nonumber \\
    \rho_{\Omega, \omega , -\omega,a,\ell_3}^{\left(3,k_2\right)}\left( r\right) 
    -
    \rho_{\Omega, -\omega , \omega,a,\ell_3}^{\left(3,k'_2\right)}\left( r\right) =
      \rho_{\Omega,\left\{ \omega , -\omega\right\},a,\ell_3}^{\left(3\right)}\left( r\right) -
      \nonumber \\ 
      \frac{1}{-\hbar \omega }  {\mathbf{D}}^{V,-\omega}  
      \rho_{\Omega, \omega ,a,\ell_2}^{\left(2,k_2\right)}\left( r\right) -
       \frac{1}{\hbar \omega }  {\mathbf{D}}^{V,\omega}  
      \rho_{\Omega, -\omega ,a,\ell_2}^{\left(2,k'_2\right)}\left( r\right).
      \label{rho3equal}
\end{align}

Finally, we can conclude that in  the situation when photons are {\it not} absorbed and re-emitted with the same energy
separation, the procedure can be generalized to  higher orders as
 \begin{align}
     \mid \rho_{\Omega,\omega_1,\ldots \omega_{i-1}}^{(i,k_i)} \rangle \rightarrow 
     \mid \rho_{\Omega,\omega_1,\ldots \omega_{i-1}}^{(i)}  \rangle- \nonumber \\
      \frac{1}{\hbar \left(\sum_{n=1}^{i-1} \omega_n -\sum_{n=1}^{j-1}  \omega_n )\right)}\ {\mathbf{D}}^{V,\omega_{i-1}}\vert \vert 
     \sum_{j<i}   \rho_{\Omega,\omega_1,\ldots \omega_{i-2}}^{(i-1,k_j)} \rangle,
     \label{separateall}
 \end{align}
 while the case when the photons are re-emitted needs special consideration as shown in  Eq.~(\ref{rho3equal}).

 The separation procedure in the length gauge is discussed in 
 Appendix~\ref{green_func} and Appendix~\ref{LG_ud_pert}.

\subsection{\label{on_shell1} The  asymptotic approximation beyond the on-shell contributions}
\label{subsection:approx}
The analytical expression for the continuum-continuum matrix element~\cite{marcus:tutorial:2012,Dahlstrom201353}, based on the assumption that the asymptotic forms of both the
perturbed wave function and the final state can be used for  its  evaluation, gives the approximate second-order matrix element in length gauge as
\begin{align}
\overline{\textrm{M}}^{\left(2\right)}_{q_2,a}\left(\Omega,\omega_1\right)=-\pi \textrm{M}^{\left(1\right)}_{q_1,a}\left(\Omega\right)\langle F_{k_2,\ell_2}\| {\mathbf{D}}^{L,\omega_1}\|H^+_{k_1,\ell_1}\rangle \nonumber \\
\approx -\pi \textrm{M}^{\left(1\right)}_{q_1,a}\left(\Omega\right)\langle \ell_2\| \textbf{C}^1\| \ell_1\rangle\mathcal{I}(k_2,k_1),
\label{asym_Lorg}
\end{align}
where  $\mathcal{I}(k_2,k_1)$ is given in Eq.~(\ref{asymp_noL}). 
Eq.~(\ref{asym_Lorg}) is typically evaluated for the on-shell matrix element, i.e. with wave numbers $k_2$ and $k_1$ corresponding to an energy difference of $\hbar \omega_1$.
Since 
\begin{align}
   \frac{-i\hbar}{m}   \mathbf{p}= \left[h_{\ell},\mathbf{r}\right],
\end{align}
and the matrix element, $\textrm{M}^{\left(1\right)}_{q_1,a}$, is gauge invariant; the approximation can also be expressed in velocity gauge (here the forms of the operators from Eq.~(\ref{hint}) are used for clarity):
\begin{align}
     -\pi \textrm{M}^{\left(1\right)}_{q_1,a}\left(\Omega\right)
      \frac{-i\hbar}{m \hbar \omega_1}
     \langle F_{k_2,\ell_2}\| {\mathbf{p}^{\omega_1}}\|H^+_{k_1,\ell_1}\rangle
=   \nonumber \\
-\pi \textrm{M}^{\left(1\right)}_{q_1,a}
\frac{1}{\hbar \omega_1} \left(\Omega\right)\langle F_{k_2,\ell_2}\|  \left[h,\mathbf{r}^{\omega_1}\right]\|H^+_{k_1,\ell_1}\rangle,
\label{asym_p}
\end{align}
where the superscript $\omega_1$ indicates that the matrix element is  evaluated for this field. The commutator with the Hamiltonian will just 
give the energy difference between the $k_2$ and the $k_1$ solutions. For the on-shell matrix element this gives a factor $\hbar \omega_1$ which cancels the same factor in the denominator, and thus both gauges give the same result, as expected.  

Can  Eq.~(\ref{asym_Lorg}) be re-used at higher orders?  It would amount to calculating
\begin{align}
\overline{\textrm{M}}^{\left(n\right)}_{q_n,a}\left(\Omega,\omega_1,\cdots,\omega_{n-1}\right)\approx \left[-\pi \langle \ell_n\| \textbf{C}^1\| \ell_{n-1}\rangle\mathcal{I}(k_n,k_{n-1})\right]\times 
\nonumber \\
\cdots \times\left[-\pi \langle \ell_2\| \textbf{C}^1\| \ell_1\rangle\mathcal{I}(k_2,k_1)\right] \textrm{M}^{\left(1\right)}_{q_1,a}.
\label{ManyAsymp}
\end{align}
When Eq.~(\ref{ManyAsymp}) has been tried in the literature~\cite{PhysRevA.103.022834}, it has usually been assumed that it is enough to consider the on-shell matrix elements
between continuum states with energy $\epsilon_{i-1}=k_{i-1}^2/2$ and $\epsilon_{i-1} +\omega_i$ at each step. We saw above, in Eq.~(\ref{separateall}), that in higher orders the perturbed wave function is a superposition of terms with different oscillation frequencies. In length gauge some of these terms are growing with $r$, but in velocity gauge all terms will approach a complex constant times an outgoing Coulomb function.  As an example, we can study the  third-order matrix element
\begin{align}
   {\textrm{M}}^{\left(3\right)}_{q_3,a}\left(\Omega,\omega_1, \omega_2\right)=\langle F_{k_3,\ell_3}\| {\mathbf{D}}^{V,\omega_2} \| \rho^{(2)}_{\Omega, \omega_1,a,\ell_2}\rangle = \nonumber \\
   \langle F_{k_3,\ell_3}\| {\mathbf{D}}^{V,\omega_2} \| \rho^{(2,k_2)}_{\Omega, \omega_1,a,\ell_2} \rangle  + \nonumber \\
   \sum_p^{\ell_p=\ell_2}
    \langle F_{k_3,\ell_3}\| {\mathbf{D}}^{V,\omega_2}  \| p\rangle \langle p
    \| \frac{1}{\hbar \omega_1}{\mathbf{D}}^{V,\omega_1} 
   \|  \rho^{(1,k_1)}_{\Omega,a,\ell_1}
   \rangle,
   \label{M3approx}
\end{align}
where the division into the $k_n$-terms comes from Eq.~(\ref{separation}). For clarity, the closure relation has been used  to insert the sum over $p$ that runs over all eigenstates of  $h_{\ell_2}$. The first term is the on-shell contribution  and  can be approximated 
with the help of Eq.~(\ref{ManyAsymp}). We call the approximation $\overline{\textrm{M}}^{\left(3a\right)}$:
\begin{align}
     \widetilde{\textrm{M}}^{\left(3a\right)}_{q_3,a}\left(\Omega,\omega_1,\omega_2\right) =
     \langle F_{k_3,\ell_3}\| {\mathbf{D}}^{V,\omega_2} \| \rho^{(2,k_2)}_{\Omega, \omega_1,a,\ell_2} \rangle
     \approx 
     \nonumber \\
     -\pi \left(-\pi  \textrm{M}^{\left(1\right)}_{q_1,a}\left(\Omega\right)\right) 
    \langle \ell_3\| \textbf{C}^1\| \ell_2\rangle\mathcal{I}(k_3,k_2) \langle \ell_2\| \textbf{C}^1\| \ell_1\rangle\mathcal{I}(k_2,k_1).
    \label{M2a}
\end{align}
Regarding the second term in Eq.~(\ref{M3approx}) we know that $\rho^{(1,k_1)}_{\Omega,a,\ell_1} \rightarrow -\pi  \textrm{M}^{\left(1\right)}_{q_1,a} H^+_{k_1,\ell_1}$,
 for large  $r$,  and  $H^+_{k_1,\ell_1}$ is eventually  proportional to $\exp\left[ik_1r + \ldots\right]$. In this region the derivative term of the velocity operator, cf.~Eq.~(\ref{pgauge}), will further dominate. We can thus approximate the radial part of
 ${\mathbf{D}}^{V,\omega_1} 
   \|  \rho^{(1,k_1)}_{\Omega,a,\ell_1}
   \rangle$
 as 
 \begin{align}
      \frac{1}{\hbar \omega_1}\left(-i\hbar\frac{\partial}{\partial r } \right)\left(-\pi  \textrm{M}^{\left(1\right)}_{q_1,a} H^+_{k_1,\ell_1}\right) \approx  \frac{\hbar k_1}{\hbar \omega_1}
      \left(-\pi  \textrm{M}^{\left(1\right)}_{q_1,a} H^+_{k_1,\ell_1}\right).
 \end{align}
After inserting the reduced matrix elements of the $\mathbf{C}$-tensors, we can again use the closure relation  to remove the sum over $p$, and are left with the radial integral from the outgoing Coulomb wave with $k_1$ and the final continuum state with $k_3$. As in Eq.~(\ref{asym_p}) 
the matrix element of the velocity gauge operator can be converted to the length gauge one, but
the commutator  with the Hamiltonian gives now the energy difference between the $k_1$ and $k_3$ continuum states, i.e. $\hbar \omega_1 + \hbar \omega_2$. The second matrix element in Eq.~\ref{M3approx}, $\widetilde{\textrm{M}}^{\left(3b\right)}$, can now be approximated as:
\begin{align}
 \widetilde{\textrm{M}}^{\left(3b\right)}_{q_3,a}\left(\Omega,\omega_1,\omega_2\right) = \nonumber \\
 \sum_p^{\ell_p=\ell_2}
    \langle F_{k_3,\ell_3}\| {\mathbf{D}}^{V,\omega_2}  \| p\rangle \langle p
    \| \frac{1}{\hbar \omega_1}{\mathbf{D}}^{V,\omega_1} 
   \|  \rho^{(1,k_1)}_{\Omega,a,\ell_1}
   \rangle 
   \approx \nonumber \\
    \left(\frac{-iek_1}{m  \omega_1^2 }\right) 
      \left(-\pi  \textrm{M}^{\left(1\right)}_{q_1,a} \right)   \langle \ell_3\| \textbf{C}^1\| \ell_2\rangle\
      \langle \ell_2\| \textbf{C}^1\| \ell_1\rangle\
      \mathcal{I}(k_3,k_1)  \nonumber \\
     \times \frac{\hbar\left( \omega_1 + \omega_2\right)}{\hbar \omega_2}.
\end{align}
The quality of this approximation depends on how well the outgoing wave function is approximated with an outgoing Coulomb function. 
Typically, there is a clear difference close to the origin, but for large kinetic energies this will be less important. 
In this region, and  when there is a small energy difference, $\Delta E$, between the $k:s$ in the integral
$\mathcal{I}(k_j,k_i)$ it takes a simple form. Letting $k \approx k_i \approx k_j$ we have
\begin{align}
    \mathcal{I}(k_j,k_i) \rightarrow  \frac{k}{m\pi\Delta E^2/\hbar^2}i^{(\ell_j -\ell_i - 1)}e^{i\left(-\sigma_j +\sigma_i + \phi_{cc}\right)}
    \label{Iapprox}
\end{align}
where the soft-photon approximation~\cite{Dahlstrom201353} can be used for $\phi_{cc}$
\begin{align}
    \phi_{cc}^{(soft)} = \arg \left[
    \left(
    \frac{2k^2}{\Delta E/\hbar}
    \right) 
    \Gamma \left( 2+i Z\frac{\Delta E}{\hbar k^3} \right)
    \right]
\end{align}
If $\omega_1=\omega_2=\omega$ this gives a simple relation between $\widetilde{\textrm{M}}^{\left(3a\right)}$ and 
$\widetilde{\textrm{M}}^{\left(3b\right)}$
 \begin{align}
    \frac{\widetilde{\textrm{M}}^{\left(3b\right)}}{\widetilde{\textrm{M}}^{\left(3a\right)}} =
       \left(\frac{-iek_1}{m  \omega^2}\right) 
      \frac{\mathcal{I}(k_3,k_1)}{-\pi \mathcal{I}(k_3,k_2)\mathcal{I}(k_2,k_1)} 
      \frac{2 \hbar\omega}{\hbar \omega} \nonumber \\ \approx
     \frac{
      \left(
      \frac{-iek}{m \omega^2}
      \right)
      \left(
      \frac{iek}{4 m \omega^2}
      \right)
      }{
       \left(\frac{iek}{m\omega^2}\right)^2
      } 
      \frac{2 \hbar\omega}{\hbar \omega}
     \approx -\frac{1}{2}
 \end{align}
The factor $-1/2$ is also what was found in Ref.~\cite{PhysRevA.111.013110}, but it is clear that this only holds when the first and the second IR photons have the same frequency.  Alternatively, the asymptotic formula can be extended to two IR photons as:
\begin{align}
\widetilde{\textrm{M}}^{\left(3\right)}  \approx 
-\pi  \textrm{M}^{\left(1\right)}_{q_1,a}\left(\Omega\right)
    \langle \ell_3\| \textbf{C}^1\| \ell_2\rangle \langle \ell_2\| \textbf{C}^1\| \ell_1\rangle
   \nonumber \\ \times
  \left(-\pi \mathcal{I}(k_3,k_2) \mathcal{I}(k_2,k_1)  -  \frac{iek_1}{m \omega_1^2}  \mathcal{I}(k_3,k_1) \frac{\hbar\left( \omega_1 + \omega_2\right)}{\hbar \omega_2}\right),
  \label{approxM3}
\end{align}
and to three IR photons as
\begin{align}
    \widetilde{\textrm{M}}^{\left(4\right)} \approx -\pi  \textrm{M}^{\left(1\right)}_{q_1,a}\left(\Omega\right)
    \langle \ell_4\| \textbf{C}^1\| \ell_3\rangle \langle \ell_3\| \textbf{C}^1\| \ell_2\rangle \langle \ell_2\| \textbf{C}^1\| \ell_1\rangle
   \nonumber \\ \times
  \bigg(\pi^2  \mathcal{I}(k_4,k_3) \mathcal{I}(k_3,k_2) \mathcal{I}(k_2,k_1) + \nonumber \\
  \pi \frac{iek_1}{m\omega_1^2}   \mathcal{I}(k_4,k_3) \mathcal{I}(k_3,k_1) \frac{\hbar\left( \omega_1 + \omega_2\right)}{\hbar \omega_2}\nonumber \\
   + \pi  \frac{iek_2}{m\omega_2^2} \mathcal{I}(k_4,k_2)  \mathcal{I}(k_2,k_1)  \frac{\hbar\left( \omega_2 + \omega_3\right)}{\hbar \omega_3 }\nonumber \\
   + \left(\frac{iek_1}{m}\right)^2  \frac{1}{\left(\omega_1+\omega_2\right)\omega_2\omega_1^2}
   \mathcal{I}(k_4,k_1) \frac{\hbar\left( \omega_1 + \omega_2 +\omega_3\right)}{\hbar \omega_3}
  \bigg).
  \label{approxM4}
\end{align}
In Eq.~(\ref{approxM4}) the first term is the pure on-shell contribution. The second term comes from the second term in Eq.~(\ref{approxM3}), where  the third IR-interaction is inducing the transition from the continuum state with $k_3$ to that with $k_4$.
The third term  comes from the contribution to  the third-order perturbed wave function that oscillates with $k_2$, and the fourth finally from the one which oscillates with $k_1$. For  large enough kinetic energies the approximation in Eq.~(\ref{Iapprox}) can be used, and if $\omega_1=\omega_2=\omega_3$ it is easy to show that the full Eq.~(\ref{approxM4}) gives a sixth of the on-shell contribution in its second line.
Within the approximation in Eq.~(\ref{Iapprox}) the final phase is, however, 
identical to that of the on-shell contribution.

As was discussed in connection with Eq.~(\ref{rho3equal}) above the calculation of the  interaction with different $\omega$:s requires a summation over the different time-order paths, and
special attention is needed when  photons with the same energy are both absorbed and emitted
In Eq.~(\ref{approxM3}) only the first on-shell term survives if $\omega_1=-\omega_2$,  which follows from the discussion in connection with Eq.~(\ref{equalEqforrho3}). There will be two such terms: one where $\omega$ is first absorbed and then emitted, i.e. $E_{k_1} \rightarrow E_{k_1} + \hbar \omega  \rightarrow E_{k_1}$ and one where it is first emitted and then absorbed, i.e. $E_{k_1} \rightarrow E_{k_1} - \hbar \omega  \rightarrow E_{k_1}$. In the case of three photons with $\omega_1=\omega_2= -\omega_3$
there are three paths to consider, and the intermediate energies reached are $E_{k_2} = E_{k_1} +\hbar \omega$, $E_{k'_2} = E_{k_1} -\hbar \omega$
and $E_{k_3} = E_{k_1} + 2\hbar \omega$, with the final energy  in all cases being $E_{k_2}$. There are thus three on-shell contributions, and these integrals can be summed up as: 
\begin{align}
    \aleph = \mathcal{I}(k_2,k_3) \mathcal{I}(k_3,k_2) \mathcal{I}(k_2,k_1) +  \nonumber \\
    \mathcal{I}(k_2,k_1) \mathcal{I}(k_1,k_2) \mathcal{I}(k_2,k_1) +
    \mathcal{I}(k_2,k_1) \mathcal{I}(k_1,k'_2) \mathcal{I}(k'_2,k_1) 
\end{align}
and then the approximation of the fourth-order matrix elements is: 
\begin{align}
    \widetilde{\textrm{M}}^{\left(4\right)}
    \left(\Omega,\left\{\omega,\omega,-\omega\right\}\right)
    \approx  \nonumber \\
    -\pi  \textrm{M}^{\left(1\right)}_{q_1,a}\left(\Omega\right)
    \langle \ell_4\| \textbf{C}^1\| \ell_3\rangle \langle \ell_3\| \textbf{C}^1\| \ell_2\rangle \langle \ell_2\| \textbf{C}^1\| \ell_1\rangle
   \nonumber \\ \times
  \bigg(\pi^2  \aleph + 
  2\pi  \frac{iek_1}{m\omega^2}   \mathcal{I}(k_2,k_3) \mathcal{I}(k_3,k_1) \nonumber \\
  2\pi  \frac{iek'_2}{m\omega^2}   \mathcal{I}(k_2,k'_1) \mathcal{I}(k'_2,k_1) 
+
  \frac{1}{2} \left(\frac{ek_1}{m\omega^2}\right)^2   \mathcal{I}(k_2,k_1) 
  \bigg).
  \label{approxM4equal}
\end{align}
At large kinetic energies, when the approximation in Eq.~(\ref{Iapprox}) applies, the sum of the three last terms is  half of the on-shell contribution, and with the opposite sign. The final result is thus half of the on-shell contribution.

\section{Methods}
\label{sec:metods}
The length results presented below are obtained both with a Green's function formalism  which utilizes the analytical solutions to $h_{\ell}$ in Eq.~(\ref{hradial}), and with a numerical method based on the diagonalization of $h_{\ell}$ in a B-spline basis, combined with exterior complex scaling.  For the velocity gauge results, only the latter method is used.  Both methods are briefly discussed below

For the discussion we now need convenient forms of the operators in Eq.~(\ref{hint}). In the length gauge we have 
\begin{align*}
    \mathbf{r} = r \textbf{C}^1,
\end{align*}
where  the value of the reduced matrix elements of the  rank one $\textbf{C}$-tensor is determined  by the angular momenta as:
\begin{equation}
    \langle \ell_s\| \textbf{C}^1\| \ell_r\rangle=(-1)^{\ell_s}\sqrt{(2\ell_s+1)(2\ell_s+1)}\begin{pmatrix} \ell_s & 1 & \ell_r \\ 0 & 0 & 0 \end{pmatrix},
\end{equation}
which is non-zero only if $\mid \ell_r-\ell_s\mid = 1$.
In the velocity gauge we have instead
\begin{align}
    \mathbf{p}= -i \hbar \frac{\partial}{\partial r} \textbf{C}^1  + i \hbar \frac{\sqrt{2}}{r} \left\{\textbf{C}^1 \boldsymbol{\ell}\right\}^1
    \label{pgauge}
\end{align}
where the reduced matrix element of the second term is:
\begin{align*}
     \langle \ell_s\| \left\{\textbf{C}^1 \boldsymbol{\ell}\right\}^1 \| \ell_r\rangle = 
     \begin{array}{cc}
        \ell_r \, \langle \ell_s\| \textbf{C}^1\| \ell_r\rangle    &  {\rm if} \,   \ell_s=\ell_r+1\\
          -\left(\ell_r +1\right) \langle \ell_s\| \textbf{C}^1\| \ell_r\rangle    &  {\rm if} \, \ell_s=\ell_r-1
     \end{array}
\end{align*}

\subsection{Green's function formalism }

The general formalism for calculations of 
the n-photon matrix element as an n-fold integral involving Green’s functions, as well  as the initial and final states, has been discussed 
in  the literature since many decades, see e.g. Refs.~\cite{LAMBROPOULOS197687,PhysRevA.15.1088,M_Aymar_1981,PhysRevA.33.4444,PhysRevA.35.3758,Benda2021,cohen2024atom,goldberger2004collision,faisal2013theory}.
 The resolvent operator in the energy domain 
  $\hat{G}_0^{+}(E_i)$  is related to the unperturbed Hamiltonian $\hat{H}_0$ as $\hat{G}_0^{+}(E_i)\coloneq \lim_{ \varepsilon \to 0^{+}}\left(E_i-\hat{H}_0+i\varepsilon\right)^{-1}$, and in
 the position representation it takes the form 
\begin{align}
    \hat{G}_0^{+} \left(\mathbf{r}, \mathbf{r}'\right) = \lim_{ \varepsilon \to 0^{+}}
    \langle \mathbf{r} \mid  \frac{1}{E_i-\hat{H}_0+i \varepsilon }\mid \mathbf{r}' \rangle = 
    \nonumber \\
    \frac{1}{r r'} \sum_{\ell m} g_{\ell}^{+}\left(r,r'\right) 
    Y_{\ell,m}^\ast \left(\theta, \phi\right) 
    Y_{\ell,m}\left(\theta',\phi'\right),
\end{align}
where the reader is referred to Appendix\,\ref{green_func}  for the specific mathematical form of  $g_{\ell}^{+}\left(r,r'\right)$ in  terms of eigenstates of $h_{\ell}$ in Eq.~(\ref{hradial}).

Equipped with $g_{\ell}^{+}\left(r,r'\right)$ the  length-gauge two-photon transition amplitude from the initial state, $a$, to the final state, $q_2$, can be obtained as
\begin{align}
\textrm{M}^{(2)}_{q_2,a}(\Omega,\omega_1)=
\langle \ell_2\| \textbf{C}^1\| \ell_1\rangle\langle \ell_1\| \textbf{C}^1\| \ell_a\rangle \times
\nonumber \\
\int_0^\infty dr_2 \int_0^\infty dr_1 F_{k_2,\ell_2}(r_2) r_2 g^+_{\ell_2}(r_2,r_1) r_1 P_a(r_1),
\label{GF_form2}
\end{align}
This expression is identical to Eq.~(\ref{A2}), and  
consequently the first-order perturbed wave function $\rho_{\Omega,a,\ell_1}^{\left(1,k_1\right)}$ 
can also be expressed as:
\begin{align}
   \rho_{\Omega,a,\ell_1}^{\left(1,k_1\right)} =  \langle \ell_1\| \textbf{C}^1\| \ell_a\rangle 
   \int_0^\infty dr_1  g^+_{\ell_1}(r_2,r_1) r_1 P_a(r_1).
 \label{GF_rho1}  
\end{align}
In the next order 
the tree-photon amplitude, cf. Eq.~(\ref{M3}), is 
\begin{align}
\textrm{M}^{(3)}_{q_3,a}\left(\Omega,\omega_1,\omega_2\right) =
\langle \ell_3\| \textbf{C}^1\| \ell_2\rangle\langle \ell_2\| \textbf{C}^1\| \ell_1\rangle\langle \ell_1\| \textbf{C}^1\| \ell_a\rangle \times  \nonumber \\
\int_0^\infty dr_3 \int_0^\infty dr_2 \int_0^\infty dr_1 \bigg(
 \nonumber \\ F_{k_3,\ell_3}(r_3) r_3 g^+_{\ell_2}(r_3,r_2) r_2 g^+_{\ell_1}(r_2,r_1) r_1 P_a(r_1) \bigg).
 \label{GF_form3}
\end{align}
In accordance with Eqs. ~(\ref{GF_form2}-\ref{GF_rho1}), $\textrm{M}^{(3)}_{q_3,a}\left(\Omega,\omega_1,\omega_2\right)$ can be viewed as the 
dipole transition matrix element between the regular Coulomb function and the {\it second-order} perturbed wave function. However, it is also possible  to view the dipole transition matrix element as being between the {\it first-order} perturbed wave function  and a backward-propagating one with the 
final state $F_{k_3,\ell_3}(r_3)$ times the dipole operator as the source term.  This latter approach is more stable numerically and has been used here.  
We follow the method described in Ref.\,\cite{M_Aymar_1981}, and more details are given in  Appendix\,\ref{green_func}.

\begin{figure}[t]
\includegraphics[width=0.5\textwidth]{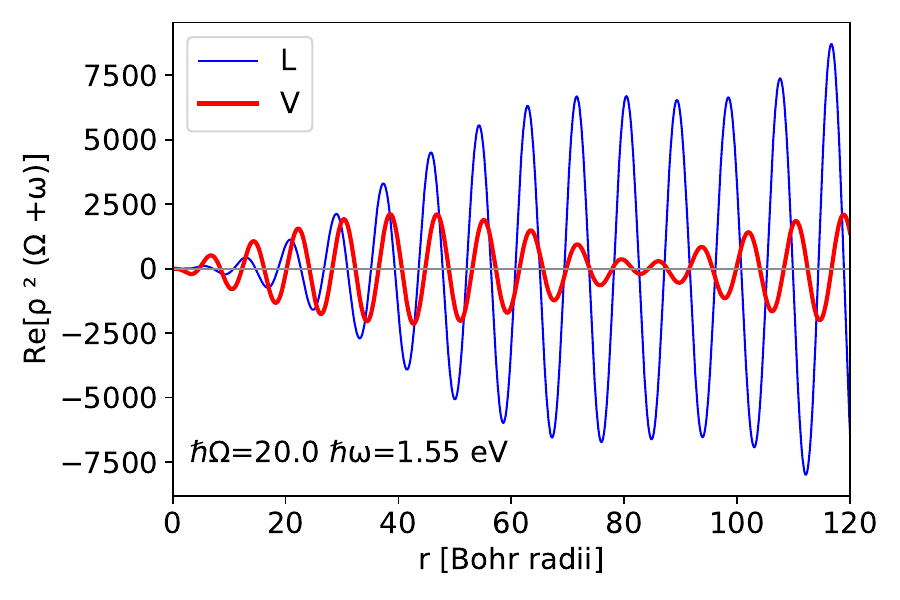}
\includegraphics[width=0.5\textwidth]{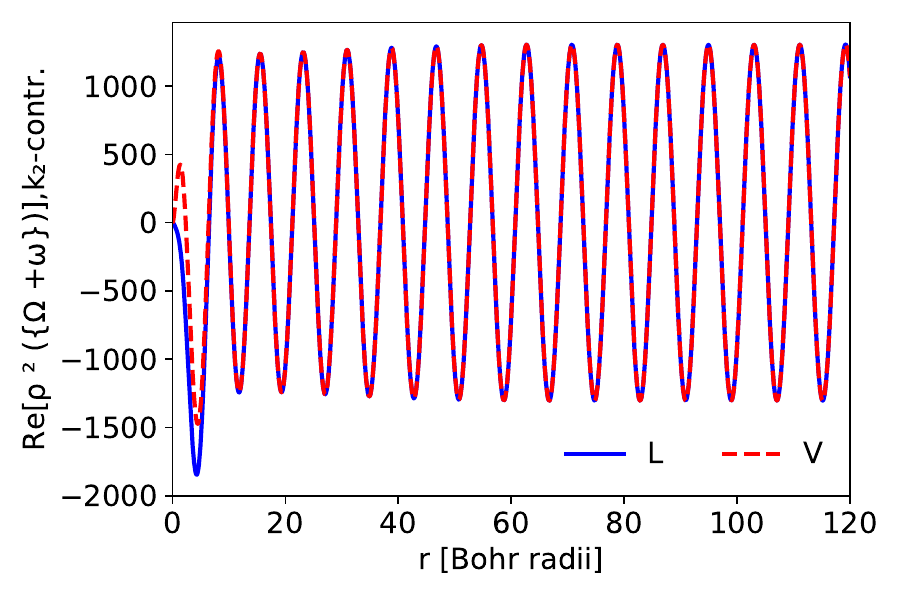}
\caption{{\bf Top panel:} The \textit{real} parts of the second-order perturbed wave functions in length (thin blue line) and velocity (thick red line) gauge,  calculated by solving Eq.~(\ref{rho2eq}). {\bf Bottom panel:} The on-shell part of the $\rho^2$ in the upper panel, i.e. where the final electron energy is $\epsilon_a + \hbar \Omega + \hbar \omega$, as obtained  in the length (solid blue line) and velocity (dashed red line) gauges. Here the two photon orders are added, and then the perturbed wave functions approach the same expression at large $r$ in both gauges.
The photon energies are $\hbar\Omega=20$~eV, $\hbar\omega=1.55$~eV and the partial wave channel is $1s\rightarrow \varepsilon_1p\rightarrow \varepsilon_2d$. }
\label{rho2_VL}
\end{figure}

\subsection{Exterior complex scaling}
Here we use the same approach as has previously been applied to  many-electron atoms within the Random-Phase Approximation (RPAE) ~\cite{dahlstrom:12,DahlstromLindroth2014,vinbladh2019}. 
The calculations are
performed with   finite  basis sets, one for each needed angular momentum $\ell$, and obtained through diagonalization
of the one-particle Hamiltonian $h_{\ell},~$ Eq.~(\ref{hradial}),  in  a radial primitive
basis of B-splines~\cite{deboor}, in a spherical box.
Exterior complex rotation
\begin{align*}
r \rightarrow
\Big \{
 \begin{array}{cc}
   r,   &   0\leq r \leq R_c\\
   R_c+ \left(r-R_c\right)e^{i\theta},   &  r \geq R_c
 \end{array}   
\end{align*}
is used to enforce the outgoing boundary condition.

 With this approach, the positive-energy finite basis states have  complex eigenvalues and the solution in, e.g., Eq.~(\ref{rho1diff}) is simply a sum:
 \begin{align}
\rho_{\Omega,a,\ell_1}^{\left(1, k_1\right)} \left( r\right) 
=\sum_{p}
\frac{\mid  p \rangle \langle p  \mid  \mid{\mathbf{D}}^{\Omega} \mid \mid a \rangle }{\epsilon_a +\hbar \Omega -\epsilon_{p}}, 
\label{rho1diff_cr}
\end{align}
since the denominator is strictly non-zero.

The calculations of matrix elements, cf.~Eq.~(\ref{A2_v2}), are  first done along the real axis to  $r_B < R_c$. If this {\it break point}, $r_B$, is sufficiently far out,  the perturbed wave function is at this point an outgoing  Coulomb function proportional to  a complex number. After determination of this constant, the remaining integral can be done along the imaginary axis. Different breakpoints  can further be compared to monitor the numerical error. 

This procedure works well as long as  the long-range perturbed  wave function can be divided into terms which each have a known analytical form. 
 The separation of the higher-order perturbed wave functions into 
terms that asymptotically are proportional to  outgoing Coulomb waves with a known 
oscillating frequency, as discussed in  section~\ref{subsection:separation}, ensures exactly this.

\section{results}
\subsection{Length versus velocity gauge}

\begin{table*}[htb]
\centering
\caption{The  three-photon reduced transition matrix element $\textrm{M}^{(3)}\left(\left\{\Omega,\omega,\omega\right\}\right)$ for ionization from the hydrogen ground state by absorbing one XUV photon ($\hbar\Omega =20$~eV) and two IR photons ($\hbar \omega = 1.55$~eV).  The
 matrix element is calculated as  the integral of the dipole operator between the final continuum and  the second-order perturbed wave function, i.e. as $\langle F_{k_3,\ell_3}\|\mathbf{D}\|\rho_{\{\Omega,\omega\}}^{(2)}\rangle$.  Both velocity and length gauge 
results are shown and the 
contributions from 
 the different  components of the perturbed wave function $\rho_{\{\Omega,\omega\}}^{(2)}$ are given. In the second row the length gauge contribution from $\rho^{2}_{k2}$ is given as two terms, the first  from the first operator of Eq.~\ref{length2k1}, scaling as $r$, and the second from the other terms.  The results shown are for the ionization channel $1s\rightarrow p\rightarrow d \rightarrow f$.}
\begin{tabular}{|l|c|c|}
\hline 
 & $\mathrm{M}^{(3)}$~[a.u.] Velocity Gauge & $\mathrm{M}^{(3)}$~[a.u.] Length Gauge\\
\hline
$\langle F_{k_3,\ell_3}\| \mathbf{D}\| \rho^{(2,k2)} \rangle$
& $\left(112.7 \pm 0.3  + i \left( 259.0 \pm 0.2\right)\right)\times 10^3$
& $\left(113 \pm 2  + i \left(253 \pm 1\right)\right)\times 10^3$
\\
$\langle F_{k_3,\ell_3}\| \mathbf{D}\| \rho^{(2,k1)} \rangle$
& $-\left(55.0 \pm 0.2 + i \left(136.2 \pm 0.2 \right)\right)\times 10^3$
&  $-\left(29  + i \left( 65  \right)\right)\times 10^3$$-\left(23\pm 1  + i \left(65\pm 1\right)\right)\times 10^3$\\
$\langle F_{k_3,\ell_3}\| \mathbf{D}\| \rho^{(2)}_{\omega,\omega} \rangle$
& $3.4 \times 10^3$ & $0.25 \times 10^3$\\
\hline
Sum &
$\left(61.1 \pm 0.2  + i \left(  122.6 \pm 0.2\right)\right)\times 10^3$
&
$\left(61 \pm 1  + i \left( 123 \pm 1 \right)\right)\times 10^3$\\
\hline
\end{tabular}
\label{M3Table}
\end{table*}

\begin{table*}[htb]
\centering
\caption{The reduced two-, three-, and four- photon transition matrix elements $\textrm{M}^{(\textrm{n})}$ (n = 2, 3, 4) for absorption of one XUV photon ($\hbar\Omega =20$~eV) as well as of  one or more IR photons ($\hbar \omega = 1.55$~eV) in the
$1s\rightarrow p\rightarrow d(\rightarrow f\rightarrow g)$ channel. The matrix elements are extracted from either the ``on-shell'' component of the nth-order perturbed wave function $\rho_{k_\textrm{n}}^{(\rm n)}$, or from the integral of the final continuum with the (n-1):th-order perturbed wave function, i.e. as $\langle F_{k_{\rm n},\ell_{\rm n}}\|\mathbf{D}\|\rho^{(\rm n-1)}\rangle$.  The  calculation is done in the velocity gauge.}
\begin{tabular}{|l|c|c|}
\hline
&  & \\
$\textrm{M}^{(n)}$
& from  $\rho^{(\rm n,k_\textrm{n})}$ & $\langle F_{k_{\rm n},\ell_{\rm n}}\|\mathbf{D}\|\rho^{(\rm n-1)}\rangle$\\
& [a.u.]& [a.u.]\\
\hline
$\textrm{M}^{(2)}\left(\left\{\Omega,\omega\right\}\right)$
& $-\left(354\pm 1 + i 290 \pm 1 \right)$
& $-\left(354 \pm 1+ i 291 \pm 1\right)$\\
$\textrm{M}^{(3)}\left(\left\{\rm\Omega,\omega,\omega\right\}\right)$
& $\left(61\pm 1 + i 123\pm 1\right) \times 10^3$
& $\left(61 \pm 1  + i 123 \pm 1\right) \times 10^3$\\
$\textrm{M}^{(4)}\left(\left\{\rm\Omega,\omega,\omega,\omega\right\}\right)$
& $-\left(64\pm 1 + i 342 \pm 1\right) \times 10^5$ & $-\left(64 \pm 1 + i 342 \pm 1\right) 10^5$\\
\hline
\end{tabular}
\label{red_M2M3M4}
\end{table*}

\begin{table}[htb]
\centering
\caption{The four-photon reduced transition matrix element $\textrm{M}^{(4)}\left(\left\{\Omega,\omega,\omega,\omega\right\}\right)$ for ionization from the hydrogen ground state by absorbing one XUV photon and three IR photons ($\hbar \omega = 1.55$~eV). The
ab initio calculation, where the matrix element is calculated as  the integral of the dipole operator between the final continuum and the velocity-gauge third-order perturbed wave function,
is compared with the result from the asymptotic formula, Eq.~(\ref{approxM4}), for three different XUV-photon energies.
The asymptotic on-shell result is identical to the traditional asymptotic result (first term in Eq.~(\ref{approxM4})). The 
contributions from the different parts of the perturbed wave function correspond to (first and second lines) the first two terms, (third line) the third term, and (fourth line) the fourth term in Eq.~(\ref{approxM4}). 
 The results shown are for the ionization
 channel $1s\rightarrow p\rightarrow d \rightarrow f \rightarrow g$. }
\begin{tabular}{|l|c|c|}
\hline 
& \multicolumn{2}{c|}{$\mathrm{M}^{(4)}$~[$\times 10^7$~a.u.]} \\
\hline 
  &  Ab initio   &   Asymp. form.\\
\hline
$\hbar \Omega_{XUV}= 20$~eV & & \\
on-shell & $20.94 \, e^{-i1.68}$ & $12.80 \, e^{-i1.73}$ \\
\hline
& & \\
$\langle F_{k_4,\ell_4}\| \mathbf{D}\| \rho^{(3,k_3)} \rangle$
 & $11.61 \, e^{-i1.77}  $ & $7.34\, e^{-i1.59}$ \\
$\langle F_{k_4,\ell_4}\| \mathbf{D}\| \rho^{(3,k_2)} \rangle$
 & $-12.35 \, e^{-i1.79}$ & $-5.78 \, e^{-i1.86}$ \\
$\langle F_{k_4,\ell_4}\| \mathbf{D}\| \rho^{(3,k_1)} \rangle$
 & $4.23 \, e^{-i1.84}$ & $1.49 \, e^{-i2.10}$ \\
\hline
& & \\
Sum 
& $3.48  e^{-i1.75}$ & $3.18 \cdot  e^{-i1.33}$ \\
\hline
\hline
$\hbar \Omega_{XUV}= 50$~eV & & \\
on-shell & $14.30 \, e^{-i2.35}$ & $13.02 \, e^{-i2.44}$ \\
\hline
& & \\
$\langle F_{k_4,\ell_4}\| \mathbf{D}\| \rho^{(3,k_3)} \rangle$
 & $7.73 \, e^{-i2.40}  $ & $6.65\, e^{-i2.42}$ \\
$\langle F_{k_4,\ell_4}\| \mathbf{D}\| \rho^{(3,k_2)} \rangle$
 & $-7.73 \, e^{-i2.36}$ & $-5.32 \, e^{-i2.70}$ \\
$\langle F_{k_4,\ell_4}\| \mathbf{D}\| \rho^{(3,k_1)} \rangle$
 & $2.58 \, e^{-i2.33}$ & $2.04 \, e^{-i2.38}$ \\
\hline
& & \\
Sum 
& $2.57  e^{-i2.45}$ & $2.31 \cdot  e^{-i2.38}$ \\
\hline
\hline
$\hbar \Omega_{XUV}= 100$~eV & & \\
on-shell & $10.89 \, e^{-i2.65}$ & $10.74 \, e^{-i2.69}$ \\
\hline
& & \\
$\langle F_{k_4,\ell_4}\| \mathbf{D}\| \rho^{(3,k_3)} \rangle$
 & $5.74 \, e^{-i2.67}  $ & $5.42\, e^{-i2.69}$ \\
$\langle F_{k_4,\ell_4}\| \mathbf{D}\| \rho^{(3,k_2)} \rangle$
 & $-5.66 \, e^{-i2.65}$ & $-5.32 \, e^{-i2.70}$ \\
$\langle F_{k_4,\ell_4}\| \mathbf{D}\| \rho^{(3,k_1)} \rangle$
 & $1.86 \, e^{-i2.63}$ & $1.74 \, e^{-i2.70}$ \\
\hline
& & \\
Sum 
& $1.94  e^{-i2.69}$ & $1.84  e^{-i2.67}$ \\
\hline
\hline
\end{tabular}
\label{M4againstformula}
\end{table}

\begin{figure}[htb]
\includegraphics[width=0.5\textwidth]{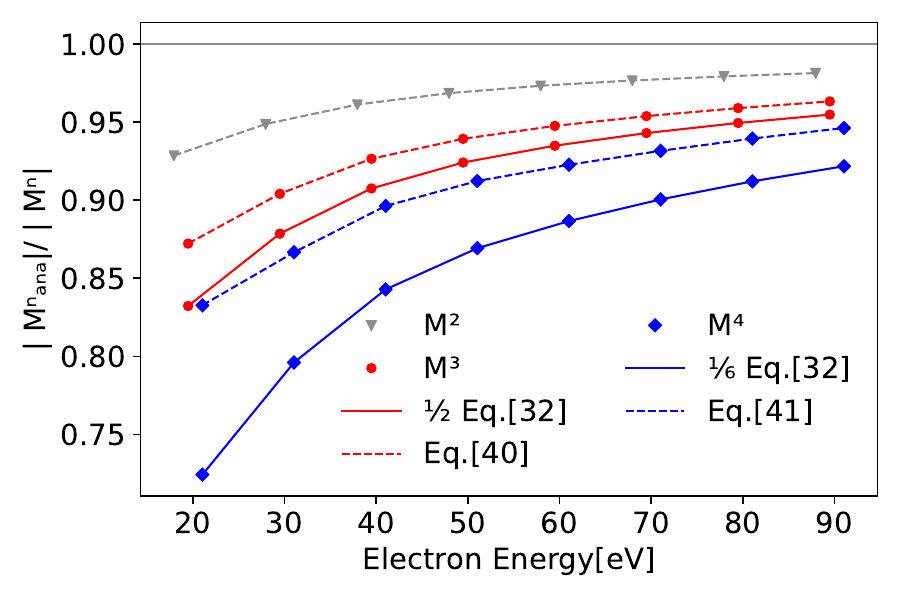}
\includegraphics[width=0.5\textwidth]{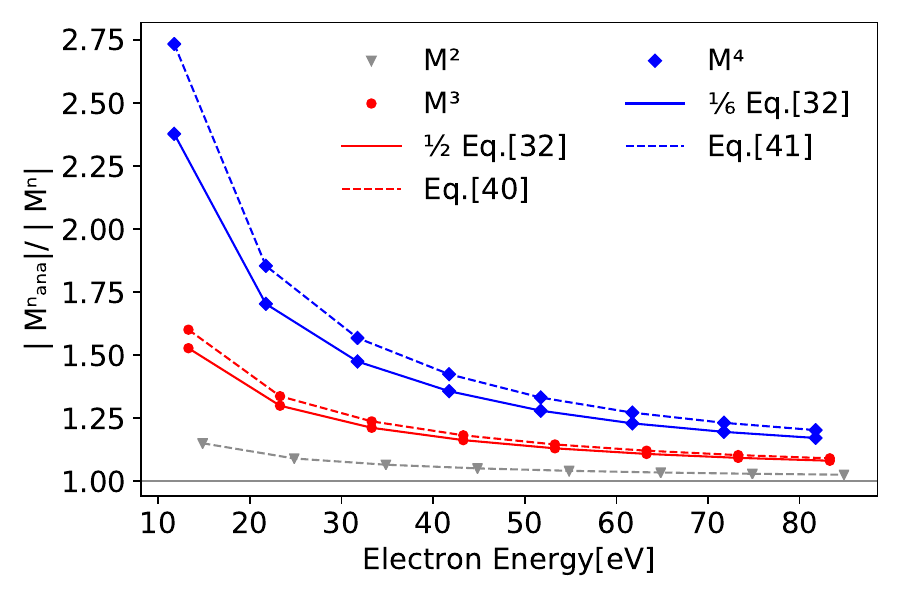}
\caption{{\bf Upper panel} The ratio of the moduli results from the asymptotic formulas and the ab initio calculations  of the second-, third- and fourth- order matrix elements for absorption of one, two or three IR photons
 ($\hbar\omega_{IR}= 1.55$~eV)
in addition to the ionizing XUV photon. 
The results from the on-shell-only formula, Eq.~(\ref{ManyAsymp}), are divided by $(n-1)!$, where $n-1$ is the number of  photons absorbed in the continuum.
The angular momentum channel is $1s\rightarrow p\rightarrow d\rightarrow f \rightarrow g$.
{\bf Lower panel} The corresponding results for emission of one, two or three IR photons
 ($\hbar\omega_{IR}= 1.55$~eV)
in addition to the ionizing XUV photon. }
\label{compareMs}
\end{figure}

The physically relevant properties, amplitude and phase, are represented in a manifestly gauge-invariant manner by   the first-order perturbed wave functions  in Fig~\ref{rho1_VL}.  In higher orders the gauge invariance is much less evident.  We start therefore  the result section by  discussing the  precise quantities which are gauge-independent. 

The right-hand side of the equation for the second-order perturbed wave function, Eq.~(\ref{rho2eq}), is  the dipole operator times the first-order perturbed wave function. In length gauge this quantity increases linearly with $r$, while  in velocity gauge the derivative of the outgoing wave is itself an outgoing wave. It is thus not surprising that the 
second-order perturbed wave functions look very different in the two gauges, as seen in the top panel of Fig.~\ref{rho2_VL}.
In section~\ref{subsection:separation} the separation of the velocity gauge perturbed wave function into two terms asymptotically oscillating as $k_1$ and $k_2$ respectively, cf. Fig.~\ref{rho2_V}, was discussed. Only the latter term oscillates with 
the frequency  corresponding to an electron that has absorbed both a photon with energy $\hbar\Omega$ and one with energy $\hbar \omega_1$.
The corresponding separation in the length gauge is  discussed in  Appendix~\ref{commutator}. Also in this gauge  $k_1$ and $k_2$ components are found. The $k_1$ -component looks here very different since it has one term that, as the length-gauge right-hand side, increases linearly with $r$. The $ k_2$-component, on the other hand, is asymptotically identical to the velocity gauge result as seen in 
 the bottom panel of Fig.~\ref{rho2_VL}. Here both photon time-orders, $\Omega$ being absorbed first and last, have been added in each gauge. The amplitude and phase of the $ k_2$-component are further consistent with the  expression in Eq.~(\ref{rhoj}) with $\textrm{M}^{(2)}$ calculated as in Eq.~(\ref{A2}) (after summation  over both photon time-orders). Table~\ref{red_M2M3M4}  shows the agreement 
 between the matrix elements extracted from the amplitude and phase of the term of $n$:th-order perturbed wave function that oscillates with a frequency corresponding to absorption of $n$ photons, and the matrix elements calculated from the complete $n-1$:th-order perturbed wave function as $\langle F_{k_{\rm n},\ell_{\rm n}}\|\mathbf{D}\|\rho^{(\rm n-1)}\rangle$, for $n=2-4$.

That the matrix elements are gauge invariant in spite of the very different perturbed wave functions is illustrated in Table~\ref{M3Table}.
Here the  second-order perturbed wave functions are used to calculate $\textrm{M}^{(3)}$, as in Eq.~(\ref{M3}).
The results in the two  gauges agree well, but it is clear that
in both cases a significant contribution comes from  the $k_1$-component, $\rho^{(2,k_1)}$. 
In length gauge there are two such contributions, one with an amplitude  growing with $r$ and one with a constant amplitude. Still, the sum 
of the terms agrees well with the velocity gauge results. 
In accordance with the discussion around Eq.~(\ref{M3approx}) above  the $\rho^{(2,k_1)}$ contributions 
  cancels approximately half of the contribution from $\rho^{(2,k_2)}$. 
 As already mentioned also Ref.~\cite{PhysRevA.111.013110}  found that 
 an approximate result for $\textrm{M}^{(3)}$ is obtained by  the on-shell contribution divided with two. 

 The fact that one term in the length-gauge $\rho^{(2,k_1)} $- function increases linearly with $r$ makes the calculation of $\textrm{M}^{(3)}$ less stable numerically than the corresponding calculation in velocity gauge. This instability is accentuated  in higher orders since the length-gauge third-order perturbed wave function will include a component increasing as $r^2$ and so forth. We have thus chosen to calculate the higher-order results in velocity gauge  only. The descriptions of the perturbed wave functions in length gauge are given in Appendix~\ref{LG_pert}, and the analytical evaluation of the reduced matrix elements in length gauge is discussed in Appendix~\ref{ratio_LG}.

\subsection{The Validity of the Asymptotic Approximation}

With the asymptotic  expressions for  continuum wave functions, the
matrix elements for transitions within the continuum can be given in analytical form\cite{marcus:tutorial:2012,Dahlstrom201353}. Above, in Sec.~\ref{subsection:approx}, we discussed how this result can be extended to the situation where more than one above-threshold photon is absorbed or emitted. Eqs.~(\ref{approxM3}-\ref{approxM4},\ref{approxM4equal})  give explicit results for two- and three- photon above-threshold ionization processes. 
In Table~\ref{M4againstformula}
results from the extended asymptotic equation, Eq.~(\ref{approxM4}), are compared with the full ab initio calculation 
 for  three different XUV-photon energies. For the highest energy ($\hbar \Omega_{XUV}=100$~eV)  the  
 asymptotic approximation is,  for each individual term close to the corresponding full result. The 
 final result is further approximately a  sixth of the on-shell contribution, as expected from the discussion in
 Sec.~\ref{subsection:approx}.  The phases, finally, are very similar for all the terms, and can thus be approximated  from the on-shell term. 

 \begin{figure*}[htb]
\includegraphics[width=\textwidth]{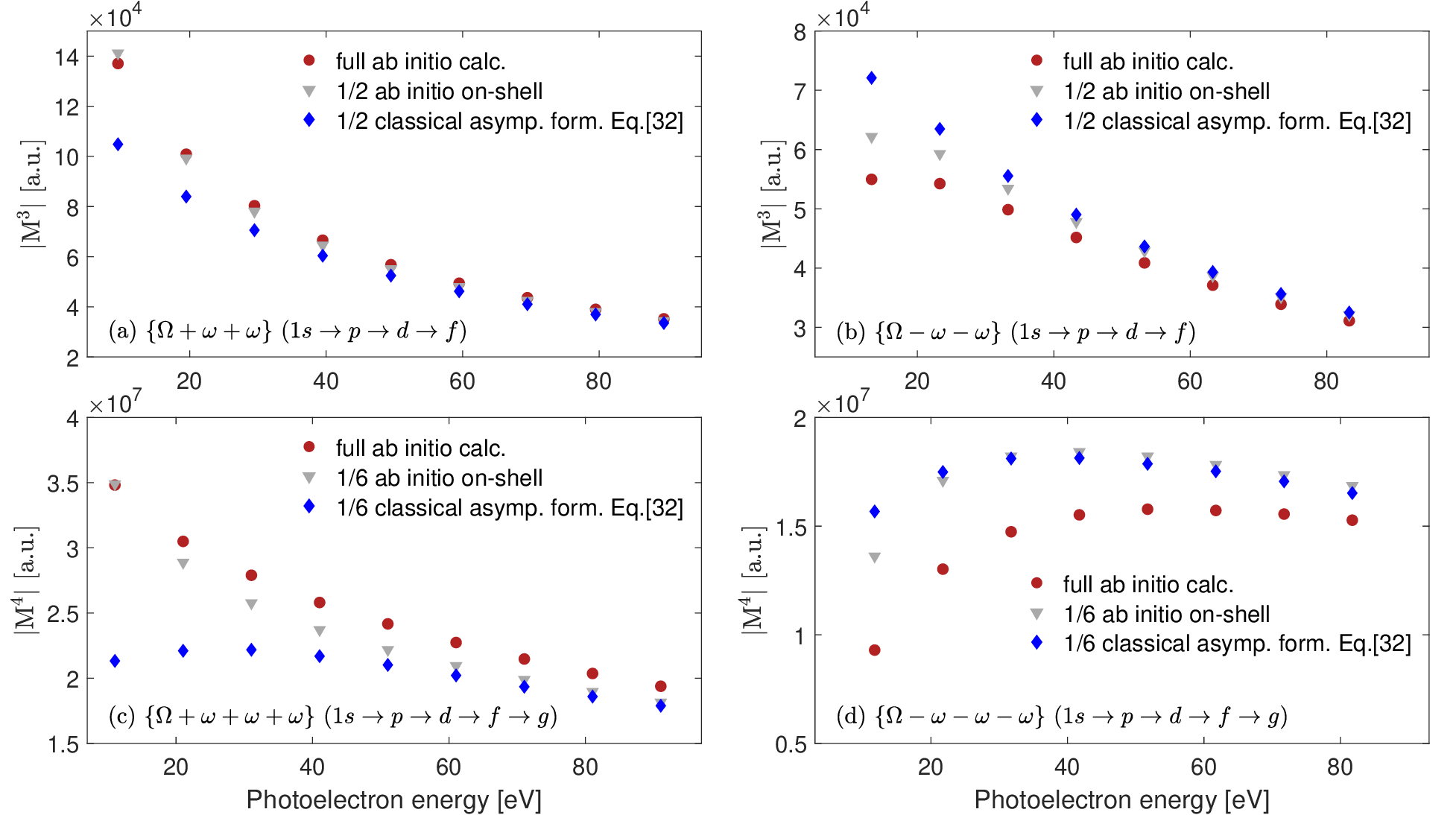}
\caption{{\bf Left column:} The moduli of
the reduced transition  matrix elements for 
 (a) the three- (e.g., pathway 5 in Fig.\,\ref{channel}), and (c) four- (e.g., pathway 15 in Fig.\,\ref{channel}) photon absorption   matrix elements, as a function of photoelectron energy. The red dots show the full ab initio results. The gray triangles give  the on-shell contributions from the ab initio calculations, and the blue diamonds are the results calculated from the asymptotic formula, cf.~Eq.~(\ref{ManyAsymp}). In the two latter cases  the $\textrm{M}^n$-results have been divided by $(n-1)!$.
 {\bf Right column:} The same as (a, c), but for   absorption of one XUV photon and emission of two or three IR photons respectively.
The angular momentum channels are  $1s\rightarrow p\rightarrow d\rightarrow f$ ($\rightarrow g$) and all the photon-orders are included.}
\label{M3M4_abs_emi}
\end{figure*}

Figure~\ref{compareMs} compares the full ab initio results with both the on-shell results from the  asymptotic formula, Eq.~(\ref{ManyAsymp}), divided by $(n-1)!$ ($n-1$ being the number of photons exchanged in the continuum), and the adjusted formula in Eqs.~(\ref{approxM3}-\ref{approxM4}).  For high enough kinetic energies the different approximations agree with each other as well as with the ab initio results. For lower kinetic energies the agreement is less satisfactory. The discrepancy increases  also significantly with the number of IR photons. 
There is further no clear advantage with any of the approximations. 
The  use of all the terms in Eqs.~(\ref{approxM3}-\ref{approxM4}) gives moduli which are   closer to the ab initio result than those obtained from just the on-shell contributions divided by two or six in the absorption, upper panel of  Fig.~\ref{compareMs}, for  both two and three IR photons in addition to the ionizing XUV photon, but in the emission channel, lower panel of  Fig.~\ref{compareMs},  the results are instead slightly worse.  
We conclude that  the adjusted asymptotic expressions in  Eqs.~(\ref{approxM3}-\ref{approxM4},\ref{approxM4equal}) explain the factors  two or six (or larger for even more photons), but do not offer better approximations. 

\begin{figure*}[htb]
\includegraphics[width=\textwidth]{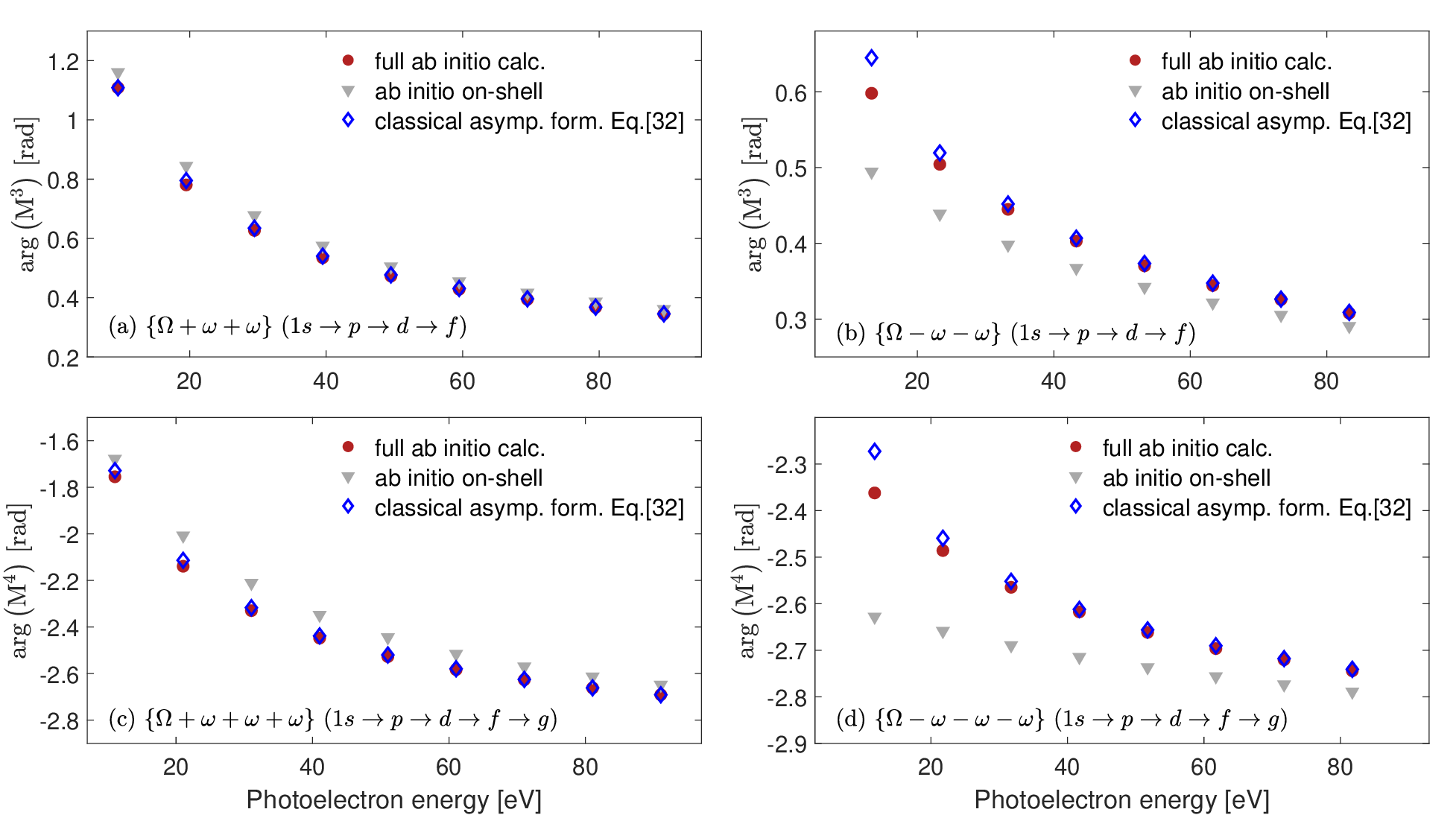}
\caption{{\bf Left column:} The phases of (a) the three- (e.g., pathway 5 in Fig.\,\ref{channel}), and (c) four-photon (e.g., pathway 15 in Fig.\,\ref{channel})  absorption transition matrix elements as a function of the photoelectron energy. The angular momentum channel is $1s\rightarrow p\rightarrow d\rightarrow f$ ($\rightarrow g$), and all photon orders are included. The red dots show the full ab initio results. The gray triangles are the on-shell contributions from the ab initio calculations, while the blue diamonds are the results calculated from the asymptotic formula, Eq.~(\ref{ManyAsymp}). {\bf Right column:} The same as (a, c), but for the (b) three- and (d) four- photon ionization channels with the absorption of one XUV photon and  emission of two or three IR photons, respectively.}
\label{M3M4_abs_emi_pha}
\end{figure*}
 
The results after interaction with two and three IR photons will be discussed below. 
We will start with the pure absorption and emission paths (paths 1 and 5 in 
Fig.\,\ref{channel}(a) and path 6 and 15 in Fig.\,\ref{channel}(b)),
and then continue  with  paths where IR photons are both absorbed and emitted. 

\begin{figure*}[htb]
\includegraphics[width=\textwidth]{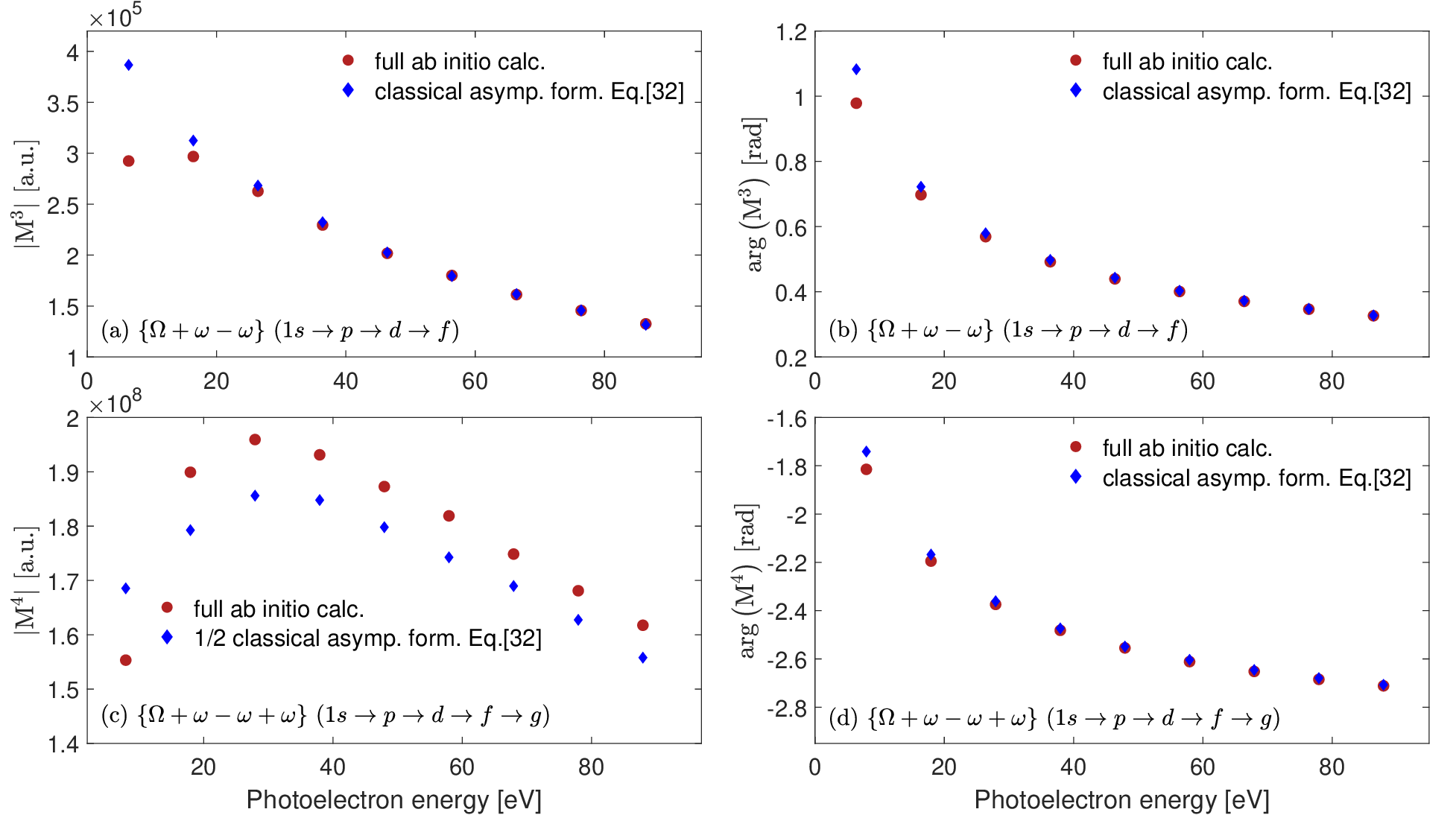}
\caption{{\bf Left column:} The moduli of (a) the three-photon (e.g., pathways 2+4 in Fig.\,\ref{channel}) and (c) four-photon (e.g., pathway 12-14 in Fig.\,\ref{channel}) transition matrix elements that include both emission and absorption of IR photons.  The red dots show the full ab initio results where all photon orders are included,  
while the blue diamonds give  the results calculated from the asymptotic formula, Eq.~(\ref{ManyAsymp}). Here 
the $\textrm{M}^{(4)}$ - results have been divided with two as discussed in Sec~\ref{subsection:approx}.
{\bf Right column:} The same as (a, c), but for the phases of  (b) the three- and (d) the four- photon ionization channels.  
The results are given
as a function of the photoelectron energy and 
the  angular momentum channels are  $1s\rightarrow p\rightarrow d\rightarrow f$ ($\rightarrow g$). }
\label{M2M4_abs_emi}
\end{figure*}

\subsection{Three- and four- photon pathways without re-emission of IR photons}
\begin{figure}[htb]
\includegraphics[width=0.5\textwidth]{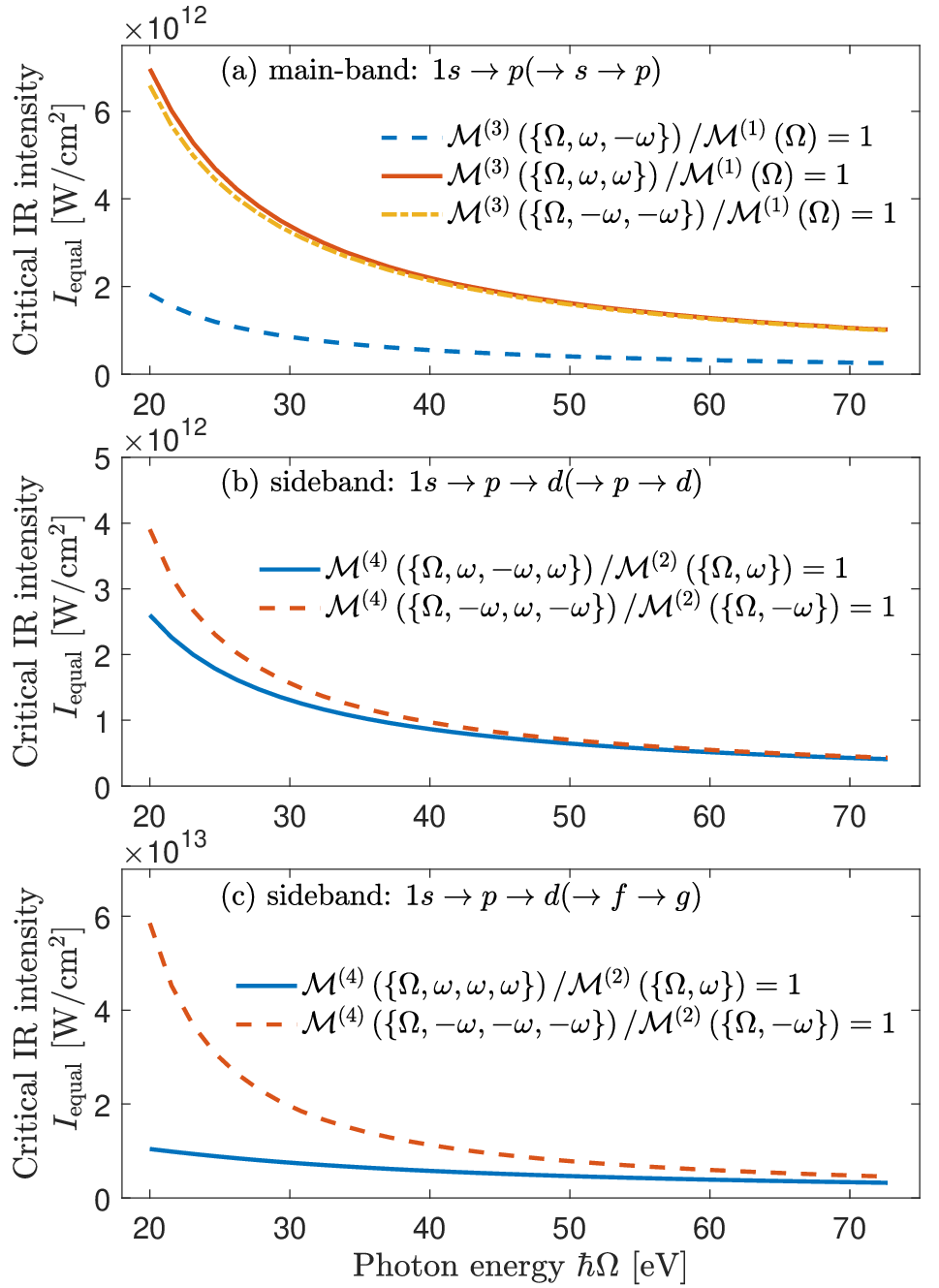}
\caption{(a)  The \textit{critical} IR intensity at which the amplitude of each
three-photon ionization channel, with angular momentum  $1s\rightarrow p \rightarrow s\rightarrow p$,  equals that of  the mainband one-photon channel $1s\rightarrow p$.  (b) A similar comparison for sidebands. Here the
four-photon channel includes both IR-absorption and emission, and the amplitudes are compared with  the two-photon paths where the same amount of net energy is absorbed. The angular momentum channels are  $1s\rightarrow p \rightarrow d\rightarrow p\rightarrow d$, and 
$1s\rightarrow p\rightarrow d$ for the four-, and two-photon amplitudes respectively.
 (c) The same as (b), but the four-photon channels include only emission (dashed red line) or absorption (solid blue line) of IR photons, with angular momentum  $1s\rightarrow p \rightarrow d\rightarrow f\rightarrow g$. The intensities are in all panels  plotted as a function of the XUV photon energy. }
\label{I_IR_MB_SB}
\end{figure}

The three- and four- photon reduced matrix elements, as a function of  photoelectron energy, are displayed in Fig.\,\ref{M3M4_abs_emi} and Fig.\,\ref{M3M4_abs_emi_pha}.
Here Fig.\,\ref{M3M4_abs_emi} and Fig.\,\ref{M3M4_abs_emi_pha} respectively
show moduli and phases for the case where absorption of one XUV photon is accompanied  by absorption or emission  of  two or three IR photons (with $\hbar \omega_{IR} =1.55$~eV). The on-shell contributions to these matrix elements  are for absorption those shown as pathway numbers 5 and 15 in Fig.\,\ref{channel}, and for emission pathways 1 and 6. The angular momentum increases by one unit for each absorbed photon in both cases. 
The ab initio results, red circles,  are compared with the on-shell analytical formula, blue diamonds, from Ref.~\cite{Dahlstrom201353}, cf.~Eq~(\ref{ManyAsymp}), here used with the
so-called long range corrections~\cite{Dahlstrom201353},  and divided with two and six for $\mathrm{M}^{(3)}$ and $\mathrm{M}^{(4)}$ respectively, as discussed above.  
For the three-photon transition amplitudes Fig.\,\ref{M3M4_abs_emi}a-b), the analytical prediction reproduces well the decreasing trend with higher  photoelectron energy, and even though there is a distinct difference at low energies, the approximation  clearly  approaches the full calculation  at higher photoelectron energies. 
For four-photon transitions, Fig.\,\ref{M3M4_abs_emi}c-d), however, the analytical prediction  
 is only slowly approaching the full result, as was also seen in Fig.~\ref{compareMs}.

We compare also with the ab initio calculated on-shell results, also divided by two and six. These results are shown as gray triangles. Since they include the angular-momentum dependence, neglected in the asymptotic formula,  they are expected 
 to give better results than the latter at low kinetic energies. This is clearly also the case for the moduli in the absorption channel, but less so for the emission paths.  
The difference between the full results, where energy is not conserved at intermediate steps,  and the ab initio on-shell contribution  in 
{Fig.\,\ref{M3M4_abs_emi} is a pure quantum mechanical effect.

Fig.\,\ref{M3M4_abs_emi_pha} shows the phase of the reduced matrix elements.
Here the analytical predictions show good agreement with the full ab initio calculation. The analytical prediction is even closer to the full result than to the ab initio on-shell result, which is the quantity that it approximates.  We have no explanation for this. It might just be due to cancellation of errors. 

Although  the  asymptotic formula often gives a decent approximation for the phase induced by  higher-order photon interactions,  
the moduli, even when scaled  with the appropriate factor, are less well represented
  
\begin{figure*}[htb]
\includegraphics[width=\textwidth]{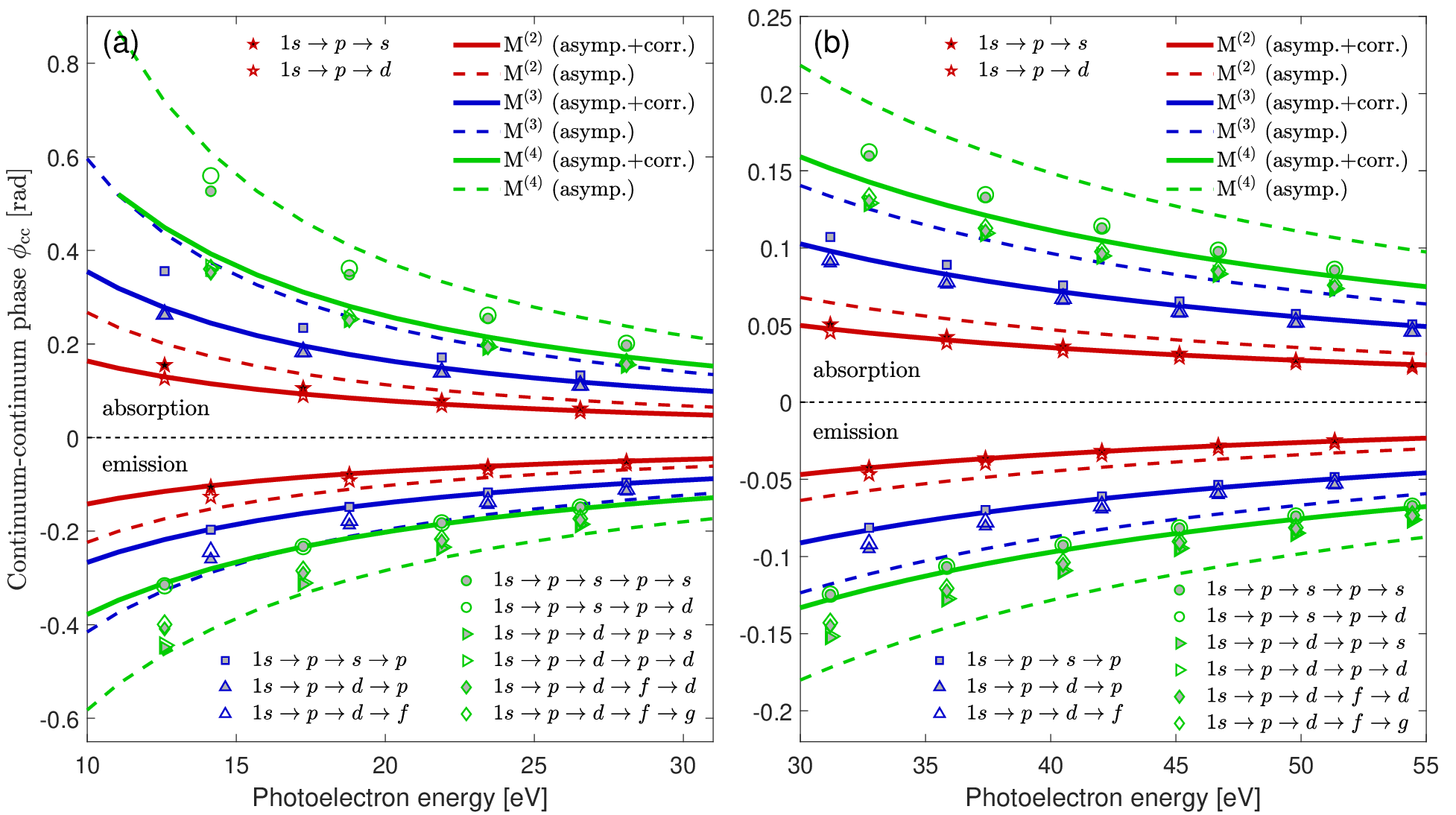}
\caption{(a) The continuum-continuum transition phases as a function of the photoelectron energy (from 10\,eV to 30\,eV), for one-, two-, and three- photon above-threshold ionization. (b) The same as (a), but for higher photoelectron energies from 30\,eV to 60\,eV. The upper and lower half-planes correspond to the absorption and emission of one/two/three IR photons, respectively. 
The scatters show the  ab initio cc-phases calculated from the transition matrix elements for different ionization channels, while
the solid (dashed) lines give the cc-phases within the asymptotic approximation, cf.~Eq.~(\ref{ManyAsymp}) including (excluding) the long-range amplitude corrections.}
\label{CC_phase1}
\end{figure*}

\begin{figure*}[htb]
\includegraphics[width=\textwidth]{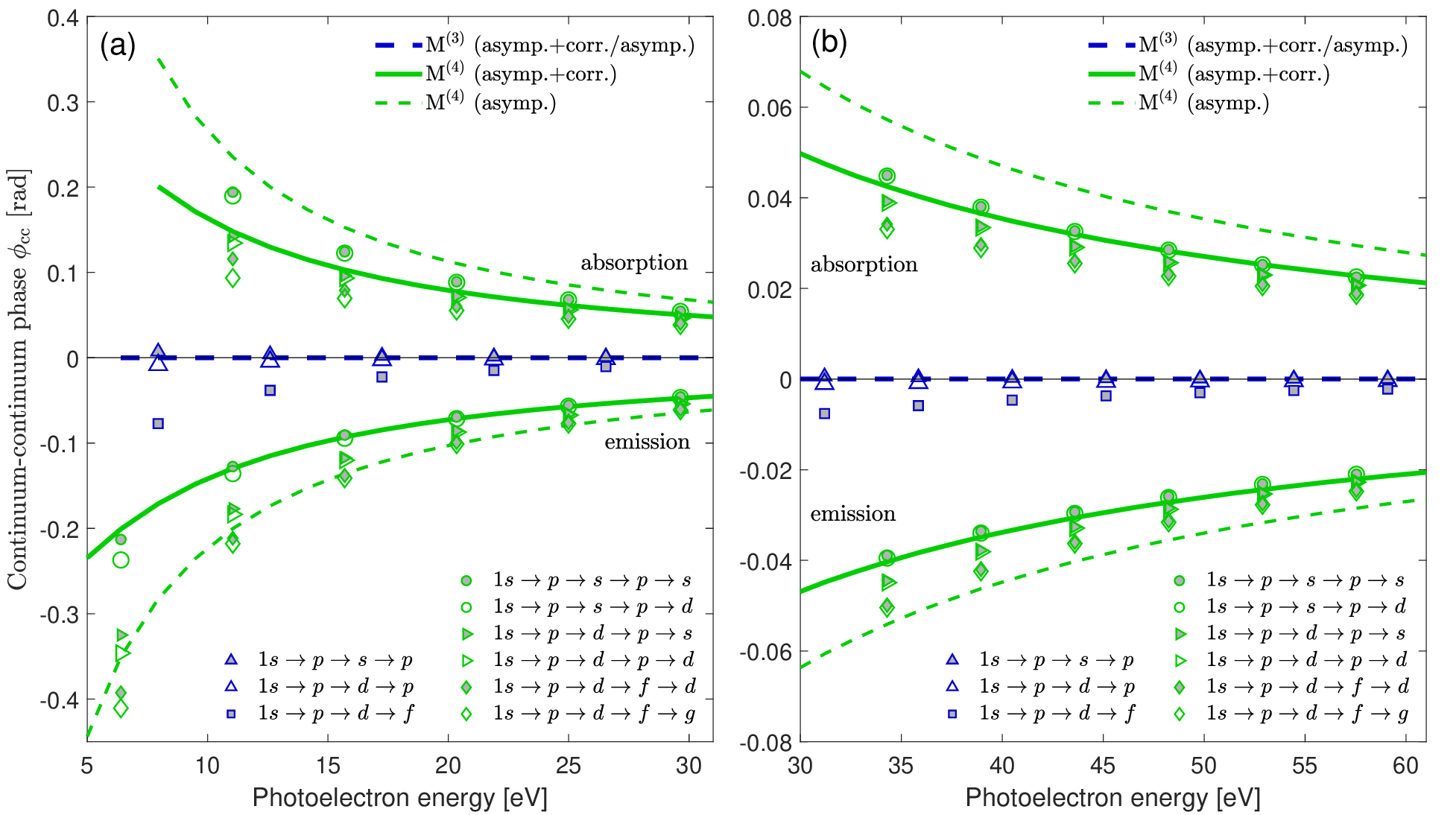}
\caption{(a) The continuum-continuum transition phases as a function of the photoelectron energy from 5\,eV to 30\,eV, for two- and three- photon above-threshold ionization channels with both IR-emission and absorption. (b) The same as (a), but for higher photoelectron energies from 30\,eV to 60\,eV.
The scatters show the ab initio cc-phases calculated from the transition matrix elements for different ionization channels, while
the solid (dashed) lines give  the cc-phases within the asymptotic approximation, cf.~Eq.~(\ref{ManyAsymp}), including (excluding) the long-range amplitude corrections. For ${\rm M}^{(4)}$ (three IR photons) 
the upper and lower half-planes correspond to the absorption and emission of one \textit{net} IR photon, respectively.}
\label{CC_phase2}
\end{figure*}

\begin{figure*}[htb]
\includegraphics[width=\textwidth]{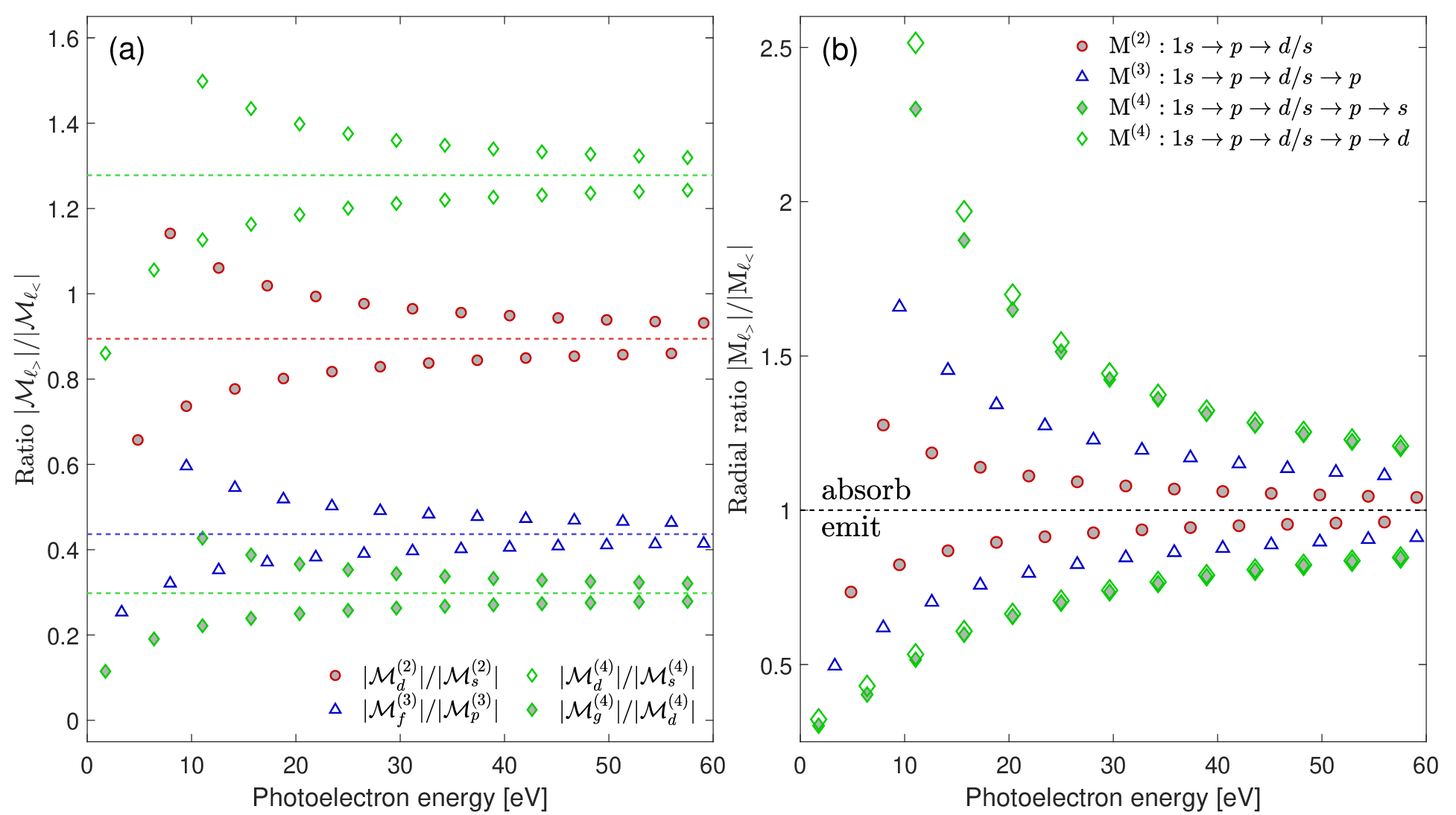}
\caption{ (a) The ratios of the modules of the full matrix elements, $\vert \mathcal{M}_{\ell_>}\vert/\vert\mathcal{M}_{\ell_<}\vert$, for the two-, three-, and four- photon pathways (e.g., the pathways 1, 5, 6, 10, 11, 15 in Fig.\,\ref{channel}), where all possible channels which are leading to the same final partial wave, $\ell$, are coherently summed. The horizontal lines show the ratio of the (summation of) corresponding angular parts of the matrix elements $\mathcal{M}_{\ell}$, i.e. with the radial part set to one. The absorption (emission) cases are above (below) the corresponding horizontal line. (b) The ratios of  the radial part of $\vert \textrm{M}_{\ell_>}\vert/\vert\textrm{M}_{\ell_<}\vert$,
for the two-, three-, and four- photon pathways, with  $\ell_{>/<}$ denoting the angular momentum after two photons, i.e.  $\ell_<=0$ and $\ell_>=2$. The scatters denote the results for different ionization channels, as given in the legend.}
\label{FanoProp1}
\end{figure*}

\subsection{\label{on_shell2} Three- and four- photon pathways with absorption and re-emission of a pair of IR photons}

Pathways 2) and 4), as well as 7)-9) and 12)-14) in  Fig.\,\ref{channel}) include both absorption and emission of IR photons. The first two are three-photon channels where the final photoelectron has the same energy as if it had just absorbed the XUV photon. The third group results in the net emission  of one IR photon, and the fourth in net absorption of one IR photon. When the different time orders, both emission followed by absorption  and vice versa, are added, there are important cancellations. 

The three-photon channel, where, in addition to the XUV-photon absorption, one IR photon is absorbed and one is emitted, produces photoelectrons of the same energy as just XUV absorption. Results for this 
scenario  are shown in Figs.\,\ref{M2M4_abs_emi}(a-b). This channel  was discussed 
 around Eq.~(\ref{equalEqforrho3}), where it was shown that   the $k_1$-components inherited from the first-order perturbed wave function cancel, and only the two on-shell contributions survive. This is also seen in Eq.~(\ref{approxM3}) where the second term is zero if $\omega_1=-\omega_2$. It is thus not surprising to find that the asymptotic formula can  be used directly without any scaling factor in
 Figs.\,\ref{M2M4_abs_emi}(a-b). The asymptotic formula is also performing well.
 Only at very low electron kinetic energy is the deviation from the full result significant, at least for the moduli. 

For the four- photon channels there are additional time-orders to consider. Path 12-14 in Fig.\,\ref{channel} show the three possibilities for 
 \textit{net} absorption of one IR photon for the case where  the XUV photon is absorbed first.  Results for this scenario, although including the permutations of the step where the XUV photon is absorbed in later stages,   are presented in 
Fig.\,\ref{M2M4_abs_emi}(c) and Fig.\,\ref{M2M4_abs_emi}(d) for the moduli and phase of the reduced matrix elements, respectively.  Again there are cancellations when  different time orders are added. In Eq.~(\ref{approxM4equal}) it was found that 
a full calculation will give half of the on-shell result for high enough kinetic energies. Fig.\,\ref{M2M4_abs_emi}(c) shows indeed good agreement between the asymptotic formula divided by two and the ab initio result in the high-energy region. The result for the phases is also satisfactory. 

\subsection{Intensity dependence}
In  RABBIT experiments the sidebands, formed by interference between IR photon emission and absorption to the same final energy, show
oscillations corresponding  to $2\omega_{IR}$. With low IR intensity, higher-order photon exchange in the continuum will of course be suppressed,
but under some circumstances it might be desirable to increase the intensity to obtain 
a better signal-to-noise ratio. Many of the higher photon paths 
 show   different $\omega_{IR}$-dependencies. For example, interference between paths 6) and 11) in Fig.\,\ref{channel} will  result in oscillations corresponding  to $4\omega_{IR}$. This might be utilized to detect and discriminate against some of these paths.   The paths where pairs of IR photons are absorbed and then re-emitted 
are, however, more problematic since they, for the same harmonics and the same sidebands as the one-IR-photon paths,  give rise to $2\omega_{IR}$-oscillations, i.e.,   indistinguishable from  the true RABBIT signal. 
 
As seen in Fig.~\ref{M3M4_abs_emi} and Fig.~\ref{M2M4_abs_emi}, the modulus squared of the amplitudes increases significantly with increasing  photon number. The RABBIT signal scales with the IR intensity, while the interference between three-IR photon paths and  one-IR photon paths scales as the intensity squared. An interesting question is thus at which intensity the higher-order contributions will affect the signal significantly.
Figure\,\ref{I_IR_MB_SB} shows the \textit{critical} IR intensity, i.e., the intensity  at which the higher-order signal is expected to equal  the lowest-order one as a function of the XUV-photon energy.
The upper panel relates the three-photon contribution to the pure XUV result.  The middle panel relates the four-photon contribution with absorption and re-emission of one IR photon pair to the two-photon contribution, and the bottom panel relates finally the  four-photon path with IR photon absorption or emission only  to the same two-photon contribution.  Depending on the path studied and the XUV-photon energy, the critical intensity  starts from slightly below $10^{12}$~W/m$^2$, which is consistent with the results in Ref.~\cite{Jiang2025}. Since this is when the contributions are equal, the signal in, e.g., the RABBIT sideband is expected to be affected at even lower intensities. 

The results in Fig.\,\ref{I_IR_MB_SB} are obtained with 
the \textit{full} three- and four- matrix elements $\mathcal{M}^{(3)}$, $\mathcal{M}^{(4)}$, which are obtained  from the reduced matrix elements as detailed  in Appendix\,\ref{full_mat}.

\subsection{Continuum-continuum transition phases in higher-order ionization channels}

Above, the results  for moduli and phases of the multi-photon matrix elements have been displayed. The spectral derivative of these phases is the so-called atomic delay. It is customary to divide it into the phase from the XUV-photon transition, the Wigner delay, and a remainder called the continuum-continuum (cc) delay. While the Wigner phase is strongly dependent on the species studied, and thus of physical interest, the cc-phase is typically rather universal as discussed in the introduction.  Here we show the extracted cc-phase for interaction with one, two, or three IR photons.  

Figure\,\ref{CC_phase1}(a-b)  shows the continuum-continuum (cc) phases as a function of the
photoelectron energy in two energy regions. The  
 upper (positive value) and lower (negative value) half planes   correspond to  absorption (pathways 11, 5, 15 in Fig.\,\ref{channel}) and emission (pathways 10, 1, 6) of one, two, or three IR photons. It is clear that the  cc-phases of all ionization channels increase (decrease) monotonously  with the photoelectron energy in the emission (absorption) path, but the 
higher-photon channels show a larger spread of the ab initio  results (scatters) for different angular momentum channels, indicating a stronger dependence on the angular momentum. The deviations from the analytical predictions, which we compare here with results including (solid lines) or excluding (dashed lines) the long-range correction, also increase with photon number. This might be  due to angular momentum effects, but also due to  the implicit use of the on-shell approximation in the analytical formula, cf.~Table~\ref{M4againstformula}, which shows  
off- as well as on-shell contributions to ${\textrm M}^{(4)}$ for a few different XUV-photon energies.
When the photoelectron kinetic energy increases, the deviation from the analytical results decreases gradually as expected.

Another observation concerns the effects of the intermediate angular momenta on ${\textrm M}^{(3)}$ and ${\textrm M}^{(4)}$. Here the ${\textrm M}^{(3)}$- results  for the two $1s\rightarrow p \rightarrow d\rightarrow \ell$  channels  (blue triangles) show rather similar phases, while the $1s\rightarrow p \rightarrow s\rightarrow \ell$ result is different, indicating that the intermediate angular momentum is more important than the final one. The ${\textrm M}^{(4)}$-phases  offers even more information. They  cluster into  three groups, and within each group only the final angular momentum differs.  In addition, the results for  two of these groups are closer to each other than to the third one, and these two groups share all but the \textit {two last} angular momenta. 
The conclusion that the  angular momentum effects from the earlier steps dominate is further supported  by the comparison between the two groups where  it is the third-step angular momenta which are the same and the second-step ones that differ. Here there is no clustering of the phases. 

\begin{figure*}[htb]
\includegraphics[width=\textwidth]{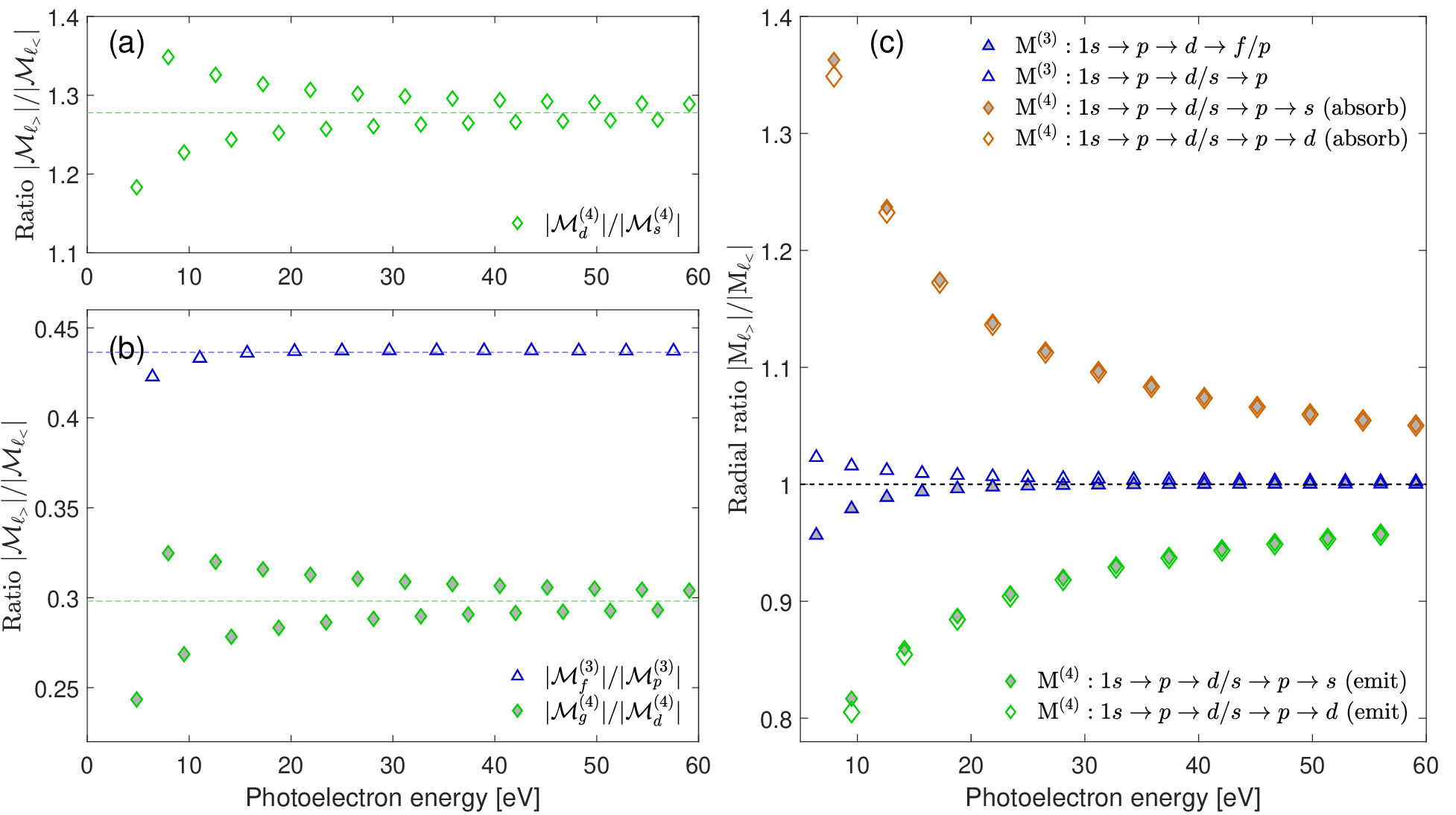}
\caption{ (a) The ratios of the modules of the full matrix elements for, $\vert \mathcal{M}_{d}^{(4)}\vert/\vert\mathcal{M}_{s}^{(4)}\vert$, for the four-photon pathways with both emission and absorption of IR photons (e.g., the pathways 7, 8, 9, 12, 13, and 14 in Fig.\,\ref{channel}), where all  possible channels which are leading to the same final partial wave,  $\ell=0$ or $\ell=2$, are coherently summed. The horizontal lines are the ratio of the (summation of) corresponding angular parts of the matrix elements $\mathcal{M}_{\ell}$, i.e. with the radial part set to one. The \textit{net} absorption (emission) cases are above (below) the corresponding horizontal line. (b) The same as (a), but for the three-photon case between $p$ and $f$ partial waves, $\vert \mathcal{M}_{f}^{(3)}\vert/\vert\mathcal{M}_{p}^{(3)}\vert$; and for the four-photon case between $d$ and $g$ partial waves, $\vert \mathcal{M}_{g}^{(4)}\vert/\vert\mathcal{M}_{d}^{(4)}\vert$. (c) The ratios of  the radial part of $\vert \textrm{M}_{\ell_>}\vert/\vert\textrm{M}_{\ell_<}\vert$, for the three- and four- photon pathways, 
with $\ell_{>/<}$ denoting the angular momentum after two photons, i.e.
 $\ell_<=0$ and $\ell_>=2$. The scatters denote the results for different ionization channels, as given in the legend. Absorption (emission) denotes \textit{net} absorption (emission) of one IR photon. }
\label{FanoProp2}
\end{figure*}

The cc-phases for
the pathways that include both absorption and emission of IR photons, e.g., pathways 2, 4, 7-9, 12-14 in Fig.\,\ref{channel}, are shown in Fig.\,\ref{CC_phase2}~(a-b). 
 The analytical formula predicts here a zero cc-phase for ${\textrm M}^{(3)}$, i.e. when one IR photon is absorbed and one is emitted. 
 This is also more or less what is found for  angular momentum channels $1s\rightarrow p \rightarrow \ell  \rightarrow p$
 (blue standing triangles). Here we have first the vanishing of the off-shell contributions discussed  for all ${\textrm M}^{(3)}$- contributions involving both IR emission and absorption in connection with Eq.~(\ref{approxM3}). In addition, the angular momentum contribution at the second intermediate step vanishes, which  can be inferred from Eq.\,(\ref{Lcor_In}). Finally, the angular momentum contribution from the first intermediate step equals that of the final state, and Eq.\,(\ref{Lcor_In})) predicts also here a substantial cancellation.
 The $1s\rightarrow p \rightarrow d  \rightarrow f$ channel, where the  angular momentum contribution from the first intermediate step differs from that of the final state, shows in contrast a small, but non-vanishing,  phase which must be attributed to the  angular momentum dependence.
For   ${\textrm M}^{(4)}$  Fig.\,\ref{CC_phase2}, as Fig.\,\ref{CC_phase1}, show phases (scatters)  with a clear $\ell$-dependence which is weakened with increasing photoelectron energy.

\subsection{Fano propensity rules in higher-order ionization channels}
Finally, we discuss the relative importance of different angular momentum channels. The so-called Fano propensity rule~\cite{PhysRevA.32.617} states that photoionization from $\ell$ to $\ell+1$ dominates over $\ell$ to $\ell-1$. Similar effects affect also the second-order matrix elements as discussed in Ref.~\cite{PhysRevLett.123.133201}, and can be used to understand the importance of different channels in ionization processes involving additional photon interactions.

Figure\,\ref{FanoProp1}(a)  shows 
the ratios of the moduli of the full matrix elements, $\vert \mathcal{M}_{\ell_>}\vert/\vert\mathcal{M}_{\ell_<}\vert$, for the two-, three-, and four- photon pathways (e.g., the pathways 1, 5, 6, 10, 11, 15 in Fig.\,\ref{channel}), where all possible channels which are leading to the same final partial wave, $\ell$, are coherently summed. The horizontal lines show the ratio of the pure angular parts, i.e. with the radial part set to one. The absorption (emission) cases are above (below) the corresponding horizontal line. The tendency for transitions to a higher angular momentum to dominate in absorption, while those to the lower angular momentum are more important in emission, is clearly seen. The rule found for two-photon transitions prevails thus in higher orders.  To better understand this behavior, we study in 
Fig.\,\ref{FanoProp1}(b)
individual angular momentum channels.
Here the ratios   of the \textit{radial part} of the  matrix elements for channels with different angular momenta after the second photon are shown, i.e. two-photon channels $1s\rightarrow p\rightarrow \ell$, (with $\ell_>=2$ and $\ell_<=0$), three-photon channels $1s\rightarrow p\rightarrow \ell \rightarrow p$, and four-photon channels $1s\rightarrow p\rightarrow \ell \rightarrow p\rightarrow s$, $1s\rightarrow p\rightarrow \ell \rightarrow p\rightarrow d$. The upper (i.e. ratios larger than one) and lower (ratios less than one) half planes correspond indeed to absorption and emission. In the case of two-photon transitions (circles), the electron is prone to increase (decrease) its angular momentum for absorption (emission) of an IR photon in the continuum, and thus the radial part of $\vert\textrm{M}_{d}\vert/\vert\textrm{M}_{s}\vert$ is larger (smaller) than one, as  discussed in detail in Ref.~\cite{PhysRevLett.123.133201}. 
The triangles (three-photon) and diamonds (four-photon) in Fig.\,\ref{FanoProp1}(b) show  how  the memory of the  angular momentum induced by the second photon survives also when higher-order interactions are studied. Here it is worth noting that although the third-photon absorption transition from $s$ to $p$ has a larger amplitude than from $d$ to $p$,  it does not alter the tendency set by the second photon. The same pattern is seen for four photons, where the last angular momentum transition affects the results only to a minor degree, as seen from the discrepancy between empty and filled green diamonds.



In Fig.\,\ref{FanoProp2} the focus is  instead on the paths that include  both emission and absorption of IR photons (e.g., the pathways 2, 4, 7, 8, 9, 12, 13, and 14 in Fig.\,\ref{channel}), and all  time-orders of the processes are summed over.
At each continuum-continuum transition both  emission and absorption are now contributing, and any final propensity pattern must result from 
the competition between the different photon orders. 
%
%
Fig.\,\ref{FanoProp2}(a) shows
the ratios of the moduli of the full matrix elements, $\vert \mathcal{M}_{d}^{(4)}\vert/\vert\mathcal{M}_{s}^{(4)}\vert$,  where all channels which are leading to the same final partial wave are coherently summed. The horizontal lines are the ratio of the (summation of) corresponding angular parts of the matrix elements $\mathcal{M}_{\ell}$, i.e. with the radial part set to one. The \textit{net} absorption (emission) cases are above (below) the corresponding horizontal line.
This is also the trend for the ratio $\vert \mathcal{M}_{g}^{(4)}\vert/\vert\mathcal{M}_{d}^{(4)}\vert$, as shown in Fig.\,\ref{FanoProp2}(b). However, in the three-photon case (blue triangles), there is a slight preference for the smaller angular momentum at low energies (below $\sim 15$~eV).
The origin of this is displayed in 
Fig.\,\ref{FanoProp2}(c) where the  \textit{radial part} of the ratios 
$\vert\textrm{M}_{\ell_>}\vert/\vert\textrm{M}_{\ell_<}\vert$ are shown. 
Here opposite trends for  the 
three-photon channels $1s\rightarrow p\rightarrow \ell \rightarrow p$ (the higher angular momentum for $\ell$ is preferred) and $1s\rightarrow p\rightarrow d \rightarrow \ell$ (the lower angular momentum for $\ell$ is preferred)  are revealed, especially at lower photoelectron energies. This behavior can be traced back  to a \textit{larger} contribution from the  channel where the absorption of the IR photon occurs \textit{before} its emission. The propensity of the summed  result is thus determined by the absorption-then-emission channel: 
i.e. favoring the larger angular momentum after two photons, $d$ over $s$, and the smaller after three, $p$ over $f$. 
In the four-photon channels with different angular momenta after two photons, also shown in Fig.\,\ref{FanoProp2}(c),  the $k_2$ component determines (mainly by its amplitude)  the propensity within each photon order. Due to  comparable contributions for  the three net-absorption paths ($\omega, \omega, -\omega$), ($\omega, -\omega, \omega$), and ($-\omega, \omega, \omega$), the  final trend is determined by 
the fact that two of the three photon orders imply absorption of the first IR photon. This leads  to a propensity for the higher angular momentum in this channel.  
Similarly, there is a 
propensity for the lower  angular momentum in the net-emission  channel.

\section{Conclusions}
In conclusion, we have shown how the asymptotic multi-photon perturbed wave function  can be separated into terms with a definite  oscillation frequency. 
The on-shell component, i.e.  with an energy corresponding to the total number of absorbed or emitted photons,
 shows identical asymptotic phase and amplitude in length and velocity gauges,  and provides a physical description of the outgoing wave packet, in this region.
In contrast, the individual off-shell components of the perturbed wave function are different in the two gauges,  but their
 contributions to the  transition amplitudes still sum up to  a gauge-invariant result.
We have further shown that the matrix elements calculated from on- and off-shell perturbed wave functions partly cancel. For absorption or emission of equal-energy above-threshold photons this leads to a cancellation of  a specific fraction of the on-shell part, and this fraction is determined  by  the number of photons being absorbed and/or  emitted.  

Propensity rules in the spirit of those found by Fano have earlier been discussed for two-photon amplitudes 
with an IR photon being absorbed or emitted  by a continuum electron. We  have here shown that similar  propensity rules exist also for many-photon exchange.
%
After a coherent summation over all intermediate 
angular momenta, a larger (smaller)  final partial wave is more preferred in the \textit{net} absorption (emission) case. This fact will also determine the photoelectron angular distribution. 
%
For each \textit{individual}  higher-order (three- or four- photon) transition channel, however, the propensity rule is mainly determined by the angular momentum \textit{after two photons} due to the coherent interference of the on-shell component with the off-shell ones. It is worth noting that this is an essential difference compared to the two-photon case which is governed by the original Fano propensity rule for each channel, and since only the on-shell  component exists here, it translates directly to the rule for the final   angular momentum.


\begin{acknowledgments}
We are grateful to Anne L'Huillier, David Busto, Leon Petersson, and  Zden{\ifmmode \check{e}\else \v{e}\fi{}}k Ma{\ifmmode \check{s}\else \v{s}\fi{}}{\'{\i}}n for insightful discussions,  and
acknowledge financial support from the Swedish Research Council (2024-04115) and the Knut and Alice Wallenberg Foundation (2024.0120). Y. L. is thankful to Mattias Bertolino, Jan Marcus Dahlstr{\"o}m, Yueming Zhou, and Liang-Wen Pi for fruitful discussions on Green's function and continuum-continuum time-delays.
\end{acknowledgments}

\appendix
\begin{widetext}

\section{\label{LG_pert}The asymptotic behavior of perturbed wave functions in \textit{length gauge}}

\subsection{\label{green_func} Derivation using the Green's function}

In the following, we resort to the Green's function formalism to evaluate the \textit{asymptotic behavior} of the perturbed wave functions that originates from an oscillating source term. For the inhomogeneous equation in Eq.\,(\ref{rho1eq}) (as well as the higher-order counterparts in e.g. Eq.~(\ref{rho2eq})), the Green's function $g^\pm_{\ell_j}(r,r^\prime)$ is defined as
\begin{equation}
\left(\epsilon_j-h_{\ell_j}(r)\pm i0^+\right)g^\pm_{\ell_j}(r,r^\prime)=\delta(r,r^\prime).
\label{gf}
\end{equation}
After projection of $g^\pm_{\ell_j}\coloneq \left(\epsilon_j-h_{\ell_j}\pm i0^+\right)^{-1}$ onto the eigenstates of the operator $h_{\ell_j}$, and 
summation-integration over the energies \cite{Hameka_GF}, the Green's function can be
expressed in terms of
Coulomb functions as
\begin{equation}
    g^\pm_{\ell_j}(r,r^\prime) =-\pi F_{k_j,\ell_j}(r_<) H_{k_j,\ell_j}^\pm(r_>),
    \label{gf_Coul}
\end{equation}
with $r_<=\min(r,r^\prime)$ and $r_>=\max(r,r^\prime)$. 

The second- and third- order perturbed wave functions can now be expressed as
\begin{subequations}
\begin{equation}
\rho_{\Omega,\omega_1,a}^{(2)}(r)=  g^+_{\ell_2} {\mathbf{D}}^{\omega_1} \| \rho_{\Omega,a}^{(1)}\rangle = \langle \ell_1\| \textbf{C}^1\| \ell_a\rangle \times\int_0^\infty g^+_{\ell_2}(r,r^\prime)\hat{\mathcal{O}}^{\omega_1}_{\rm L/V}(r^\prime)\rho_{\Omega,a}^{(1)}(r^\prime)dr^\prime,
\label{rho2gf}
\end{equation}
\begin{equation}
\rho_{\Omega,\omega_1,\omega_2,a}^{(3)}(r)= g^+_{\ell_3} {\mathbf{D}}^{\omega_2} \| \rho_{\Omega,\omega_1,a}^{(2)}\rangle= \langle \ell_2\| \textbf{C}^1\| \ell_1\rangle\langle \ell_1\| \textbf{C}^1\| \ell_a\rangle \times\int_0^\infty g^+_{\ell_3}(r,r^\prime)\hat{\mathcal{O}}^{\omega_2}_{\rm L/V}(r^\prime)\rho_{\Omega,\omega_1,a}^{(2)}(r^\prime)dr^\prime,
\label{rho3gf}
\end{equation}
\label{GF_rho}
\end{subequations}
where $\hat{\mathcal{O}}_{\rm L/V}^{\omega_{1,2}}$ is the radial part of the transition operator ${\mathbf{D}}^{\omega_{1,2}}$ in Eq.\,(\ref{reduced}) for photon $\omega_{1,2}$. The integrations in Eq.\,(\ref{GF_rho}) are  evaluated analytically by adopting the Wentzel-Kramers-Brillouin (WKB) approximation to express the argument of the Coulomb functions: $F_{k_j,\ell_j}(r)\sim \sin\Phi_{k_j,\ell_j}(r)$, $G_{k_j,\ell_j}(r)\sim \cos\Phi_{k_j,\ell_j}(r)$, and $H^+_{k_j,\ell_j}(r)\sim \exp\left[i\Phi_{k_j,\ell_j}(r)\right]$, where the phase is approximated as $\Phi_{k_j,\ell_j}(r)\approx\left[\int_0^r\kappa_j(r^\prime)dr^\prime\right]$ with the local momentum $\kappa_j(r)=\sqrt{2\left[\epsilon_j+Ze^2/\left(4\pi \epsilon_0r\right)-\hbar^2\ell_j(\ell_j+1)/(2mr^2)\right]}$. Then the integral in Eq.\,(\ref{GF_rho}) is obtained as 
\begin{equation}
\begin{aligned}
\mathcal{G}^\pm_{j,s}\left[f(r)H_{k_s,l_s}^\pm(k_sr)\right]&\coloneq \int_0^\infty Re\left(g^\pm_{\ell_j}(r,r^\prime)\right)f(r^\prime)H^\pm_{k_s,l_s}(r^\prime)dr^\prime=-\pi \int_0^\infty F_{k_j,\ell_j}(r_<)G_{k_j,\ell_j}(r_>)f(r^\prime)H^\pm_{k_s,l_s}(r^\prime)dr^\prime\\
&\approx\frac{1}{k_j}\sum_{n=0}^\infty i^{n} \left[\frac{1}{(\pm k_s+k_j)^{n+1}}-\frac{1}{(\pm k_s-k_j)^{n+1}}\right]\times\frac{\partial^{n}f(r)}{\partial r^{n}}\times H_{k_s,l_s}^\pm(r),
\end{aligned}
\label{op_G}
\end{equation}
where $\int_{a}^{b} e^{i\varphi(r^\prime)}f(r^\prime) dr^\prime \approx e^{i\varphi(r)}\left(\frac{f(r)}{i\dot{\varphi}(r)}-\frac{1}{i\dot{\varphi}(r)}\frac{d}{dr}\frac{f(r)}{i\dot{\varphi}(r)}+\cdots\right)\Bigg\vert_{a}^{b}$ is used, and the derivatives of the local momenta are neglected \cite{M_Aymar_1981}.

\subsection{\label{commutator} Derivation  using the commutator relation}

In addition, 
the analytical form for the perturbed wave function in the \textit{asymptotic} region can also be obtained by constructing a proper ansatz.
It should contain   necessary frequency components inherited from the source term in addition to the on-shell component.
For example, due to its non-localized source term $\rho_{\Omega,a}^{(1)}$, from  Eq.\,(\ref{rho1eq}),  
 contains  the $k_1$-frequency only, while 
the second-order perturbed wave function $\rho_{\Omega,\omega_1,a}^{(2)}$, from Eq.~(\ref{rho2eq}),  contains $k_1$ and $k_2$ components and thus its ansatz is organized as $\rho_{\Omega,\omega_1,a}^{(2)}=\rho_{\Omega,\omega_1,a}^{(2,k_2)}+\alpha{\mathbf{D}}^{\omega_1}\rho_{\Omega,a}^{\left(1,k_1\right)}+\beta\rho_{\Omega,a}^{\left(1,k_1\right)}$, with the pre-factor $\alpha$ to be determined. Substituting this ansatz into the inhomogeneous Eq.\,(\ref{rho2eq}), we obtain
\begin{equation}
\left(\epsilon_a+\hbar\Omega+\hbar\omega_1-h_{\ell_2}\right)\left(\rho_{\Omega,\omega_1,a}^{(2,k_2)}+\alpha{\mathbf{D}}^{\omega_1}\rho_{\Omega,a}^{\left(1,k_1\right)}+\beta\rho_{\Omega,a}^{\left(1,k_1\right)}\right)={\mathbf{D}}^{\omega_1}\|\rho_{\Omega,a}^{\left(1\right)}\rangle,
\label{rho2_comm}
\end{equation}
The radial hamiltonian is given in Eq.\,(\ref{hradial}) and it can be rewritten into a more compact form as $h_{\ell_j}=\hat{p}_r^2/(2m)+\hat{u}_{\ell_j}$ with the radial momentum operator $\hat{p}_r\coloneq -i\hbar\partial/\partial r$ and the potential operator $\hat{u}_{\ell_j}\coloneq -Ze^2/\left(4\pi \epsilon_0r\right)+\hbar^2\ell_j\left(\ell_j+1\right)/\left(2mr^2\right)$. Since only the asymptotic behavior is of interest here, all the terms in and beyond order $\mathcal{O}\left(1/r^2\right)$ can be safely neglected in the following.
The on-shell component should represent the ionized electronic wave, and thus it must exhibit a steady amplitude in the asymptotic region; the key point is to demand that its source term vanish asymptotically, i.e. $\left(\epsilon_a+\hbar\Omega+\hbar\omega_1-h_{\ell_2}\right)\rho_{\Omega,\omega_1,a}^{(2,k_2)}\rightarrow 0$ when $r\rightarrow \infty$. From Eq.\,(\ref{rho2_comm}), we have 
\begin{subequations}
\begin{equation}
\begin{aligned}
\left(\epsilon_a+\hbar\Omega+\hbar\omega_1-h_{\ell_2}\right)\rho_{\Omega,\omega_1,a}^{(2,k_2)}=&{\mathbf{D}}^{\omega_1}\rho_{\Omega,a}^{\left(1,k_1\right)}-\left(\epsilon_a+\hbar\Omega+\hbar\omega_1-h_{\ell_2}\right)\left(\alpha{\mathbf{D}}^{\omega_1}\rho_{\Omega,a}^{\left(1,k_1\right)}+\beta\rho_{\Omega,a}^{\left(1,k_1\right)}\right)\\
=&{\mathbf{D}}^{\omega_1}\rho_{\Omega,a}^{\left(1,k_1\right)}-\alpha{\mathbf{D}}^{\omega_1}\left(\epsilon_a+\hbar\Omega+\hbar\omega_1-h_{\ell_2}\right)\rho_{\Omega,a}^{\left(1,k_1\right)}+\left[h_{\ell_2},\alpha{\mathbf{D}}^{\omega_1}\right]\rho_{\Omega,a}^{\left(1,k_1\right)}\\
&-\beta\left(\epsilon_a+\hbar\Omega+\hbar\omega_1-h_{\ell_2}\right)\rho_{\Omega,a}^{\left(1,k_1\right)}+\left[h_{\ell_2},\beta\right]\rho_{\Omega,a}^{\left(1,k_1\right)}\\
=&\left[\left(1-\alpha\delta E_{21}\right){\mathbf{D}}^{\omega_1}+\left[h_{\ell_2},\alpha{\mathbf{D}}^{\omega_1}\right]-\beta\delta E_{21}+\left[h_{\ell_2},\beta\right]\right]\rho_{\Omega,a}^{\left(1,k_1\right)}\\
&-\left(\alpha{\mathbf{D}}^{\omega_1}+\beta\right)\left(\epsilon_1-h_{\ell_1}\right)\rho_{\Omega,a}^{\left(1,k_1\right)}\\
=&\left[\left(1-\alpha\delta E_{21}\right){\mathbf{D}}^{\omega_1}+\left[h_{\ell_2},\alpha{\mathbf{D}}^{\omega_1}\right]-\beta\delta E_{21}+\left[h_{\ell_2},\beta\right]\right]\rho_{\Omega,a}^{\left(1,k_1\right)}\\
&-\left(\alpha{\mathbf{D}}^{\omega_1}+\beta\right){\mathbf{D}}^{\Omega}\|a\rangle,
\end{aligned}
\end{equation}
where the last term approaches zero when $r\rightarrow\infty$. Thus, when $r\rightarrow\infty$ we have
\begin{equation}
\left(\epsilon_a+\hbar\Omega+\hbar\omega_1-h_{\ell_2}\right)\rho_{\Omega,\omega_1,a}^{(2,k_2)}\rightarrow\left[\left(1-\alpha\delta E_{21}\right){\mathbf{D}}^{\omega_1}+\left[h_{\ell_2},\alpha{\mathbf{D}}^{\omega_1}\right]-\beta\delta E_{21}+\left[h_{\ell_2},\beta\right]\right]\rho_{\Omega,a}^{\left(1,k_1\right)},
\end{equation}
which should be zero in order to obtain a steady amplitude of the $k_2$ component $\rho_{\Omega,\omega_1,a}^{(2,k_2)}$. It is natural to demand that 
\begin{equation}
    \begin{cases}
    1-\alpha\delta E_{21}=0&\\
    \left[h_{\ell_2},\alpha{\mathbf{D}}^{\omega_1}\right]-\beta\delta E_{21}=0&\\
    \left[h_{\ell_2},\beta\right]=0&\\
    \end{cases}\Rightarrow\begin{cases}
    \alpha=1/\delta E_{21}&\\
    \beta=\left[h_{\ell_2},{\mathbf{D}}^{\omega_1}/\delta E_{21}\right]/\delta E_{21}&\\
    \left[h_{\ell_2},\left[h_{\ell_2},{\mathbf{D}}^{\omega_1}/\delta E_{21}\right]/\delta E_{21}\right]=0&\\
    \end{cases},
\end{equation}
\label{rho2_process}
\end{subequations}
where the energy difference is defined including the centrifugal potentials as 
\begin{equation}
\delta E_{ji}\coloneq\epsilon_j-\epsilon_i-\frac{\hbar^2\ell_j(\ell_j+1)-\hbar^2\ell_i(\ell_i+1)}{2mr^2},
\label{diffE}
\end{equation}
with the on-shell energy $\epsilon_j=k_j^2/2$. 
With the help of the coefficients $\alpha$ and $\beta$, the $k_1$ component is obtained as
\begin{subequations}
\begin{equation}
\rho_{\Omega,\omega_1,a}^{(2,k_1)}=\alpha{\mathbf{D}}^{\omega_1}\rho_{\Omega,a}^{\left(1,k_1\right)}+\beta\rho_{\Omega,a}^{\left(1,k_1\right)}=\left({\frac{{\mathbf{D}}^{\omega_1}}{\delta E_{21}}}+{\left[h_{\ell_2},\frac{{\mathbf{D}}^{\omega_1}}{\delta E_{21}}\right]\frac{1}{\delta E_{21}}}\right)\rho_{\Omega,a}^{\left(1,k_1\right)},
\label{rho2_comm_vol}
\end{equation}
which further gives the specific form of the $k_1$ component in length and velocity gauges after substituting the transition operator ${\mathbf{D}}^{ V/L, \omega}$ in Eq.\,(\ref{reduced}). In the length gauge, the $k_1$ component is 
\begin{equation}
\begin{aligned}
\rho_{\Omega,\omega_1,a}^{(2,k_1)}=&\left(\frac{{\mathbf{D}}^{L, \omega_1}}{\delta E_{21}}+\left[\frac{\hat{p}_r}{2},\frac{{\mathbf{D}}^{L, \omega_1}}{\delta E_{21}}\right]\hat{p}_r\left(\frac{1}{\delta E_{21}}\right)+\hat{p}_r\left[\frac{\hat{p}_r}{2},\frac{{\mathbf{D}}^{L, \omega_1}}{\delta E_{21}}\right]\left(\frac{1}{\delta E_{21}}\right)\right)\rho_{\Omega,a}^{\left(1,k_1\right)}\\
\approx&\left(\frac{{\mathbf{D}}^{L, \omega_1}}{\delta E_{21}}+\left(\frac{1}{\delta E_{21}^2}\right)\left[\hat{p}_r,{\mathbf{D}}^{L, \omega_1}\right]\hat{p}_r\right)\rho_{\Omega,a}^{\left(1,k_1\right)},
\label{LG_rho2}
\end{aligned}
\end{equation}
with $\left[\hat{p}_r,{\mathbf{D}}^{\omega_1}\right]=-i\hbar$. In the velocity gauge, the $k_1$ component is 
\begin{equation}
\rho_{\Omega,\omega_1,a}^{(2,k_1)}=\left(\frac{{\mathbf{D}}^{V, \omega_1}}{\delta E_{21}}+\left[\frac{\hat{p}_r^2}{2}+\hat{u}_{\ell_2},\frac{{\mathbf{D}}^{V, \omega_1}}{\delta E_{21}}\right]\frac{1}{\delta E_{21}}\right)\rho_{\Omega,a}^{\left(1,k_1\right)}\approx \left(\frac{{\mathbf{D}}^{V, \omega_1}}{\delta E_{21}}\right)\rho_{\Omega,a}^{\left(1,k_1\right)}.
\label{length2k1}
\end{equation}
\end{subequations}

Similarly, the third-order perturbed wave function $\rho_{\Omega,\omega_1,\omega_2,a}^{(3)}$ satisfies the inhomogeneous equation
\begin{equation}
\left(\epsilon_a+\hbar\Omega+\hbar\omega_1+\hbar\omega_2-h_{\ell_3}\right)\rho_{\Omega,\omega_1,\omega_2,a}^{(3)}={\mathbf{D}}^{\omega_2}\|\rho_{\Omega,\omega_1,a}^{(2)}\rangle,
\label{rho3_comm}
\end{equation}
where the full perturbed wave function $\rho_{\Omega,\omega_1,\omega_2,a}^{(3)}$ contains $k_1$, $k_2$, and $k_3$ components, i.e. $\rho_{\Omega,\omega_1,\omega_2,a}^{(3)}=\rho_{\Omega,\omega_1,\omega_2,a}^{(3,k_3)}+\rho_{\Omega,\omega_1,\omega_2,a}^{(3,k_2)}+\rho_{\Omega,\omega_1,\omega_2,a}^{(3,k_1)}$.
The last two terms are inherited from the source term. 
The on-shell $k_3$ component represents a particle physically after interacting with three photons, and at large distance it should be an  eigenstate  of $h_{\ell_3}$ with eigenvalue $\epsilon_3=\epsilon_a+\hbar\Omega+\hbar\omega_1+\hbar\omega_2$, 
 i.e., it must be the homogeneous solution to the equation: $\left(\epsilon_a+\hbar\Omega+\hbar\omega_1+\hbar\omega_2-h_{\ell_3}\right)\rho_{\Omega,\omega_1,\omega_2,a}^{(3,k_3)}\rightarrow 0$ $\left(r\rightarrow \infty\right)$, and asymptotically  it obeys Eq.\,(\ref{rhoj}). Following a similar procedure as in Eq.\,(\ref{rho2_process}), the $k_2$ component is derived as
\begin{equation}
\rho_{\Omega,\omega_1,\omega_2,a}^{(3,k_2)}=\left(\frac{{\mathbf{D}}^{\omega_2}}{\delta E_{32}}+\left[h_{\ell_3},\frac{{\mathbf{D}}^{\omega_2}}{\delta E_{32}}\right]\frac{1}{\delta E_{32}}\right)\rho_{\Omega,\omega_1,a}^{(2,k_2)},
\end{equation}
and the $k_1$ component is obtained as 
\begin{equation}
\begin{aligned}
&\rho_{\Omega,\omega_1,\omega_2,a}^{(3,k_1)}=\left\{\left(\frac{{\mathbf{D}}^{\omega_2}}{\delta E_{31}}\right){\left[h_{\ell_2},\frac{{\mathbf{D}}^{\omega_1}}{\delta E_{21}}\right]\frac{1}{\delta E_{21}}}+\left[h_{\ell_3},\left(\frac{{\mathbf{D}}^{\omega_2}}{\delta E_{31}}\right){\left[h_{\ell_2},\frac{{\mathbf{D}}^{\omega_1}}{\delta E_{21}}\right]\frac{1}{\delta E_{21}}}\right]\frac{1}{\delta E_{31}}+\left(\frac{{\mathbf{D}}^{\omega_2}}{\delta E_{31}}\right)\left({\frac{{\mathbf{D}}^{\omega_1}}{\delta E_{21}}}\right)\right.\\
&\left.+\left[h_{\ell_3},\left(\frac{{\mathbf{D}}^{\omega_2}}{\delta E_{31}}\right)\left({\frac{{\mathbf{D}}^{\omega_1}}{\delta E_{21}}}\right)\right]\frac{1}{\delta E_{31}}+\left[h_{\ell_3},\left[h_{\ell_3},\left(\frac{{\mathbf{D}}^{\omega_2}}{\delta E_{31}}\right)\left({\frac{{\mathbf{D}}^{\omega_1}}{\delta E_{21}}}\right)\right]\frac{1}{\delta E_{31}}\right]\frac{1}{\delta E_{31}}\right\}\rho_{\Omega,a}^{\left(1,k_1\right)}.
\end{aligned}
\label{length3k1}
\end{equation}
In length gauge, the $k_1$ component is 
\begin{equation}
\begin{aligned}
\rho_{\Omega,\omega_1,\omega_2,a}^{(3,k_1)}\approx&\left(\frac{1}{\delta E_{31}\delta E_{21}}\right)\left\{{\mathbf{D}}^{L, \omega_2}{\mathbf{D}}^{L, \omega_1}+\frac{1}{\delta E_{31}}\left(\frac{2}{\delta E_{31}}+\frac{1}{\delta E_{21}}\right)\left[\hat{p}_r,{\mathbf{D}}^{L, \omega_2}\right]\left[\hat{p}_r,{\mathbf{D}}^{L, \omega_1}\right]\hat{p}_r^2\right.\\
&\left.+\left(\frac{1}{\delta E_{31}}+\frac{1}{\delta E_{21}}\right)\left[\hat{p}_r,{\mathbf{D}}^{L, \omega_1}\right]{\mathbf{D}}^{L, \omega_2}\hat{p}_r+\frac{1}{\delta E_{31}}\left[\hat{p}_r,{\mathbf{D}}^{L, \omega_2}\right]{\mathbf{D}}^{L, \omega_1}\hat{p}_r+\frac{1}{\delta E_{31}}\left[\hat{p}_r,{\mathbf{D}}^{L, \omega_2}\right]\left[\hat{p}_r,{\mathbf{D}}^{L, \omega_1}\right]\right\}\rho_{\Omega,a}^{\left(1,k_1\right)},
\end{aligned}
\label{LG_rho3}
\end{equation}
while in the velocity gauge, it is
\begin{equation}
\begin{aligned}
\rho_{\Omega,\omega_1,\omega_2,a}^{(3,k_1)}\approx&\left(\frac{{\mathbf{D}}^{V, \omega_2}}{\delta E_{31}}\right)\left(\frac{{\mathbf{D}}^{V, \omega_1}}{\delta E_{21}}\right)\rho_{\Omega,a}^{\left(1,k_1\right)}.
\end{aligned}
\label{VG_rho3}
\end{equation}
The even  higher-order  perturbed wave functions $\rho_{\Omega,\omega_1,\cdots,\omega_{n-1},a}^{(n)}$ with $n>3$,  should contain $n$ components of the frequencies $k_1$, $k_2$, $\cdots$, $k_{n}$, with the momenta given by the energies as $k_n=\sqrt{2\left(\epsilon_a+\hbar\Omega+\cdots+\hbar\omega_{n-1}\right)}$. Following similar procedures to those  discussed above, it is straightforward to obtain the recurrence relation of the off-shell $k_n$ components  
in velocity gauge, $\rho_{\Omega,\omega_1,\cdots,\omega_{n-1},a}^{(n,k_j)}$ $\left(j=1,2,\cdots,n-1\right)$,  as:
\begin{subequations}
\begin{equation}
\rho_{\Omega,\omega_1,\cdots,\omega_{n-1},a}^{(n,k_j)}=\left(\frac{{\mathbf{D}}^{V, \omega_{n-1}}}{\delta E_{nj}}\right)\rho_{\Omega,\omega_1,\cdots,\omega_{n-1},a}^{(n-1,k_j)},
\end{equation}
where 
\begin{equation}
\rho_{\Omega,\omega_1,\cdots,\omega_{j-1},a}^{(j,k_j)} \rightarrow -\pi \textrm{M}_{q_j,a}^{\left(j\right)}H_{k_j,\ell_j}^+(r)\, \,  {\rm when } \, \,  r\rightarrow \infty.
\end{equation}
\label{VG_rhon}
\end{subequations}
In  Eqs.\,(\ref{rho2_comm})-(\ref{VG_rhon}), we approximate the denominators related to the energies in Eq.\,(\ref{diffE}) by omitting the centrifugal-potential terms, i.e., $\delta E_{ji}\approx\epsilon_j-\epsilon_i$, which is adequate in the asymptotic region. 

\section{The radial integral of two continuum wave functions in \textit{length gauge}}

In this appendix, we will discuss the analytical approximation of the radial integral of two oscillatory wave functions. Atomic units will be used below for compactness.

\subsection{\label{asy_approx}The asymptotic approximation and the long-range-amplitude corrections}

Within the asymptotic approximation \cite{marcus:tutorial:2012,Dahlstrom201353}, the perturbed wave function of a certain order is first approximated as only including its on-shell component, and second, the radial integral of a specific ionization channel is analytically evaluated by replacing all the Coulomb wave functions by their asymptotic forms. Within this approximation, each continuum-continuum transition can be approximately calculated by the following radial integral
\begin{equation}
    \begin{aligned}
    \mathcal{I}(k_j,k_i)\coloneq &\int_0^\infty N_{k_j}(r) \sin\left[\Phi_{k_j,\ell_j}(r)\right]r N_{k_i}(r)\exp\left[i\Phi_{k_i,\ell_i}(r)\right] dr\\
    \approx& \frac{i}{2}\int_0^\infty N_{k_j}(r)N_{k_i}(r) r \exp\left[i\Phi_{k_i,\ell_i}(r)-i\Phi_{k_j,\ell_j}(r)\right] dr\\
    =&\frac{1}{\pi\sqrt{k_jk_i}}\exp\left[-\frac{\pi Z}{2}\left(\frac{1}{k_i}-\frac{1}{k_j}\right)\right]\times \frac{1}{\vert k_i-k_j\vert^{2}}\\
	&\times i^{\ell_j-\ell_i-1}\exp\left[i\left(\eta_{\ell_i}(k_i)-\eta_{\ell_j}(k_j)\right)\right]\times \frac{(2k_i)^{iZ/k_i}}{(2k_j)^{iZ/k_j}}\frac{\Gamma\left[{2}+iZ(1/k_i-1/k_j)\right]}{\left(k_i-k_j\right)^{iZ(1/k_i-1/k_j)}}\\
    &\times \left[1+\frac{iZ}{2}\left(\frac{1}{k_i^2}+\frac{1}{k_j^2}\right)\frac{k_i-k_j}{1+iZ(1/k_i-1/k_j)}\right],
    \end{aligned}
    \label{asymp_noL}
\end{equation}
where the amplitude of the Coulomb wave function is described as $N_{k_j}(r)\approx \sqrt{2/(\pi k_j)}\left[1-Z/(2k_j^2 r)\right]$ within the WKB approximation and the phase is $\Phi_{k_j,\ell_j}=k_jr + Z\ln \left(2k_jr\right)/k_j -\ell_j \pi/2 +\eta_{\ell_j}$. The scattering phase of Coulomb wave function is $\eta_{\ell_j}=\sigma_{Z,k_j,\ell_j}+\delta$ as a sum of the Coulomb phase $\sigma_{Z,k_j,\ell_j}+\delta$ and the phase due to short-range potential, $\delta=0$ for the hydrogen atom.

The phase resulting from each step of the continuum-continuum transition is in this approximation
\begin{equation}
    \arg\left[\mathcal{I}(k_j,k_i)\right] = \frac{\pi}{2}(\ell_j-\ell_i-1) + \eta_{\ell_i}(k_i)-\eta_{\ell_j}(k_j) + \phi_{\rm cc}^{\rm asymp.}(k_j,k_i) + \phi_{\rm cc}^{\rm corr.}(k_j,k_i),
\end{equation}
where the continuum-continuum phase is~\cite{marcus:tutorial:2012,Dahlstrom201353} 
\begin{equation}
    \phi_{\rm cc}^{\rm asymp.}(k_j,k_i)\coloneq \arg\left\{\frac{(2k_i)^{iZ/k_i}}{(2k_j)^{iZ/k_j}}\frac{\Gamma\left[{2}+iZ(1/k_i-1/k_j)\right]}{\left(k_i-k_j\right)^{iZ(1/k_i-1/k_j)}}\right\},
\end{equation}
and the phase from the additional  long-range amplitude effects \cite{marcus:tutorial:2012,Dahlstrom201353} is
\begin{equation}
    \phi_{\rm cc}^{\rm corr.}(k_j,k_i)\coloneq \arg\left[1+\frac{iZ}{2}\left(\frac{1}{k_i^2}+\frac{1}{k_j^2}\right)\frac{k_i-k_j}{1+iZ(1/k_i-1/k_j)}\right].
\end{equation}

In Ref.~\cite{PhysRevA.103.022834}, the $n$-photon transition matrix element is approximated by several steps of continuum-continuum transitions between the on-shell components:
\begin{subequations}
    \begin{equation}
\overline{\textrm{M}}^{\left(n\right)}_{q_n,a}\left(\Omega,\omega_1,\cdots,\omega_{n-1}\right)=-\pi \overline{\textrm{M}}^{\left(n-1\right)}_{q_{n-1},a}\left(\Omega,\omega_1,\cdots,\omega_{n-2}\right)\langle F_{k_n,\ell_n}\| {\mathbf{D}}^{\omega_{n-1}}\|H^+_{k_{n-1},\ell_{n-1}}\rangle,
\end{equation}
and in particular the two-photon transition matrix element is calculated from the  one-photon matrix element $\textrm{M}^{\left(1\right)}_{q_1,a}\left(\Omega\right)$ as
\begin{equation}
\overline{\textrm{M}}^{\left(2\right)}_{q_2,a}\left(\Omega,\omega_1\right)=-\pi \textrm{M}^{\left(1\right)}_{q_1,a}\left(\Omega\right)\langle F_{k_2,\ell_2}\| {\mathbf{D}}^{\omega_1}\|H^+_{k_1,\ell_1}\rangle.
\end{equation}
\end{subequations}
If the integral between two Coulomb wave functions 
is further  approximated as
\begin{equation}
\langle F_{k_n,\ell_n}\| {\mathbf{D}}^{L,\omega_{n-1}}\|H^+_{k_{n-1},\ell_{n-1}}\rangle\approx \langle \ell_n\| \textbf{C}^1\| \ell_{n-1}\rangle\mathcal{I}(k_n,k_{n-1}),
\end{equation}
 Eq.\,(\ref{ManyAsymp}) is obtained. 
 As discussed above, Ref.~\cite{PhysRevA.111.013110} suggests a modification of this formula with  a factor $1/(n-1)!$:
\begin{equation}
\overline{\textrm{M}}^{\left(n\right)}_{q_n,a}\left(\Omega,\omega_1,\cdots,\omega_{n-1}\right)\rightarrow \frac{1}{\left(n-1\right)!} \times\overline{\textrm{M}}^{\left(n\right)}_{q_n,a}\left(\Omega,\omega_1,\cdots,\omega_{n-1}\right).
\label{MnAsymp_corr}
\end{equation}

\subsection{\label{asy_Lcorr}The angular-momentum corrections from the centrifugal potential}

In Eq.\,(\ref{asymp_noL}), the influence of the centrifugal potential is not included and thus the phase and amplitude of the continuum-continuum transition are independent of the angular momenta, as discussed in Refs.\,\cite{marcus:tutorial:2012,Dahlstrom201353}. Recently, the dependence on the angular momenta was added to  the analytical formula for the continuum-continuum integral \cite{PhysRevA.110.013120,Ji_2024}. In this improved formula, the amplitude (in energy-normalization) and phase of the Coulomb wave function are modified as
\begin{subequations}
\begin{equation}
\sqrt{\frac{2}{\pi k}} \rightarrow \sqrt{\frac{2}{\pi k}} \left\{1-\frac{Z}{2k^2 r}+
\left[\ell(\ell+1)+\frac{5Z^2}{2k^2}\right]\frac{1}{4k^2r^2}-\left[5\ell(\ell+1)+\frac{15Z^2}{2k^2}\right]\frac{Z}{8k^4r^3}+\mathcal{O}\left(\frac{1}{r^4}\right)\right\},
\end{equation}
and
\begin{equation}
\Phi_{k,\ell}(r)\rightarrow \Phi_{k,\ell}(r)+\left[\ell(\ell+1)+\frac{Z^2}{k^2}\right]\left(1-\frac{Z}{2k^2r}\right)\frac{1}{2kr}+\left[\frac{\ell^2(\ell+1)^2}{6}+\frac{Z^2\ell(\ell+1)}{k^2}+\frac{5Z^4}{6k^4}\right]\frac{1}{4k^3r^3}+\mathcal{O}\left(\frac{1}{r^4}\right).
\end{equation}
\label{L_corr_amp_pha}
\end{subequations}
After inclusion of the term related to the centrifugal potential, the integral in Eq.\,(\ref{asymp_noL})  is instead
\begin{subequations}
\begin{equation}
\begin{aligned}
&\widetilde{\mathcal{I}}^m(k_j,k_i)\coloneq \int_0^\infty  dr N_{k_j}(r) \sin\left\{\Phi_{k_j,\ell_j}(r)+\left[\frac{\ell_j(\ell_j+1)}{2k_j}+\frac{Z^2}{2k_j^3}\right]\frac{1}{r}\right\} r^m N_{k_i}(r)\exp\left\{i\Phi_{k_i,\ell_i}(r)+i\left[\frac{\ell_i(\ell_i+1)}{2k_i}+\frac{Z^2}{2k_i^3}\right]\frac{1}{r}\right\}\\
    \approx& \frac{i}{2}\int_0^\infty N_{k_j}(r)N_{k_i}(r) r^m \exp\left\{i\Phi_{k_i,\ell_i}(r)-i\Phi_{k_j,\ell_j}(r)+i\left[\frac{\ell_i(\ell_i+1)}{2k_i}+\frac{Z^2}{2k_i^3}-\frac{\ell_j(\ell_j+1)}{2k_j}-\frac{Z^2}{2k_j^3}\right]\frac{1}{r}\right\} dr\\
    \approx&\overline{\mathcal{I}}^m(k_j,k_i)+\overline{\mathcal{I}}^{(m-1)}(k_j,k_i)\left\{i\left[\frac{\ell_i(\ell_i+1)}{2k_i}+\frac{Z^2}{2k_i^3}-\frac{\ell_j(\ell_j+1)}{2k_j}-\frac{Z^2}{2k_j^3}\right]-\left(\frac{Z}{2k_j^2}+\frac{Z}{2k_i^2}\right)\right\}+\cdots,
\label{Lcor_In}
\end{aligned}
\end{equation}
with the integral
\begin{equation}
\begin{aligned}
\overline{\mathcal{I}}^m(k_j,k_i)\coloneq &\int_0^\infty N_{k_j} \sin\left[\Phi_{k_j,\ell_j}(r)\right]r^m N_{k_i}\exp\left[i\Phi_{k_i,\ell_i}(r)\right] dr\\
\approx& \frac{i}{\pi\sqrt{k_jk_i}}\int_0^\infty r^m \exp\left[i\Phi_{k_i,\ell_i}(r)-i\Phi_{k_j,\ell_j}(r)\right] dr\\
=&\frac{1}{\pi\sqrt{k_jk_i}}\exp\left[-\frac{\pi Z}{2}\left(\frac{1}{k_i}-\frac{1}{k_j}\right)\right]\times \left(\frac{1}{ k_i-k_j}\right)^{m+1}\\
&\times i^{\ell_j-\ell_i+(m+2)}\exp\left[i\left(\eta_{\ell_i}(k_i)-\eta_{\ell_j}(k_j)\right)\right]\times \frac{(2k_i)^{iZ/k_i}}{(2k_j)^{iZ/k_j}}\frac{\Gamma\left[m+1+iZ(1/k_i-1/k_j)\right]}{\left(k_i-k_j\right)^{iZ(1/k_i-1/k_j)}}.
\end{aligned}
\label{asymp_noL_n}
\end{equation}
This integral satisfies the recurrence relation as
\begin{equation}
\overline{\mathcal{I}}^{m+1}(k_j,k_i)=\left(m+1\right)\left(\frac{i}{k_i-k_j}\right)\overline{\mathcal{I}}^m(k_j,k_i).
\label{rec_In}
\end{equation}
\end{subequations}

\section{\label{ratio_LG}The \textit{length-gauge} analysis of the relative contributions of different components in $\textrm{M}^{(3)}$ and $\textrm{M}^{(4)}$}

In this appendix, we analyze the relative contributions of the different components $\rho^{(2,k_i)}$, $\rho^{(3,k_i)}$, of the second-  
or third-order perturbed wave functions,
to the reduced transition matrix elements $\textrm{M}^{(3)}$ and $\textrm{M}^{(4)}$, respectively. In Sec.\,\ref{on_shell1},  derivations in velocity gauge found 
the relative contributions given in Eq.~(\ref{approxM3}) and Eq.~(\ref{approxM4}) for the general three-and four-photon matrix elements, and the result in 
Eq.~(\ref{approxM4equal}) for the special case of both absorption and emission of equal-energy photons.  
In the following, we describe the treatment in length gauge. Atomic units will be used below for compactness.

\subsection{Three- and four- photon pathways without re-emission of IR photons}

According to Eq.\,(\ref{LG_rho2}), the second-order perturbed wave function can be written in length gauge as 
\begin{equation}
\rho^{(2)}_{\Omega,\omega_1,a,\ell_2}=-\pi\textrm{M}^{\left(2\right)}_{q_2,a}\left(\Omega,\omega_1\right)H_{k_2,\ell_2}^+-\pi \textrm{M}_{q_1,a}^{(1)}(\Omega)\langle\ell_2\|\textbf{C}^1\|\ell_1\rangle\frac{1}{\omega_1}\left(r-\frac{ik_1}{\omega_1}\right)H_{k_1,\ell_1}^+.
\end{equation}
The three-photon reduced matrix element $\textrm{M}^{(3)}$ is calculated from the second-order perturbed wave function as
\begin{subequations}
\begin{equation}
\textrm{M}^{(3)}_{q_3,a}\left(\Omega,\omega_1,\omega_2\right)=\langle F_{k_3,\ell_3}\|{\mathbf{D}}^{L, \omega_2}\|\rho^{(2)}_{\Omega,\omega_1,a,\ell_2}\rangle=\widetilde{\textrm{M}}^{(3a)}_{q_3,a}\left(\Omega,\omega_1,\omega_2\right)+\widetilde{\textrm{M}}^{(3b)}_{q_3,a}\left(\Omega,\omega_1,\omega_2\right),
\end{equation}
where the first and the second terms are related to $k_2$ and $k_1$ frequencies in $\rho^{(2)}_{\Omega,\omega_1,a,\ell_2}$, respectively. They can be calculated as:
\begin{equation}
\begin{aligned}
\widetilde{\textrm{M}}^{(3a)}_{q_3,a}\left(\Omega,\omega_1,\omega_2\right)&=-\pi\textrm{M}^{\left(2\right)}_{q_2,a}\langle F_{k_3,\ell_3}\|{\mathbf{D}}^{L, \omega_2}\|H_{k_2,\ell_2}^+\rangle\approx -\pi\widetilde{\textrm{M}}^{\left(2\right)}_{q_2,a}\langle F_{k_3,\ell_3}\|{\mathbf{D}}^{L, \omega_2}\|H_{k_2,\ell_2}^+\rangle\\
&=\pi^2\textrm{M}_{q_1,a}^{(1)}(\Omega)\langle\ell_3\|\textbf{C}^1\|\ell_2\rangle\langle\ell_2\|\textbf{C}^1\|\ell_1\rangle\widetilde{\mathcal{I}}^1(k_3,k_2)\widetilde{\mathcal{I}}^1(k_2,k_1),
\end{aligned}
\label{app_M3_anal_os}
\end{equation}
\begin{equation}
\begin{aligned}
\widetilde{\textrm{M}}^{(3b)}_{q_3,a}\left(\Omega,\omega_1,\omega_2\right)&=-\pi\textrm{M}_{q_1,a}^{(1)}(\Omega)\langle\ell_3\|\textbf{C}^1\|\ell_2\rangle\langle\ell_2\|\textbf{C}^1\|\ell_1\rangle\frac{1}{\omega_1}\left(\widetilde{\mathcal{I}}^2(k_3,k_1) - \frac{ik_1}{\omega_1}\widetilde{\mathcal{I}}^1(k_3,k_1)\right)\\
&=-\pi\textrm{M}_{q_1,a}^{(1)}(\Omega)\langle\ell_3\|\textbf{C}^1\|\ell_2\rangle\langle\ell_2\|\textbf{C}^1\|\ell_1\rangle\frac{i}{\omega_1}\left(\frac{2}{k_1-k_3}- \frac{k_1}{\omega_1}\right)\widetilde{\mathcal{I}}^1(k_3,k_1),
\end{aligned}
\end{equation}
\label{app_M3_anal}
\end{subequations}
where the recurrence relation in Eq.\,(\ref{rec_In}) has been used.

When $k_j\approx k_i\approx k \gg \vert k_j-k_i\vert$ and thus $k_j-k_i\approx\Delta E_{ji}/k $, the integral in Eq.\,(\ref{asymp_noL_n}) can be approximated as
\begin{equation}
\begin{aligned}
\widetilde{\mathcal{I}}^m(k_j,k_i)\approx &-\frac{1}{\pi}i^{\ell_j-\ell_i+m}\exp\left[i\left(\eta_{\ell_i}(k_i)-\eta_{\ell_j}(k_j)\right)\right]\Gamma\left[m+1+iZ\Delta E_{ji}/k^3\right]\frac{k^m}{\left(\Delta E_{ji}\right)^{m+1}}\\
\approx &-\frac{1}{\pi}i^{\ell_j-\ell_i+m}\exp\left[i\left(\eta_{\ell_i}(k_i)-\eta_{\ell_j}(k_j)\right)\right]\Gamma\left(m+1\right)\frac{k^m}{\left(\Delta E_{ji}\right)^{m+1}},
\end{aligned}
\label{approx_In}
\end{equation}
with the energy difference $\Delta E_{ji}=k_j^2/2-k_i^2/2$. Then the ratio between the two integrals of $k_1$ and $k_2$ frequencies is 
\begin{equation}
\begin{aligned}
\frac{\widetilde{\textrm{M}}^{(3b)}}{\widetilde{\textrm{M}}^{(3a)}}&\approx\frac{\widetilde{\mathcal{I}}^1(k_3,k_1)}{-\pi\widetilde{\mathcal{I}}^1(k_3,k_2)\widetilde{\mathcal{I}}^1(k_2,k_1)}\frac{i}{\omega_1}\left(\frac{2}{k_1-k_3}- \frac{k_1}{\omega_1}\right)\approx \frac{\Gamma\left(2\right)k/\left(\Delta E_{31}\right)^{2}}{i\Gamma\left(2\right)\Gamma\left(2\right)k^2/\left(\Delta E_{32}\Delta E_{21}\right)^{2}}\frac{i}{\omega_1}\left(-\frac{2k}{\Delta E_{31}}-\frac{k}{\omega_1}\right)\\
&=-\frac{\left(\Delta E_{32}\right)^{2}\left(\Delta E_{21}\right)^{2}}{\left(\Delta E_{31}\right)^{2}}\frac{1}{\omega_1}\left(\frac{2}{\Delta E_{31}}+\frac{1}{\omega_1}\right)=-\frac{\omega_2^{2}\omega_1}{\left(\omega_1+\omega_2\right)^{2}}\left(\frac{2}{\omega_1+\omega_2}+\frac{1}{\omega_1}\right).
\end{aligned}
\end{equation}
In the special case of  equal photon frequencies, i.e., $\omega_1=\omega_2=\omega$, we have $\widetilde{\textrm{M}}^{(3b)}/\widetilde{\textrm{M}}^{(3a)}\approx -1/2$, which is in accordance with Eq.~(\ref{approxM3}), and which also agrees with the ratio between the first and second lines in Table\,\ref{M3Table}.

Similarly,  the third-order perturbed wave function in the length gauge is obtained from Eq.\,(\ref{LG_rho3})
\begin{equation}
\begin{aligned}
\rho^{(3)}_{\Omega,\omega_1,\omega_2,a,\ell_3}=&-\pi\textrm{M}^{\left(3\right)}_{q_3,a}\left(\Omega,\omega_1,\omega_2\right)H_{k_3,\ell_3}^+-\pi\textrm{M}^{\left(2\right)}_{q_2,a}\left(\Omega,\omega_1\right)\langle\ell_3\|\textbf{C}^1\|\ell_2\rangle\frac{1}{\omega_2}\left(r-\frac{ik_2}{\omega_2}\right)H_{k_2,\ell_2}^+\\
&-\pi \textrm{M}_{q_1,a}^{(1)}(\Omega)\frac{\langle\ell_3\|\textbf{C}^1\|\ell_2\rangle\langle\ell_2\|\textbf{C}^1\|\ell_1\rangle}{\omega_1\left(\omega_1+\omega_2\right)}\left\{r^2-\frac{ik_1\left(3\omega_1+\omega_2\right)}{\omega_1\left(\omega_1+\omega_2\right)}r-\frac{1}{\omega_1+\omega_2}\left[\frac{k_1^2\left(3\omega_1+\omega_2\right)}{\omega_1\left(\omega_1+\omega_2\right)}+1\right]\right\}H_{k_1,\ell_1}^+ .
\end{aligned}
\end{equation}
The four-photon reduced matrix element $\textrm{M}^{(4)}$ is calculated from the third-order perturbed wave function as
\begin{subequations}
\begin{equation}
\begin{aligned}
\textrm{M}^{(4)}_{q_4,a}\left(\Omega,\omega_1,\omega_2,\omega_3\right)=&\langle F_{k_4,\ell_4}\|{\mathbf{D}}^{L, \omega_3}\|\rho^{(3)}_{\Omega,\omega_1,\omega_2,a,\ell_3}\rangle\\
=&\widetilde{\textrm{M}}^{(4a)}_{q_3,a}\left(\Omega,\omega_1,\omega_2,\omega_3\right)+\widetilde{\textrm{M}}^{(4b)}_{q_3,a}\left(\Omega,\omega_1,\omega_2,\omega_3\right)+\widetilde{\textrm{M}}^{(4c)}_{q_3,a}\left(\Omega,\omega_1,\omega_2,\omega_3\right),
\end{aligned}
\end{equation}
where the first and the second terms are respectively related to $k_3$, $k_2$ and $k_1$ frequencies in $\rho^{(3)}_{\Omega,\omega_1,\omega_2,a,\ell_3}$. They can be calculated as:
\begin{equation}
\begin{aligned}
\widetilde{\textrm{M}}^{(4a)}_{q_3,a}\left(\Omega,\omega_1,\omega_2,\omega_3\right)=&-\pi\textrm{M}^{\left(3\right)}_{q_3,a}\langle F_{k_4,\ell_4}\|{\mathbf{D}}^{L, \omega_3}\|H_{k_3,\ell_3}^+\rangle\\
=&-\pi\left(\widetilde{\textrm{M}}^{(3a)}_{q_3,a}\left(\Omega,\omega_1,\omega_2\right)+\widetilde{\textrm{M}}^{(3b)}_{q_3,a}\left(\Omega,\omega_1,\omega_2\right)\right)\langle F_{k_4,\ell_4}\|{\mathbf{D}}^{L, \omega_3}\|H_{k_3,\ell_3}^+\rangle\\
\approx&\pi^2\textrm{M}_{q_1,a}^{(1)}(\Omega)\langle\ell_4\|\textbf{C}^1\|\ell_3\rangle\langle\ell_3\|\textbf{C}^1\|\ell_2\rangle\langle\ell_2\|\textbf{C}^1\|\ell_1\rangle\widetilde{\mathcal{I}}^1(k_4,k_3)\\
&\times\left[-\pi\widetilde{\mathcal{I}}^1(k_3,k_2)\widetilde{\mathcal{I}}^1(k_2,k_1)+\frac{i}{\omega_1}\left(\frac{2}{k_1-k_3}- \frac{k_1}{\omega_1}\right)\widetilde{\mathcal{I}}^1(k_3,k_1)\right],
\end{aligned}
\label{app_M4_anal_os}
\end{equation}
\begin{equation}
\begin{aligned}
\widetilde{\textrm{M}}^{(4b)}_{q_3,a}\left(\Omega,\omega_1,\omega_2,\omega_3\right)\approx&-\pi\textrm{M}^{\left(2\right)}_{q_2,a}\left(\Omega,\omega_1\right)\langle\ell_4\|\textbf{C}^1\|\ell_3\rangle\langle\ell_3\|\textbf{C}^1\|\ell_2\rangle\frac{1}{\omega_2}\left(\widetilde{\mathcal{I}}^2(k_4,k_2) - \frac{ik_2}{\omega_2}\widetilde{\mathcal{I}}^1(k_4,k_2)\right)\\
\approx&-\pi\widetilde{\textrm{M}}^{\left(2\right)}_{q_2,a}\left(\Omega,\omega_1\right)\langle\ell_4\|\textbf{C}^1\|\ell_3\rangle\langle\ell_3\|\textbf{C}^1\|\ell_2\rangle\frac{i}{\omega_2}\left(\frac{2}{k_2-k_4}- \frac{k_2}{\omega_2}\right)\widetilde{\mathcal{I}}^1(k_4,k_2)\\
\approx &\pi^2\textrm{M}_{q_1,a}^{(1)}\left(\Omega\right)\langle\ell_4\|\textbf{C}^1\|\ell_3\rangle\langle\ell_3\|\textbf{C}^1\|\ell_2\rangle\langle\ell_2\|\textbf{C}^1\|\ell_1\rangle\frac{i}{\omega_2}\left(\frac{2}{k_2-k_4}- \frac{k_2}{\omega_2}\right)\widetilde{\mathcal{I}}^1(k_4,k_2)\widetilde{\mathcal{I}}^1(k_2,k_1),
\end{aligned}
\end{equation}
\begin{equation}
\begin{aligned}
\widetilde{\textrm{M}}^{(4c)}_{q_3,a}\left(\Omega,\omega_1,\omega_2,\omega_3\right)\approx&-\pi \textrm{M}_{q_1,a}^{(1)}(\Omega)\langle\ell_4\|\textbf{C}^1\|\ell_3\rangle\langle\ell_3\|\textbf{C}^1\|\ell_2\rangle\langle\ell_2\|\textbf{C}^1\|\ell_1\rangle\frac{1}{\omega_1\left(\omega_1+\omega_2\right)}\\
&\times \left\{\widetilde{\mathcal{I}}^3(k_4,k_1)-\frac{ik_1\left(3\omega_1+\omega_2\right)}{\omega_1\left(\omega_1+\omega_2\right)}\widetilde{\mathcal{I}}^2(k_4,k_1)-\frac{1}{\omega_1+\omega_2}\left[\frac{k_1^2\left(3\omega_1+\omega_2\right)}{\omega_1\left(\omega_1+\omega_2\right)}+1\right]\widetilde{\mathcal{I}}^1(k_4,k_1)\right\}\\
&=-\pi \textrm{M}_{q_1,a}^{(1)}(\Omega)\langle\ell_4\|\textbf{C}^1\|\ell_3\rangle\langle\ell_3\|\textbf{C}^1\|\ell_2\rangle\langle\ell_2\|\textbf{C}^1\|\ell_1\rangle\frac{\widetilde{\mathcal{I}}^1(k_4,k_1)}{\omega_1\left(\omega_1+\omega_2\right)}\\
&\times \left\{-\frac{6}{\left(k_1-k_4\right)^2}+\frac{\left(3\omega_1+\omega_2\right)}{\omega_1\left(\omega_1+\omega_2\right)}\frac{2k_1}{k_1-k_4}-\frac{1}{\omega_1+\omega_2}\left[\frac{k_1^2\left(3\omega_1+\omega_2\right)}{\omega_1\left(\omega_1+\omega_2\right)}+1\right]\right\},
\end{aligned}
\end{equation}
\label{app_M4_anal}
\end{subequations}
where the recurrence relation in Eq.\,(\ref{rec_In}) has been used. With the help of  Eq.\,(\ref{approx_In}), the ratios between the three terms are approximated as
\begin{subequations}
\begin{equation}
\begin{aligned}
\frac{\widetilde{\textrm{M}}^{(4b)}}{\widetilde{\textrm{M}}^{(4a)}}&\approx\frac{i}{\omega_2}\left(\frac{2}{k_2-k_4}- \frac{k_2}{\omega_2}\right)\frac{\widetilde{\mathcal{I}}^1(k_4,k_2)\widetilde{\mathcal{I}}^1(k_2,k_1)}{\widetilde{\mathcal{I}}^1(k_4,k_3)}\left[-\pi\widetilde{\mathcal{I}}^1(k_3,k_2)\widetilde{\mathcal{I}}^1(k_2,k_1)+\frac{i}{\omega_1}\left(\frac{2}{k_1-k_3}- \frac{k_1}{\omega_1}\right)\widetilde{\mathcal{I}}^1(k_3,k_1)\right]^{-1}\\
&\approx\frac{1}{\omega_2}\left(\frac{2}{k_2-k_4}- \frac{k_2}{\omega_2}\right)\frac{k^2/\left(\Delta E_{42}\Delta E_{21}\right)^{2}}{k/\left(\Delta E_{43}\right)^{2}}\left[\frac{k^2}{\left(\Delta E_{32}\Delta E_{21}\right)^2}+\frac{1}{\omega_1}\left(\frac{2}{k_1-k_3}- \frac{k_1}{\omega_1}\right)\frac{k}{\left(\Delta E_{31}\right)^2}\right]^{-1}\\
&\approx -\frac{1}{\omega_2}\left(\frac{2}{\Delta E_{42}}+ \frac{1}{\omega_2}\right)\frac{\left(\Delta E_{43}\right)^2}{\left(\Delta E_{42}\Delta E_{21}\right)^{2}}\left[\frac{1}{\left(\Delta E_{32}\Delta E_{21}\right)^2}-\frac{1}{\omega_1}\left(\frac{2}{\Delta E_{31}}+ \frac{1}{\omega_1}\right)\frac{1}{\left(\Delta E_{31}\right)^2}\right]^{-1}\\
&=-\frac{1}{\omega_2}\left(\frac{2}{\omega_2+\omega_3}+ \frac{1}{\omega_2}\right)\frac{\omega_3^2}{\left(\omega_2+\omega_3\right)^2\omega_1}\left[\frac{1}{\omega_2^2\omega_1}-\left(\frac{2}{\omega_1+\omega_2}+ \frac{1}{\omega_1}\right)\frac{1}{\left(\omega_1+\omega_2\right)^2}\right]^{-1},
\end{aligned}
\end{equation}
\begin{equation}
\begin{aligned}
\frac{\widetilde{\textrm{M}}^{(4c)}}{\widetilde{\textrm{M}}^{(4a)}}&\approx\left\{-\frac{6}{\left(k_1-k_4\right)^2}+\frac{\left(3\omega_1+\omega_2\right)}{\omega_1\left(\omega_1+\omega_2\right)}\frac{2k_1}{k_1-k_4}-\frac{1}{\omega_1+\omega_2}\left[\frac{k_1^2\left(3\omega_1+\omega_2\right)}{\omega_1\left(\omega_1+\omega_2\right)}+1\right]\right\}\frac{1}{\omega_1\left(\omega_1+\omega_2\right)}\frac{\widetilde{\mathcal{I}}^1(k_4,k_1)}{-\pi\widetilde{\mathcal{I}}^1(k_4,k_3)}\\
&\times\left[-\pi\widetilde{\mathcal{I}}^1(k_3,k_2)\widetilde{\mathcal{I}}^1(k_2,k_1)+\frac{i}{\omega_1}\left(\frac{2}{k_1-k_3}- \frac{k_1}{\omega_1}\right)\widetilde{\mathcal{I}}^1(k_3,k_1)\right]^{-1}\\
&\approx-\left\{-\frac{6k^2}{\left(\Delta E_{41}\right)^2}-\frac{\left(3\omega_1+\omega_2\right)}{\omega_1\left(\omega_1+\omega_2\right)}\frac{2k^2}{\Delta E_{41}}-\frac{1}{\omega_1+\omega_2}\left[\frac{k^2\left(3\omega_1+\omega_2\right)}{\omega_1\left(\omega_1+\omega_2\right)}+1\right]\right\}\frac{1}{\omega_1\left(\omega_1+\omega_2\right)}\frac{k/\left(\Delta E_{41}\right)^{2}}{k/\left(\Delta E_{43}\right)^{2}}\\
&\times\left[\frac{k^2}{\left(\Delta E_{32}\Delta E_{21}\right)^2}-\frac{1}{\omega_1}\left(\frac{2k}{\Delta E_{31}}+ \frac{k}{\omega_1}\right)\frac{k}{\left(\Delta E_{31}\right)^2}\right]^{-1}\\
&\approx\left\{\frac{6}{\left(\Delta E_{41}\right)^2}+\frac{\left(3\omega_1+\omega_2\right)}{\omega_1\left(\omega_1+\omega_2\right)}\frac{2}{\Delta E_{41}}+\frac{1}{\omega_1+\omega_2}\frac{\left(3\omega_1+\omega_2\right)}{\omega_1\left(\omega_1+\omega_2\right)}\right\}\frac{1}{\omega_1\left(\omega_1+\omega_2\right)}\frac{\left(\Delta E_{43}\right)^{2}}{\left(\Delta E_{41}\right)^{2}}\\
&\times\left[\frac{1}{\left(\Delta E_{32}\Delta E_{21}\right)^2}-\frac{1}{\omega_1}\left(\frac{2}{\Delta E_{31}}+ \frac{1}{\omega_1}\right)\frac{1}{\left(\Delta E_{31}\right)^2}\right]^{-1}\\
&=\left\{\frac{6}{\left(\omega_1+\omega_2+\omega_3\right)^2}+\frac{\left(3\omega_1+\omega_2\right)}{\omega_1\left(\omega_1+\omega_2\right)}\frac{2}{\omega_1+\omega_2+\omega_3}+\frac{1}{\omega_1+\omega_2}\frac{\left(3\omega_1+\omega_2\right)}{\omega_1\left(\omega_1+\omega_2\right)}\right\}\frac{1}{\omega_1+\omega_2}\frac{\omega_3^{2}}{\left(\omega_1+\omega_2+\omega_3\right)^{2}}\\
&\times\left[\frac{1}{\omega_2^2\omega_1}-\left(\frac{2}{\omega_1+\omega_2}+ \frac{1}{\omega_1}\right)\frac{1}{\left(\omega_1+\omega_2\right)^2}\right]^{-1}.
\end{aligned}
\end{equation}
\end{subequations}
In the special case of  equal-photon frequencies, i.e., $\omega_1=\omega_2=\omega_3=\omega$, the  two ratios amount to $\widetilde{\textrm{M}}^{(4b)}/\widetilde{\textrm{M}}^{(4a)}\approx -1$ and $\widetilde{\textrm{M}}^{(4c)}/\widetilde{\textrm{M}}^{(4a)}\approx 1/3$, which is consistent with Eq.(~\ref{approxM4}).

\subsection{\label{LG_ud_pert}Three- and four- photon pathways with
absorption and re-emission of a pair of IR photons}
The three-photon paths 2, 4 in Fig.\,\ref{channel}, where  both IR-absorption and emission takes place
should be calculated as a coherent sum of the different time-orders. This is  physically correct, but also 
necessary to  achieve convergence. 
 The same is true for the corresponding 
 four-photon paths 7-9 and 12-14 
 in Fig.\,\ref{channel}. In the following, we use  the paths (2+4) and (12+13+14) as examples for the  discussion of  the procedure.

As discussed in connection with Eq.~\ref{equalEqforrho3} 
the $k_1$ components will cancel 
when the 
second-order perturbed wave function is constructed:
\begin{equation}
\begin{aligned}
\rho^{(2)}_{\Omega,\{\pm\omega\},a,\ell_2}=&\rho^{(2,k_2)}_{\Omega,\{\pm\omega\},a,\ell_2}+\rho^{(2,k_2^\prime)}_{\Omega,\{\pm\omega\},a,\ell_2}+\rho^{(2,k_1)}_{\Omega,\{\pm\omega\},a,\ell_2}\\
=&-\pi\textrm{M}^{\left(2\right)}_{q_2,a}\left(\Omega,\omega\right)H_{k_2,\ell_2}^+-\pi\textrm{M}^{\left(2\right)}_{q_2,a}\left(\Omega,-\omega\right)H_{k_2^\prime,\ell_2}^++\rho^{(2,k_1)}_{\Omega,\{\pm\omega\},a,\ell_2},    
\end{aligned}
\end{equation}
which contains the two on-shell components $\rho^{(2,k_2)}_{\Omega,\{\pm\omega\},a,\ell_2}$, $\rho^{(2,k_2^\prime)}_{\Omega,\{\pm\omega\},a,\ell_2}$ at different frequencies $k_2$, $k_2^\prime$ related to the absorption or emission of the IR photon $\omega$, and the $k_1$ frequency $\rho^{(2,k_1)}_{\Omega,\{\pm\omega\},a,\ell_2}$ in the form of
\begin{equation}
\rho^{(2,k_1)}_{\Omega,\{\pm\omega\},a,\ell_2}=-\pi \textrm{M}_{q_1,a}^{(1)}(\Omega)\left(\frac{\left[\hat{p}_r,{\mathbf{D}}^{L, \omega}\right]}{\Delta E_{21}^2}+\frac{\left[\hat{p}_r,{\mathbf{D}}^{L, -\omega}\right]}{\Delta E_{21}^{\prime2}}\right)\hat{p}_rH_{k_1,\ell_1}^+=\pi \textrm{M}_{q_1,a}^{(1)}(\Omega)\langle\ell_2\|\textbf{C}^1\|\ell_1\rangle\frac{2ik_1}{\omega^2}H_{k_1,\ell_1}^+.
\end{equation}
From the \textit{summed} second-order perturbed wave function, the three-photon reduced matrix element $\textrm{M}^{(3)}$  is calculated as a coherent sum of the two orders of absorption and re-emission of a pair of IR photons which result in the same final energy:
\begin{equation}
\begin{aligned}
\textrm{M}^{(3)}_{q_3,a}\left(\Omega,\{+\omega,-\omega\}\right)= &\langle F_{k_3,\ell_3}\|{\mathbf{D}}_{\rm L}^{\{\mp\omega\}}\|\rho^{(2)}_{\Omega,\{\pm\omega\},a,\ell_2}\rangle=\langle F_{k_3,\ell_3}\|{\mathbf{D}}^{L, -\omega}\|\rho^{(2,k_2)}_{\Omega,\{\pm\omega\},a,\ell_2}\rangle+\langle F_{k_3,\ell_3}\|{\mathbf{D}}^{L, \omega}\|\rho^{(2,k_2^\prime)}_{\Omega,\{\pm\omega\},a,\ell_2}\rangle\\
=\widetilde{\textrm{M}}^{(3)}_{q_3,a}\left(\Omega,\{+\omega,-\omega\}\right)\approx& -\pi\widetilde{\textrm{M}}^{\left(2\right)}_{q_2,a}\left(\Omega,\omega\right)\langle F_{k_3,\ell_3}\|{\mathbf{D}}^{L, -\omega}\|H_{k_2,\ell_2}^+\rangle-\pi\widetilde{\textrm{M}}^{\left(2\right)}_{q_2,a}\left(\Omega,-\omega\right)\langle F_{k_3,\ell_3}\|{\mathbf{D}}^{L, \omega}\|H_{k_2^\prime,\ell_2}^+\rangle\\
=&\pi^2\textrm{M}_{q_1,a}^{(1)}(\Omega)\langle\ell_3\|\textbf{C}^1\|\ell_2\rangle\langle\ell_2\|\textbf{C}^1\|\ell_1\rangle\left[\widetilde{\mathcal{I}}^1(k_3,k_2)\widetilde{\mathcal{I}}^1(k_2,k_1)+\widetilde{\mathcal{I}}^1(k_3,k_2^\prime)\widetilde{\mathcal{I}}^1(k_2^\prime,k_1)\right],
\end{aligned}
\label{M3_udu}
\end{equation}
where the integral of the $k_1$-frequency, $\langle F_{k_3,\ell_3}\|{\mathbf{D}}^{L, -\omega}\|\rho^{(2,k_1)}_{\Omega,\{\pm\omega\},a,\ell_2}\rangle$, is zero. Note that here we have $\textrm{M}^{(3)}_{q_3,a}=\overline{\textrm{M}}^{(3)}_{q_3,a}$ due to the cancellation of the off-shell $k_1$ frequency, where $\overline{\textrm{M}}^{(3)}_{q_3,a}$ is given in Eq.~(\ref{ManyAsymp}). The \textit{summed} third-order perturbed wave function is obtained as
\begin{subequations}
\begin{equation}
\rho^{(3)}_{\Omega,\{\mp\omega,\pm\omega\},a,\ell_3}+\rho^{(3)}_{\Omega,+\omega,+\omega,a,\ell_3}=\rho^{(3,k_1)}_{\Omega,\{\mp\omega,\pm\omega\},a,\ell_3}+\rho^{(3,k_3)}_{\Omega,\{\mp\omega,\pm\omega\},a,\ell_3}+\rho^{(3,k_2^\prime)}_{\Omega,\{\mp\omega,\pm\omega\},a,\ell_3}+\rho^{(3,k_1)}_{\Omega,+\omega,+\omega,a,\ell_3}+\rho^{(3,k_3^\prime)}_{\Omega,+\omega,+\omega,a,\ell_3},    
\end{equation}
which contains five components of the frequencies $k_1$, $k_2$, $k_2^\prime$, $k_3=k_1$, $k_3^\prime$, and $k_4=k_2$. Those belonging to the \textit{summed} third-order perturbed wave function $\rho^{(3)}_{\Omega,\{\mp\omega,\pm\omega\},a,\ell_3}$ are 
\begin{equation}
\rho^{(3,k_3)}_{\Omega,\{\mp\omega,\pm\omega\},a,\ell_3}=-\pi\textrm{M}^{(3)}_{q_3,a}\left(\Omega,\{+\omega,-\omega\}\right)H_{k_3,\ell_3}^+,
\end{equation}
\begin{equation}
\rho^{(3,k_2^\prime)}_{\Omega,\{\mp\omega,\pm\omega\},a,\ell_3}=-\pi\textrm{M}^{\left(2\right)}_{q_2,a}\left(\Omega,-\omega\right)\langle\ell_3\|\textbf{C}^1\|\ell_2\rangle\frac{1}{\omega}\left(r-\frac{ik_2^\prime}{\omega}\right)H_{k_2^\prime,\ell_2}^+,
\end{equation}
and
\begin{equation}
\begin{aligned}
\rho^{(3,k_1)}_{\Omega,\{\mp\omega,\pm\omega\},a,\ell_3}=&\left(\frac{1}{\delta E_{31}\delta E_{21}}\right){\mathbf{D}}^{L, -\omega}{\mathbf{D}}^{L, \omega}\rho_{\Omega,a}^{\left(1,k_1\right)}+\left(\frac{1}{\delta E_{31}\delta E_{21}^\prime}\right){\mathbf{D}}^{L, \omega}{\mathbf{D}}^{L, -\omega}\rho_{\Omega,a}^{\left(1,k_1\right)}\\
\approx&\frac{1}{\Delta E_{31}}\left(\frac{1}{\Delta E_{21}}{\mathbf{D}}^{L, -\omega}{\mathbf{D}}^{L, \omega}+\frac{1}{\Delta E_{21}^\prime}{\mathbf{D}}^{L, \omega}{\mathbf{D}}^{L, -\omega}\right)\rho_{\Omega,a}^{\left(1,k_1\right)}\\
=&-\pi \textrm{M}_{q_1,a}^{(1)}(\Omega)\langle\ell_3\|\textbf{C}^1\|\ell_2\rangle\langle\ell_2\|\textbf{C}^1\|\ell_1\rangle\times\frac{1}{+\omega-\omega}\left(\frac{1}{+\omega}+\frac{1}{-\omega}\right)r^2H_{k_1,\ell_1}^+\\
=&-\pi \textrm{M}_{q_1,a}^{(1)}(\Omega)\langle\ell_3\|\textbf{C}^1\|\ell_2\rangle\langle\ell_2\|\textbf{C}^1\|\ell_1\rangle\times\frac{1}{+\omega-\omega}\frac{-\omega+\omega}{(-\omega)\omega}r^2H_{k_1,\ell_1}^+\\
=&\pi \textrm{M}_{q_1,a}^{(1)}(\Omega)\langle\ell_3\|\textbf{C}^1\|\ell_2\rangle\langle\ell_2\|\textbf{C}^1\|\ell_1\rangle\frac{r^2}{\omega^2}H_{k_1,\ell_1}^+.
\end{aligned}
\end{equation}
The components related to the third-order perturbed wave function $\rho^{(3,k_1)}_{\Omega,+\omega,+\omega,a,\ell_3}$ are
\begin{equation}
\begin{aligned}
    \rho^{(3,k_1)}_{\Omega,+\omega,+\omega,a,\ell_3}=&-\pi \textrm{M}_{q_1,a}^{(1)}(\Omega)\langle\ell_3\|\textbf{C}^1\|\ell_2\rangle\langle\ell_2\|\textbf{C}^1\|\ell_1\rangle\frac{1}{2\omega^2}\left[r^2-\frac{i2k_1}{\omega}r-\frac{1}{2\omega}\left(\frac{2k_1^2}{\omega}+1\right)\right]H_{k_1,\ell_1}^+,
\end{aligned}
\end{equation}
and
\begin{equation}
\rho^{(3,k_3^\prime)}_{\Omega,+\omega,+\omega,a,\ell_3}=-\pi \textrm{M}^{(3)}_{q_3,a}\left(\Omega,+\omega,+\omega\right)H_{k_3^\prime,\ell_3}^+,
\end{equation}
\end{subequations}
whose amplitude is related to the three-photon reduced matrix element 
\begin{subequations}
\begin{equation}
\begin{aligned}
\textrm{M}^{(3)}_{q_3,a}\left(\Omega,+\omega,+\omega\right)=&-\pi\textrm{M}_{q_1,a}^{(1)}(\Omega)\langle\ell_3\|\textbf{C}^1\|\ell_2\rangle\langle\ell_2\|\textbf{C}^1\|\ell_1\rangle\\
&\times\left[\frac{1}{\omega}\left(\widetilde{\mathcal{I}}^2(k_3^\prime,k_1) - \frac{ik_1}{\omega}\widetilde{\mathcal{I}}^1(k_3^\prime,k_1)\right)-\pi\widetilde{\mathcal{I}}^1(k_3^\prime,k_2)\widetilde{\mathcal{I}}^1(k_2,k_1)\right].
\end{aligned}
\end{equation}
Then the four-photon reduced matrix element for the process including the re-emission of IR photons is obtained as
\begin{equation}
\begin{aligned}
\textrm{M}^{(4)}_{q_4,a}\left(\Omega,\{+\omega,-\omega,+\omega\}\right)=&\langle F_{k_4,\ell_4}\|{\mathbf{D}}^{L, \omega}\|\rho^{(3,k_3)}_{\Omega,\{\mp\omega,\pm\omega\},a,\ell_3}\rangle+\langle F_{k_4,\ell_4}\|{\mathbf{D}}^{L, \omega}\|\rho^{(3,k_2^\prime)}_{\Omega,\{\mp\omega,\pm\omega\},a,\ell_3}\rangle\\
&+\langle F_{k_4,\ell_4}\|{\mathbf{D}}^{L, \omega}\|\rho^{(3,k_1)}_{\Omega,\{\mp\omega,\pm\omega\},a,\ell_3}\rangle+\langle F_{k_4,\ell_4}\|{\mathbf{D}}^{L, -\omega}\|\rho^{(3,k_1)}_{\Omega,+\omega,+\omega,a,\ell_3}\rangle\\
&+\langle F_{k_4,\ell_4}\|{\mathbf{D}}^{L, -\omega}\|\rho^{(3,k_3^\prime)}_{\Omega,+\omega,+\omega,a,\ell_3}\rangle\\
=&\textrm{M}^{(4a)}_{q_4,a}\left(\Omega,\{+\omega,-\omega\},+\omega\right)+\textrm{M}^{(4b)}_{q_4,a}\left(\Omega,\{+\omega,-\omega\},+\omega\right)\\
&+\textrm{M}^{(4c)}_{q_4,a}\left(\Omega,\{+\omega,+\omega,-\omega\}\right)+\textrm{M}^{(4d)}_{q_4,a}\left(\Omega,+\omega,+\omega,-\omega\right),
\end{aligned}
\end{equation}
with each term as follows:
\begin{equation}
\begin{aligned}
\textrm{M}^{(4a)}_{q_4,a}\left(\Omega,\{+\omega,-\omega\},+\omega\right)=&\langle F_{k_4,\ell_4}\|{\mathbf{D}}^{L, \omega}\|\rho^{(3,k_3)}_{\Omega,\{\mp\omega,\pm\omega\},a,\ell_3}\rangle\\
=&-\pi\textrm{M}^{(3)}_{q_3,a}\left(\Omega,\{+\omega,-\omega\}\right)\langle F_{k_4,\ell_4}\|{\mathbf{D}}^{L, \omega}\|H_{k_3,\ell_3}^+\rangle\\
=&-\pi^3\textrm{M}_{q_1,a}^{(1)}(\Omega)\langle\ell_4\|\textbf{C}^1\|\ell_3\rangle\langle\ell_3\|\textbf{C}^1\|\ell_2\rangle\langle\ell_2\|\textbf{C}^1\|\ell_1\rangle\\
&\times\widetilde{\mathcal{I}}^1(k_4,k_3)\left[\widetilde{\mathcal{I}}^1(k_3,k_2)\widetilde{\mathcal{I}}^1(k_2,k_1)+\widetilde{\mathcal{I}}^1(k_3,k_2^\prime)\widetilde{\mathcal{I}}^1(k_2^\prime,k_1)\right]\\
\rightarrow&\left(\frac{2k^3}{\omega^6}\right)\textrm{M}_{q_1,a}^{(1)}(\Omega)\langle\ell_4\|\textbf{C}^1\|\ell_3\rangle\langle\ell_3\|\textbf{C}^1\|\ell_2\rangle\langle\ell_2\|\textbf{C}^1\|\ell_1\rangle i^{\ell_4-\ell_1-1}e^{i\left(\sigma_{1}-\sigma_{4}\right)},
\end{aligned}
\end{equation}
\begin{equation}
\begin{aligned}
\textrm{M}^{(4b)}_{q_4,a}\left(\Omega,\{+\omega,-\omega\},+\omega\right)=&\langle F_{k_4,\ell_4}\|{\mathbf{D}}^{L, \omega}\|\rho^{(3,k_2^\prime)}_{\Omega,\{\mp\omega,\pm\omega\},a,\ell_3}\rangle\\
=&-\pi\textrm{M}^{\left(2\right)}_{q_2,a}\left(\Omega,-\omega\right)\langle\ell_4\|\textbf{C}^1\|\ell_3\rangle\langle\ell_3\|\textbf{C}^1\|\ell_2\rangle\frac{1}{\omega}\left(\widetilde{\mathcal{I}}^2(k_4,k_2^\prime)-\frac{ik_2^\prime}{\omega}\widetilde{\mathcal{I}}^1(k_4,k_2^\prime)\right)\\
\approx&\pi^2\textrm{M}_{q_1,a}^{(1)}(\Omega)\langle\ell_4\|\textbf{C}^1\|\ell_3\rangle\langle\ell_3\|\textbf{C}^1\|\ell_2\rangle\langle\ell_2\|\textbf{C}^1\|\ell_1\rangle\frac{i}{\omega}\left(\frac{2}{k_2^\prime-k_4}-\frac{k_2^\prime}{\omega}\right)\widetilde{\mathcal{I}}^1(k_4,k_2^\prime)\widetilde{\mathcal{I}}^1(k_2^\prime,k_1)\\
\rightarrow&\left(-\frac{k^3}{2\omega^6}\right)\textrm{M}_{q_1,a}^{(1)}(\Omega)\langle\ell_4\|\textbf{C}^1\|\ell_3\rangle\langle\ell_3\|\textbf{C}^1\|\ell_2\rangle\langle\ell_2\|\textbf{C}^1\|\ell_1\rangle i^{\ell_4-\ell_1-1}e^{i\left(\sigma_{1}-\sigma_{4}\right)},
\end{aligned}
\end{equation}
\begin{equation}
\begin{aligned}
\textrm{M}^{(4c)}_{q_4,a}\left(\Omega,\{+\omega,+\omega,-\omega\}\right)=&\langle F_{k_4,\ell_4}\|{\mathbf{D}}^{L, -\omega}\|\rho^{(3,k_1)}_{\Omega,+\omega,+\omega,a,\ell_3}\rangle+\langle F_{k_4,\ell_4}\|{\mathbf{D}}^{L, -\omega}\|\rho^{(3,k_1)}_{\Omega,\{+\omega,-\omega\},a,\ell_3}\rangle\\
=&-\pi \textrm{M}_{q_1,a}^{(1)}(\Omega)\langle\ell_4\|\textbf{C}^1\|\ell_3\rangle\langle\ell_3\|\textbf{C}^1\|\ell_2\rangle\langle\ell_2\|\textbf{C}^1\|\ell_1\rangle\\
&\times\left\{\frac{1}{2\omega^2}\left[\widetilde{\mathcal{I}}^3(k_4,k_1)-\frac{i2k_1}{\omega}\widetilde{\mathcal{I}}^2(k_4,k_1)-\frac{1}{2\omega}\left(\frac{2k_1^2}{\omega}+1\right)\widetilde{\mathcal{I}}^1(k_4,k_1)\right]-\frac{1}{\omega^2}\widetilde{\mathcal{I}}^3(k_4,k_1)\right\}\\
=&-\pi \textrm{M}_{q_1,a}^{(1)}(\Omega)\langle\ell_4\|\textbf{C}^1\|\ell_3\rangle\langle\ell_3\|\textbf{C}^1\|\ell_2\rangle\langle\ell_2\|\textbf{C}^1\|\ell_1\rangle\\
&\times\frac{1}{2\omega^2}\left[-\widetilde{\mathcal{I}}^3(k_4,k_1)-\frac{i2k_1}{\omega}\widetilde{\mathcal{I}}^2(k_4,k_1)-\frac{1}{2\omega}\left(\frac{2k_1^2}{\omega}+1\right)\widetilde{\mathcal{I}}^1(k_4,k_1)\right]\\
=&-\pi \textrm{M}_{q_1,a}^{(1)}(\Omega)\langle\ell_4\|\textbf{C}^1\|\ell_3\rangle\langle\ell_3\|\textbf{C}^1\|\ell_2\rangle\langle\ell_2\|\textbf{C}^1\|\ell_1\rangle\\
&\times\frac{1}{2\omega^2}\left[\frac{6}{(k_1-k_4)^2}+\frac{4k_1}{\omega(k_1-k_4)}-\frac{1}{2\omega}\left(\frac{2k_1^2}{\omega}+1\right)\right]\widetilde{\mathcal{I}}^1(k_4,k_1)\\
\rightarrow&\left(-\frac{k^3}{2\omega^6}\right)\textrm{M}_{q_1,a}^{(1)}(\Omega)\langle\ell_4\|\textbf{C}^1\|\ell_3\rangle\langle\ell_3\|\textbf{C}^1\|\ell_2\rangle\langle\ell_2\|\textbf{C}^1\|\ell_1\rangle i^{\ell_4-\ell_1-1}e^{i\left(\sigma_{1}-\sigma_{4}\right)},
\end{aligned}
\end{equation}
\begin{equation}
\begin{aligned}
\textrm{M}^{(4d)}_{q_4,a}\left(\Omega,+\omega,+\omega,-\omega\right)=&\langle F_{k_4,\ell_4}\|{\mathbf{D}}^{L, -\omega}\|\rho^{(3,k_3^\prime)}_{\Omega,+\omega,+\omega,a,\ell_3}\rangle\\
=&-\pi \textrm{M}^{(3)}_{q_3,a}\left(\Omega,+\omega,+\omega\right)\langle F_{k_4,\ell_4}\|{\mathbf{D}}^{L, -\omega}\|H_{k_3^\prime,\ell_3}^+\rangle\\
=&\pi^2\textrm{M}_{q_1,a}^{(1)}(\Omega)\langle\ell_4\|\textbf{C}^1\|\ell_3\rangle\langle\ell_3\|\textbf{C}^1\|\ell_2\rangle\langle\ell_2\|\textbf{C}^1\|\ell_1\rangle\widetilde{\mathcal{I}}^1(k_4,k_3^\prime)\\
&\times\left[\frac{1}{\omega}\left(\widetilde{\mathcal{I}}^2(k_3^\prime,k_1) - \frac{ik_1}{\omega}\widetilde{\mathcal{I}}^1(k_3^\prime,k_1)\right)-\pi\widetilde{\mathcal{I}}^1(k_3^\prime,k_2)\widetilde{\mathcal{I}}^1(k_2,k_1)\right]\\
=&\pi^2\textrm{M}_{q_1,a}^{(1)}(\Omega)\langle\ell_4\|\textbf{C}^1\|\ell_3\rangle\langle\ell_3\|\textbf{C}^1\|\ell_2\rangle\langle\ell_2\|\textbf{C}^1\|\ell_1\rangle\widetilde{\mathcal{I}}^1(k_4,k_3^\prime)\\
&\times\left[\frac{i}{\omega}\left(\frac{2}{k_1-k_3^\prime} - \frac{k_1}{\omega}\right)\widetilde{\mathcal{I}}^1(k_3^\prime,k_1)-\pi\widetilde{\mathcal{I}}^1(k_3^\prime,k_2)\widetilde{\mathcal{I}}^1(k_2,k_1)\right]\\
\rightarrow&\left(\frac{k^3}{2\omega^6}\right)\textrm{M}_{q_1,a}^{(1)}(\Omega)\langle\ell_4\|\textbf{C}^1\|\ell_3\rangle\langle\ell_3\|\textbf{C}^1\|\ell_2\rangle\langle\ell_2\|\textbf{C}^1\|\ell_1\rangle i^{\ell_4-\ell_1-1}e^{i\left(\sigma_{1}-\sigma_{4}\right)}.
\end{aligned}
\end{equation}
\label{M4_udu}with
\end{subequations}
Note that for the \textit{net} emission case, e.g., paths (7+8+9) in Fig.\,\ref{channel}, the photon frequency should be changed as $\omega\leftrightarrow -\omega$ for $\textrm{M}^{(4a)}_{q_4,a}\left(\Omega,\{+\omega,-\omega\},+\omega\right)$, $\textrm{M}^{(4b)}_{q_4,a}\left(\Omega,\{+\omega,-\omega\},+\omega\right)$, $\textrm{M}^{(4c)}_{q_4,a}\left(\Omega,\{+\omega,+\omega,-\omega\}\right)$, and $\textrm{M}^{(4d)}_{q_4,a}\left(\Omega,+\omega,+\omega,-\omega\right)$. For both net-emission and absorption, the  ratio to  the on-shell integrals (including all the photon orders) is at high photoelectron energies obtained as 
\begin{equation}
\frac{\textrm{M}^{(4)}_{q_4,a}\left(\Omega,\{+\omega,-\omega,+\omega\}\right)}{\widetilde{\textrm{M}}^{(4)}_{q_4,a}\left(\Omega,\{+\omega,-\omega,+\omega\}\right)}\rightarrow \frac{3k^3/2\omega^6}{3k^3/\omega^6}=\frac{1}{2},
\end{equation}
which is consistent with the result in Eq.~(\ref{approxM4equal}).
Here the on-shell integral in question is:
\begin{equation}
\begin{aligned}
\widetilde{\textrm{M}}^{(4)}_{q_4,a}\left(\Omega,\{+\omega,-\omega,+\omega\}\right)=&-\pi^3\textrm{M}_{q_1,a}^{(1)}(\Omega)\langle\ell_4\|\textbf{C}^1\|\ell_3\rangle\langle\ell_3\|\textbf{C}^1\|\ell_2\rangle\langle\ell_2\|\textbf{C}^1\|\ell_1\rangle\times\left\{\widetilde{\mathcal{I}}^1(k_4,k_3^\prime)\widetilde{\mathcal{I}}^1(k_3^\prime,k_2)\widetilde{\mathcal{I}}^1(k_2,k_1)\right.\\
&\left.+\widetilde{\mathcal{I}}^1(k_4,k_3)\left[\widetilde{\mathcal{I}}^1(k_3,k_2)\widetilde{\mathcal{I}}^1(k_2,k_1)+\widetilde{\mathcal{I}}^1(k_3,k_2^\prime)\widetilde{\mathcal{I}}^1(k_2^\prime,k_1)\right]\right\}\\
\rightarrow&\left(\frac{3k^3}{\omega^6}\right)\textrm{M}_{q_1,a}^{(1)}(\Omega)\langle\ell_4\|\textbf{C}^1\|\ell_3\rangle\langle\ell_3\|\textbf{C}^1\|\ell_2\rangle\langle\ell_2\|\textbf{C}^1\|\ell_1\rangle i^{\ell_4-\ell_1-1}e^{i\left(\sigma_{1}-\sigma_{4}\right)}.
\end{aligned}
\label{app_M4_ud_anal_os}
\end{equation}

\section{\label{full_mat}   Multi-photon transition matrix elements and angular-momentum coupling}

The full ($n+1$)-photon dipole transition matrix element $\mathcal{M}^{(\rm n+1)}_{q,a}$ ($\textrm{n}\geqslant 1$) can be obtained from the  corresponding reduced matrix elements $\textrm{M}^{\rm (n+1)}_{q,a}$, cf.~Eq.~\ref{reduced},  as
\begin{equation}
\begin{aligned}
\mathcal{M}^{(\rm n+1)}_{q,a}(\omega_1,\omega_2,\cdots,\omega_{\rm n+1})=&-i \left(\prod_{j=1}^{\rm n+1} E_{\omega_j}\right)\sum_{K_{\rm n},Q_{\rm n}} (-1)^{l_q-m_{\ell_q}}\begin{pmatrix} l_q & K_{\rm n} & l_a \\ -m_{\ell_q} & Q_{\rm n} & m_{\ell_a} \end{pmatrix}\langle l_q\| \textbf{X}^{K_{\rm n}}\| l_a\rangle\\
&\times\textrm{M}^{\rm (n+1)}_{q,a}(\omega_1,\omega_2,\cdots,\omega_{\rm n+1}),
\end{aligned}
\label{full_MatEle}
\end{equation}
where $E_{\omega_j}$ is the electric field for the $j$-th photon $\omega_j$. The reduced matrix elements $\textrm{M}^{\rm (n+1)}_{q,a}$ are independent of the magnetic quantum numbers $m_\ell$, but include the reduced matrix elements of the $\mathbf{C}^1$-tensors as given in Sec.~\ref{sec:metods}, 
i.e. $\langle \ell_j\|\textbf{C}^1\|\ell_i\rangle$ for each transition step in length gauge  and the corresponding expression in velocity gauge. 

The tensor operator $\textbf{X}^{K_{\rm n}}$ of rank $K_{\rm n}$  describes the one-step coupling from the initial momentum $\ell_a$ to the final one $\ell_q$. In the case of exchanging more than two photons, i.e., n$\geqslant1$, the effective tensor operator $\textbf{X}^{K_{\rm n}}$ is recursively evaluated from the one-step lower order $\textbf{X}^{K_{\rm n-1}}$ as:
\begin{equation}
\langle l_q\| \textbf{X}^{K_{\rm n}}\| l_a\rangle=\sum_{\substack{K_{\textrm{n}-1},\\Q_{\textrm{n}-1}}} (-1)^{\ell_{\textrm{n}+1}+\ell_a+K_{\textrm{n}-1}+k+K_{\textrm{n}}-Q_{\textrm{n}}} \left(2K_{\textrm{n}}+1\right) \begin{pmatrix} K_{\textrm{n}} & k & K_{\textrm{n}-1} \\ -Q_{\textrm{n}} & q & Q_{\textrm{n}-1} \end{pmatrix} \sum_{\ell_{\textrm{n}}} \langle \ell_{\rm n}\| \textbf{X}^{K_{\rm n-1}}\| \ell_a\rangle\begin{Bmatrix} K_{\textrm{n}-1} & K_{\textrm{n}} & k \\ \ell_q & \ell_{\rm n} & \ell_{a}\end{Bmatrix}.
\end{equation}
The starting tensor operator of rank $K_0$ is defined as $\langle \ell_1\| \textbf{X}^{K_{0}}\| \ell_a\rangle=1$, with $K_{0}=k$.
The $q$-value gives the photon polarization, 
and  $Q_n = Q_{n-1} + q$. With linearly polarized light, 
$q=0$, and the photoelectron $m$-value is identical to that of the initial orbital being ionized.  

\end{widetext}

\end{document}